\let\KernelLabel\label
\documentclass[aps,prb,superscriptaddress,longbibliography,twocolumn,floatfix,raggedbottom,10pt]{revtex4-2}
\usepackage[T1]{fontenc}
\usepackage[utf8]{inputenc}
\usepackage{lmodern}
\usepackage{amsmath}

\usepackage{amssymb}
\usepackage{mathtools}
\usepackage{bm}
\usepackage{braket}
\usepackage{nicefrac}  
\usepackage{stmaryrd}
\usepackage{siunitx}
\usepackage{graphicx}

\usepackage{xcolor}
\usepackage[normalem]{ulem}
\usepackage[english]{babel}
\usepackage[title]{appendix}
\usepackage{booktabs}

\let\label\KernelLabel 
\usepackage{xr-hyper}\usepackage[hidelinks]{hyperref}
\usepackage{nameref}
\usepackage{cleveref}

\usepackage[dvipsnames]{xcolor}

\newcommand{\occ}[4]{\left(\begin{smallmatrix} #1 & #2 \\ #3 & #4 \end{smallmatrix}\right)}

\begin{document}
\title{A Vertically Stacked Semiconductor Spin Qubit Array}

\author{Dario Denora}
\affiliation{QuTech and Kavli Institute of Nanoscience, Delft University of Technology, PO Box 5046, 2600 GA Delft, The Netherlands}

\author{Pietro Borghi}
\affiliation{QuTech and Kavli Institute of Nanoscience, Delft University of Technology, PO Box 5046, 2600 GA Delft, The Netherlands}

\author{Marion Bassi}
\affiliation{QuTech and Kavli Institute of Nanoscience, Delft University of Technology, PO Box 5046, 2600 GA Delft, The Netherlands}

\author{Naoual El Yazidi}
\affiliation{QuTech and Kavli Institute of Nanoscience, Delft University of Technology, PO Box 5046, 2600 GA Delft, The Netherlands}

\author{Michèle Jakob}
\affiliation{QuTech and Kavli Institute of Nanoscience, Delft University of Technology, PO Box 5046, 2600 GA Delft, The Netherlands}

\author{Lucas E. A. Stehouwer}
\affiliation{QuTech and Kavli Institute of Nanoscience, Delft University of Technology, PO Box 5046, 2600 GA Delft, The Netherlands}

\author{Setareh Kazemzadeh}
\affiliation{QuTech and Kavli Institute of Nanoscience, Delft University of Technology, PO Box 5046, 2600 GA Delft, The Netherlands}

\author{Giordano Scappucci}
\affiliation{QuTech and Kavli Institute of Nanoscience, Delft University of Technology, PO Box 5046, 2600 GA Delft, The Netherlands}

\author{Stefano Bosco}
\affiliation{QuTech and Kavli Institute of Nanoscience, Delft University of Technology, PO Box 5046, 2600 GA Delft, The Netherlands}

\author{Menno Veldhorst}
\affiliation{QuTech and Kavli Institute of Nanoscience, Delft University of Technology, PO Box 5046, 2600 GA Delft, The Netherlands}

\date{December 9, 2026}
\begin{abstract}

High qubit connectivity is essential for quantum computation, but semiconductor spin qubits have so far been limited to a single plane, which restricts their connectivity and routing paths. Here, we demonstrate that spin qubits can also be vertically integrated and routed between planes. To this end, we realize an addressable bilayer hole spin qubit array in a strained germanium double quantum well. Pauli spin blockade between vertically stacked dots provides vertical single-spin initialization and readout. We show coherent shuttling within and between layers and obtain single-qubit gate fidelities of 99\% at every site. We measure and model the $g$-tensors and find that they depend on the layer and on the charge occupation, which we propose as knobs to locally engineer qubit properties. These results motivate three-dimensional spin qubit architectures for high-connectivity quantum circuits compatible with semiconductor manufacturing.

\end{abstract}

\maketitle

\section*{Introduction} 

Semiconductor spin qubits can be fabricated with techniques developed for industrial chip manufacturing, which makes them attractive for building quantum processors with many qubits on a single chip~\cite{steinacker2025IndustrycompatibleSiliconSpinqubit,zwerver2022QubitsMadeAdvanced,ha2022FlexibleDesignPlatform, abraham2026DigitallyControlledSilicon}. Recent advances in materials and control have enabled the demonstration of high-fidelity single- and two-qubit gates~\cite{xue2022QuantumLogicSpin,tanttu2024AssessmentErrorsHighfidelity,Wang2024}. The qubit count in devices has also steadily increased, and beyond mostly one-dimensional arrays~\cite{philips2022UniversalControlSixqubit,abraham2026DigitallyControlledSilicon}, two-dimensional qubit arrays are starting to emerge~\cite{ivlev2026SparseQubitOperation}. 
Since connectivity sets both the circuit depth of quantum algorithms and the overhead of quantum error correction, changing the topology of the qubit layer is key to achieving high-threshold and low-overhead fault-tolerant quantum computation~\cite{bravyi2024HighthresholdLowoverheadFaulttolerant,wang2026DemonstrationLowoverheadQuantum}. 

A promising strategy to operate larger spin qubit registers involves displacing spins between neighbouring quantum dots, which could increase the effective qubit connectivity and create space for the co-integration of long-range interconnects and control 
electronics~\cite{boter2022SpiderwebArraySparse,vandersypen2017InterfacingSpinQubits,kunne2024SpinBusArchitectureScaling,taylor2005FaulttolerantArchitectureQuantum}.
Experimentally, spin qubit shuttling has been demonstrated as a means to achieve high-fidelity qubit displacement~\cite{Wang2024, desmet2025HighfidelitySinglespinShuttling} and to mediate interactions between spatially remote qubits~\cite{undseth2026WeightfourParityChecks}, between qubit registers~\cite{ademiDistributingEntanglementDistant2026}, and within arrays~\cite{ivlev2026SparseQubitOperation}. 
However, local variability of qubit properties remains a challenge for operating large arrays, particularly for systems with strong spin-orbit interaction, such as holes in germanium~\cite{hendrickx2020SingleholeSpinQubit, Hendrickx_2024,seidlerSpatialUniformityGtensor2025}. Extending the connectivity and routing paths of qubits while also gaining control over their properties would therefore strengthen the viability of spin qubit architectures. 

In classical integrated circuits, three-dimensional integration addresses the interconnect bottleneck of planar designs by stacking logic and memory layers~\cite{lam2026MonolithicThreedimensionalIntegration,narayanan2019GoingVerticalFuture}. Here, we explore the vertical integration of spin qubits to increase the connectivity of quantum processors. Early theoretical proposals considered exchange between electron spins in vertically coupled quantum dots for two-qubit gates~\cite{burkard2000SpinInteractionsSwitching}, and recent work predicts fast single-qubit gates by shuttling electrons between such dots in silicon~\cite{sarkar2026MicromagnetfreeOperationElectron}. High-quality multilayer Ge/SiGe heterostructures have been realized~\cite{tosatoHighMobilityHoleBilayer2022a} and used to host vertically stacked quantum dots~\cite{Tidjani2023,Ivlev2024} and a configurable three-dimensional array~\cite{tidjani2025ThreeDimensionalArrayQuantum}. 

We operate vertically stacked spin qubits in a quantum dot array defined in a Ge/SiGe double quantum well. Virtual gate protocols provide independent control over the two layers, allowing us to observe Pauli spin blockade within and between layers and realize vertical single-spin initialization and readout (Section~\ref{section:stacked-dots}). We shuttle spins coherently within and between the quantum wells and characterize the exchange coupling in each layer, as well as the qubit performance at each site (Sections~\ref{section:shuttling} and \ref{section:benchmarking}). We then measure and model the hole $g$-tensor of each dot and find, crucially, that the out-of-plane $g$-factors are layer-dependent, which we attribute to the weaker confinement of the lower-layer dots (Section~\ref{section:benchmarking}).
We additionally find that the orientation of the in-plane principal axes of the $g$-tensor depends on the charge occupation in each dot, which we attribute to the different orbital character of the hole wavefunction (Section~\ref{section:multihole-g-tensors}). 
Together, these results define a starting point for spin qubits in multilayer systems with three-dimensional connectivity and tailored qubit properties. 

\section{Vertically stacked quantum dots}
\label{section:stacked-dots}

\subsection{Device architecture and gate control} 

\begin{figure*}[t]
    \centering
    \includegraphics[width=\textwidth]{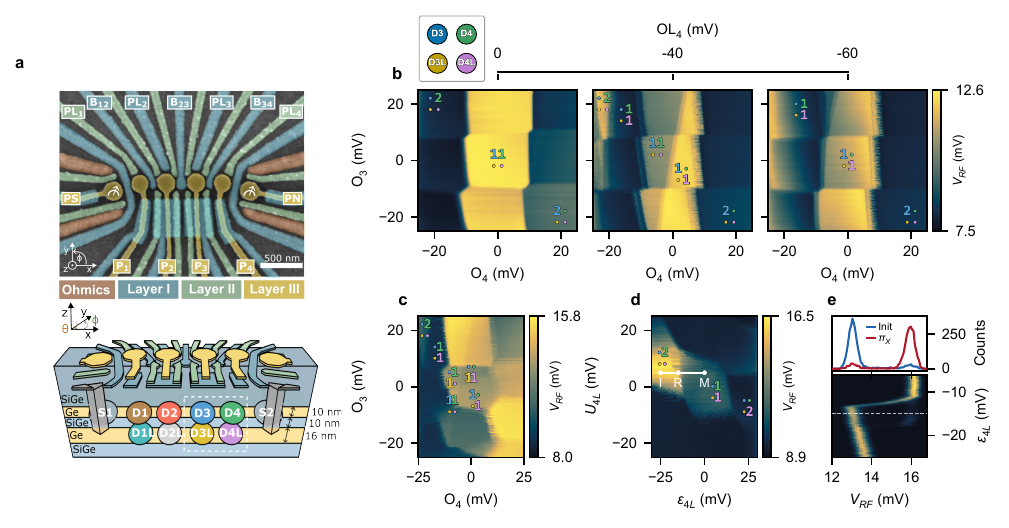}
    \caption{
    \textbf{Orthogonal control of quantum dots in a double quantum well structure and vertical initialization and readout.} 
    \textbf{a} Top panel is a false-coloured scanning electron microscope (SEM) image of a device nominally identical to the one used in the experiment. The quantum dots are accumulated under their respective plunger gates denoted P$_i$, with $i = 1$--$4$. The charge occupation of the lower quantum dots is primarily controlled by the dedicated PL$_i$ gate. The barrier gates B$_{ij}$ are used to modify the tunnel coupling between neighbouring quantum dots $i$ and $j$ within the same layer. A charge sensor is placed on either side of the array to read out the dot occupation in both layers.
    The inset defines the lab frame, with $z$ along the growth direction, and the magnetic field angles ($\theta$, $\phi$) referenced to it. 
    Bottom panel shows a schematic of the Ge/SiGe double quantum well structure and the corresponding dimensions of each layer. The upper dots formed under the plunger gate P$_i$ are labelled D$i$ whilst the lower dots are D$i$L.
    \textbf{b} Charge stability diagrams of the rightmost 2$\times$2 vertical dots for decreasing OL$_4$ gate voltage. From left to right, the system gradually evolves from a planar double quantum dot into a regime in which the lower quantum dot is also accumulated beneath the gate P$_4$. 
    \textbf{c} Charge stability diagram showing the simultaneous presence of all four dots occupying the vertical 2$\times$2 rightmost array. The procedure of panel \textbf{b} is repeated with gate OL$_3$ to form the lower dot D3L. 
    \textbf{d}--\textbf{e} Pauli spin blockade (PSB) readout of the vertical D4--D4L double quantum dot. \textbf{d} Charge stability diagram in the detuning ($\varepsilon_{4L}$) and total energy ($U_{4L}$) coordinates, highlighting the interdot transition $\occ{\cdot}{1}{\cdot}{1} \rightarrow \occ{\cdot}{2}{\cdot}{\cdot}$ of interest. The voltage configurations at which the spin manipulation (M), initialization (I) and readout (R) are performed are marked by the white points.
    \textbf{e} PSB readout histogram. Bottom: Histogram of the charge sensor peak values along the $\varepsilon_{4L}$ axis. The dashed line marks the readout point at $\varepsilon_{4L} = \SI{-15}{\milli\volt}$. Top: line cuts at the readout point after initialization (Init) and after a $\pi$-rotation ($\pi_X$), showing clear separation between spin-blocked and unblocked signal distributions.}
    \label{fig:figure_1}
\end{figure*}

We realize a bilayer qubit system by defining quantum dots in a silicon-germanium heterostructure comprising two strained germanium quantum wells separated by a \SI{10}{\nm} SiGe barrier (see Methods, Section~\ref{method:device_fab} and Fig.~\ref{fig:figure_1}a)~\cite{Ivlev2024, tidjani2025ThreeDimensionalArrayQuantum, losert2026AutomatedElectrostaticCharacterization}.
The upper and lower quantum wells are grown with different thicknesses -- approximately \SI{10}{\nm} and \SI{16}{\nm}, respectively -- and we therefore expect different confinement strengths along the growth direction~\cite{tosatoHighMobilityHoleBilayer2022a}.
Three layers of metallic gates, separated by a dielectric, are fabricated on top of the heterostructure, aiming to control up to four vertically arranged pairs of quantum dots, as shown in Fig.~\ref{fig:figure_1}a. Charge sensors are positioned at each edge of the array to determine the charge occupation in both layers and to read out the spin states by Pauli spin blockade (PSB).

The quantum dots in the upper layer, D$i$, are mostly accumulated by the plunger gates P$_i$, whereas the lower quantum dots, D$i$L, are primarily controlled by dedicated PL$_i$ gates. Barrier gates B$_{ij}$ control the tunnel coupling between neighbouring dots $i$ and $j$ within the same layer. To achieve independent control over the D$i$ and D$i$L, we employ a modular virtualization scheme extending virtualization approaches of planar systems~\cite{raoModularAutonomousVirtualization2025}, building virtual gates O$_i$ and OL$_i$ as linear combinations of the P$_i$ and PL$_i$ gates (see Methods, Section~\ref{method:virtualization}).

The accumulation of the lower quantum dot D4L from the planar D3--D4 double dot is shown in Fig.~\ref{fig:figure_1}b. As the voltage on OL$_4$ is decreased, the charge stability diagram evolves from a standard pattern for a planar double quantum dot in the upper layer (left) to an intermediate regime where upper-to-lower charge transitions become accessible (centre). Finally, a further reduction of the OL$_4$ voltage makes D4L the preferred site for hole occupation (right). An analogous tuning procedure is executed to simultaneously populate the dot D3L using the gate OL$_3$, as shown in Fig.~\ref{fig:figure_1}c. Instead of the initial planar (1,1) configuration, the resulting charge stability diagram now displays four distinct regions. Each of them represents a different distribution of two charges in the vertical 2$\times$2 quantum dot array which is framed at the bottom of Fig.~\ref{fig:figure_1}a. We denote hereafter the charge occupancy of the array using the notation $\occ{N_{D3}}{N_{D4}}{N_{D3L}}{N_{D4L}}$.

\subsection{Evidence of vertical Pauli spin blockade}

Leveraging the established orthogonal charge control in the two layers, we explore spin dynamics in the vertically stacked quantum dot array.
We start by investigating spin-dependent tunnelling events when two charges in vertically stacked dots are driven near the $\occ{\cdot}{1}{\cdot}{1}$-to-$\occ{\cdot}{2}{\cdot}{\cdot}$ interdot charge transition. 
Figure~\ref{fig:figure_1}d displays the D4--D4L double-dot charge stability diagram in the vertical detuning $\varepsilon_{4L}$ and total energy $U_{4L}$ coordinates (see Methods, Section~\ref{method:virtualization} for a detailed definition from the O$_4$ and OL$_4$ virtual gates), with labels indicating the relevant charge states.
A direction-selective latching is observed when pulsing from the centre of the $\occ{\cdot}{1}{\cdot}{1}$ charge state (manipulation point, M) towards the doubly occupied state $\occ{\cdot}{2}{\cdot}{\cdot}$ (initialization point, I). 
We interpret this as a signature of Pauli spin blockade~\cite{ono2002CurrentRectificationPauli} in our vertically stacked quantum dots, which we can exploit for single-spin initialization and readout.

We confirm this capability by successively pulsing the gate voltages from the initialization point (I), through the manipulation point (M), to the readout point (R), where we additionally probe the response of the nearby charge sensor to an RF readout pulse.
As the detuning ($\varepsilon_{4L}$) at the readout point is swept near the vertical interdot transition, two different branches appear in the sensor signal V$_{\text{RF}}$ depending on the initialized spin state (Fig.~\ref{fig:figure_1}e), analogously to what is observed in conventional planar double-dot systems~\cite{blumoff2022FastHighFidelityState, seedhousePauliBlockadeSilicon2021, kelly2026IdentificationMitigationErrors}. The top panel shows single-shot histograms of the charge-sensor response at the readout point (R), marked by the white dashed line in the bottom panel. The blue and red curves represent measurements performed directly after spin initialization and after applying a $\pi$-pulse to flip one of the spins (Section~\ref{section:benchmarking}). 
These distinct histograms confirm successful spin initialization and parity-mode readout between vertically stacked dots (detailed in Supplementary Section~\ref{supp:psb_readout}), demonstrating that such fundamental qubit primitives are preserved in bilayer heterostructures.

\section{Coherent shuttling in a double-well heterostructure}
\label{section:shuttling}
\begin{figure*}[t]
    \centering
    \includegraphics[width=\textwidth]{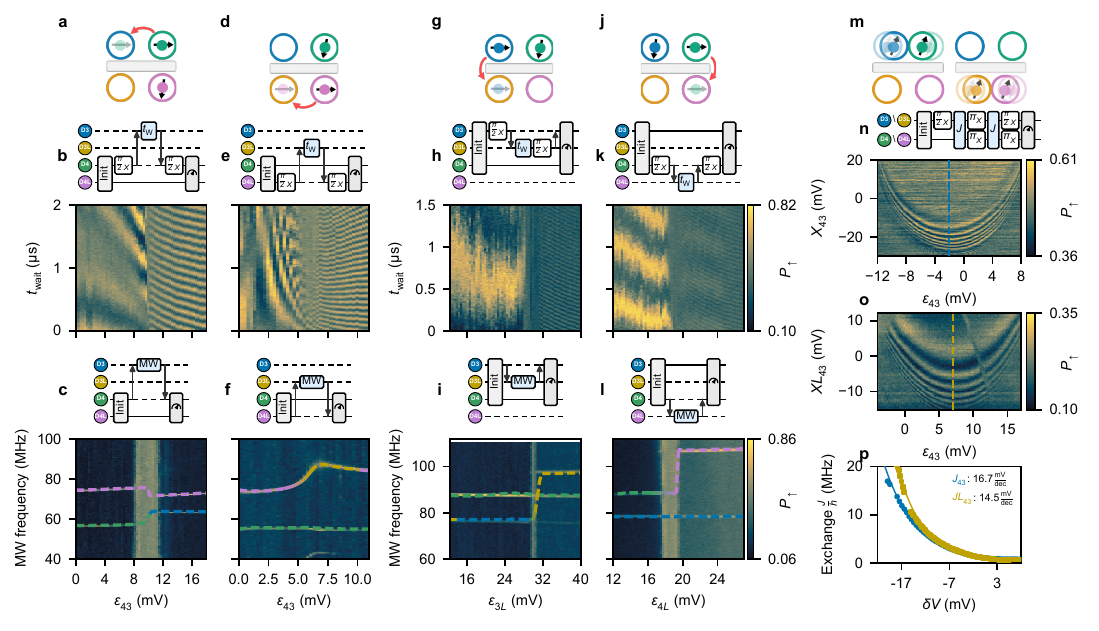}
    \caption{\textbf{Coherent spin shuttling and exchange in a vertical 2$\times$2 quantum dot array.}
    \textbf{a}, \textbf{d}, \textbf{g}, \textbf{j} Schematics of the shuttling sequences in the vertical 2$\times$2 array, indicating the initialized spin pair and the target dot for the shuttled spin (red arrow; semi-transparent spin). \textbf{a}--\textbf{c} and \textbf{d}--\textbf{f} show \textit{intra}-layer shuttling within the upper and lower quantum well layers, respectively, both along the same virtual detuning axis $\varepsilon_{43}$. \textbf{g}--\textbf{i} and \textbf{j}--\textbf{l} show \textit{inter}-layer shuttling between vertically stacked dots. \textbf{b}, \textbf{e}, \textbf{h}, \textbf{k} Coherent Ramsey oscillations measured as a function of interdot detuning across the corresponding shuttling transition. A schematic of the corresponding spin-manipulation sequence is shown above each panel. The abrupt change in oscillation frequency marks the spin transfer to the target dot. In \textbf{h} the second $\pi/2$ pulse is applied to the shuttled spin at the lower-layer site (a ``half-Ramsey'' sequence). \textbf{c}, \textbf{f}, \textbf{i}, \textbf{l} Larmor frequency evolution during the shuttling process, probed via EDSR, as a function of drive frequency and interdot detuning. The dashed lines indicate the Larmor frequency evolution extracted from the FFT of the corresponding time-resolved oscillations. \textbf{m} Schematic of the exchange experiment for the upper- and lower-layer dot pairs, D3--D4 and D3L--D4L. \textbf{n}, \textbf{o} Spin-up probability $P_\uparrow$ measured as a function of interdot detuning $\varepsilon_{43}$ and virtual barrier-gate voltage at a fixed interaction time ($t_{\mathrm{exc}}$), revealing the characteristic exchange fingerprint pattern (\textbf{n} and \textbf{o} refer to the upper and lower dot pairs, respectively). The pulse sequence, shared by both panels, is indicated on the top. \textbf{p} Exchange coupling $J/h$ as a function of virtual barrier-gate voltage for the D3--D4 and D3L--D4L pairs at the charge symmetry point, extracted from the FFT of time-resolved exchange oscillations. Curves are referenced to their onset voltage. The dashed lines in \textbf{n} and \textbf{o}, coloured as the corresponding curves in \textbf{p}, mark the detuning ($\varepsilon_{43} = \SI{-2}{\milli\volt}$ and \SI{7}{\milli\volt}, respectively) along which the time-resolved exchange oscillations were acquired. 
}
    \label{fig:figure_2}
\end{figure*}
Operating quantum dot systems in the sparse-occupancy regime has emerged as a strategy for single-spin baseband control and characterization of large arrays~\cite{Wang2024, unseld2025BasebandControlSingleelectron, ivlev2026SparseQubitOperation}.
In this context, we probe coherent spin shuttling capabilities in the vertical 2$\times$2 array by populating it with two movable hole spins at a time. The charge stability diagrams of the shuttling steps are presented in Supplementary Fig.~\ref{fig:figure_S_A}.

\subsection{Intra-layer shuttling}
\label{subsection:intralayer}

We initialize the two spins in the D4--D4L vertical pair at an in-plane magnetic field of \SI{20}{\milli\tesla}, and independently shuttle each of them to its neighbouring dot within the same layer (Supplementary Figs.~\ref{fig:figure_S_B1} and \ref{fig:figure_S_B2}). We call this process \emph{intra}-layer shuttling.
Following a protocol routinely used in planar systems~\cite{RiggelenDoelman2024, yoneda2021CoherentSpinQubit}, we prepare the spin in D4 in a superposition state with a resonant X$_{\pi/2}$ pulse and shuttle it into D3. 
After idling for a time $t_\mathrm{w}$ at the new site, the spin is returned to its initial location and projected with a second X$_{\pi/2}$ pulse for readout, as illustrated in Fig.~\ref{fig:figure_2}a. The local difference in Larmor frequencies between D4 and D3 causes the spin to accumulate different phases during shuttling, manifesting as abrupt changes in the oscillation frequency in a time-resolved experiment as a function of interdot planar detuning $\varepsilon_{43}$. Figure~\ref{fig:figure_2}b shows the result of such a time-resolved experiment, confirming the coherent nature of the spin transfer between neighbouring dots (ramp-time calibration in Supplementary Fig.~\ref{fig:figure_S_B3}).
We apply an analogous protocol to shuttle the lower-layer spin from D4L to D3L (Fig.~\ref{fig:figure_2}d), and show the resulting coherent oscillations near the D4L--D3L interdot transition in Fig.~\ref{fig:figure_2}e.

To corroborate these observations, we perform qubit spectroscopy by electric dipole spin resonance (EDSR) across each investigated interdot transition. In this experiment, after initialization, both spins are subjected to a continuous microwave drive of variable frequency, allowing a direct mapping of the Larmor frequency of each qubit as a function of the detuning $\varepsilon_{43}$.
The measured spin-up probability $P_\uparrow$ as a function of drive frequency and detuning for both layers is shown in Fig.~\ref{fig:figure_2}c,f. As dashed lines, we overlay the qubit Larmor frequencies extracted via a Fast Fourier Transform (FFT) of the time-resolved oscillations in Fig.~\ref{fig:figure_2}b,e, which closely agree with the spectroscopic data.

\subsection{Inter-layer shuttling}

Next, we investigate the possibility of coherently transferring the spins across the two distinct quantum wells. We refer to this second shuttling modality as \emph{inter}-layer shuttling. 
To this end, we apply similar protocols to those employed for the \emph{intra}-layer shuttling, yet this time initializing a planar pair of spins in the D3--D4 double dot, and independently transferring one spin at a time to its respective lower-layer counterpart, D3L or D4L (Fig.~\ref{fig:figure_2}g,j).
The time-resolved oscillations and qubit spectroscopy as a function of vertical detunings upon inter-layer shuttling are displayed for both qubits in Fig.~\ref{fig:figure_2}h,k and i,l, respectively.

While the intra-layer tunnel coupling is electrostatically tunable via barrier gates, its inter-layer counterpart is primarily determined by the fixed SiGe barrier thickness of \SI{10}{\nm}. At the centre of the $\occ{\cdot}{1}{\cdot}{1}$ charge region, the residual inter-layer exchange is below our detection resolution, hinting at a low value for the vertical tunnel coupling (Supplementary Fig.~\ref{fig:figure_S_C2}, Supplementary Section~\ref{supp:exchange}). 
Adiabatic inter-layer charge transfer therefore requires ramp times of several \si{\us}, which is what we use for the spectroscopy maps in Fig.~\ref{fig:figure_2}i,l.
The time-resolved experiments shown in Fig.~\ref{fig:figure_2}h,k are instead acquired with sub-\si{\us} ramps, upper-bounded by the spin dephasing time $T_2^*$.
This comes at the cost of transferring only part of the prepared superposition and hence of a reduced oscillation contrast (Supplementary Fig.~\ref{fig:figure_S_B4}, Supplementary Section~\ref{supp:coherent_shuttling}).
A thinner SiGe barrier between the two quantum wells would increase the vertical tunnel coupling and thereby mitigate this limitation.
\begin{figure*}[t!]
    \centering
    \includegraphics[width=\textwidth]{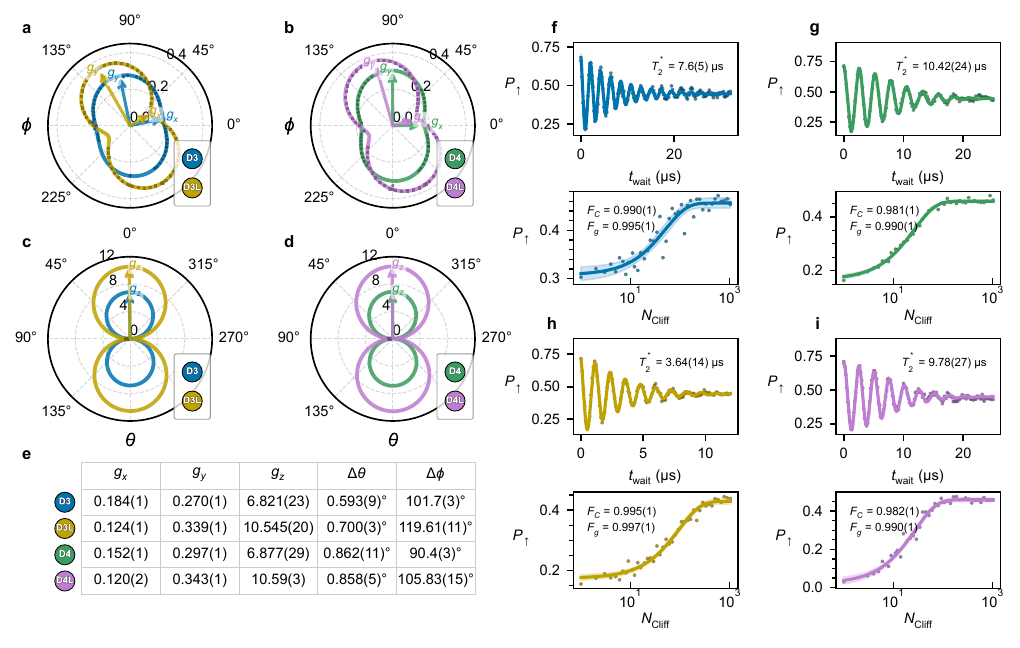}
    \caption{
    \textbf{Single-hole $g$-tensors and coherent control in a vertical 2$\times$2 spin qubit array.} 
    \textbf{a}--\textbf{b} In-plane angular dependence of the $g$-tensor for the two dots of each vertical pair, D3--D3L (\textbf{a}) and D4--D4L (\textbf{b}). The data are extracted from EDSR spectroscopy as a function of the magnetic field orientation, varying the azimuthal angle $\phi$ while keeping the polar angle fixed at $\theta=\SI{90}{\degree}$. The angles are given in the lab frame, depicted in Fig.~\ref{fig:figure_1}a (see Supplementary Section~\ref{supp:gtensor_analysis}). Dots represent experimental data, and solid lines are fits using the $g$-tensor model presented in Ref.~\cite{venitucciElectricalManipulationSemiconductor2018}, with the shaded band denoting the 2$\sigma$ confidence interval propagated from the fit covariance.
    Arrows indicate the principal axes of the $g$-tensor, coloured by dot: $g_{x}$ and $g_{y}$ in \textbf{a}, \textbf{b} and $g_{z}$ in \textbf{c}, \textbf{d}.
    \textbf{c}--\textbf{d} Out-of-plane angular dependence of each dot's $g$-tensor for the same two pairs, measured by varying the polar angle $\theta$ at fixed $\phi = \SI{-90}{\degree}$. \textbf{e} Summary table of the principal $g$-tensor components ($g_{x}$, $g_{y}$, $g_{z}$) and orientation angles for each dot. $\Delta\theta$ is the polar angle of the out-of-plane principal axis measured from the lab $z$ axis, and $\Delta\phi$ the azimuth of the in-plane principal axis carrying the larger $g$-factor, measured from the lab $x$ axis. \textbf{f}--\textbf{i} Free-induction-decay and single-qubit randomized-benchmarking measurements for a spin residing in dot D3 (\textbf{f}), D4 (\textbf{g}), D3L (\textbf{h}) and D4L (\textbf{i}). Inset labels report the extracted dephasing time $T_2^*$, average Clifford gate fidelity~$F_\mathrm{C}$ and average native gate fidelity $F_\mathrm{g}$. The shaded regions denote the 2$\sigma$ confidence interval of the fits. The magnetic field is kept at \SI{20}{\milli\tesla} ($\theta = \SI{90.75}{\degree}$, $\phi = \SI{-30}{\degree}$).
    }
    \label{fig:figure_3}
\end{figure*}
\subsection{Intra-layer exchange coupling}

To assess how effectively the barrier gates control the tunnel coupling between neighbouring dots within the same layer, we characterize the planar exchange coupling $J$ in each quantum well.
To this end, we initialize two spins at a time within the same layer, and probe their exchange interaction with a decoupled controlled-Z sequence (Fig.~\ref{fig:figure_2}m)~\cite{watson2018ProgrammableTwoqubitQuantum, reed2016ReducedSensitivityCharge, ivlev2025OperatingSemiconductorQubits}.
Figures~\ref{fig:figure_2}n,o show the characteristic exchange fingerprints for a fixed exchange time $t_{\mathrm{exc}}$, as a function of the interdot detuning $\varepsilon_{43}$ and a virtualized barrier gate, which we denote X$_{43}$ and XL$_{43}$ for the upper and lower quantum wells, respectively (see Methods, Section~\ref{method:virtualization}).
A subsequent measurement of time-resolved exchange oscillations along the charge symmetry axis of each fingerprint (Fig.~\ref{fig:figure_2}p) reveals comparable and independently tunable exchange coupling in both quantum well layers, with tunabilities of \SI{16.7}{\milli\volt}/dec (\SI{14.5}{\milli\volt}/dec) for the upper (lower) quantum well, confirming that the exchange control required for intra-layer two-qubit gates is available in a bilayer architecture (Supplementary Fig.~\ref{fig:figure_S_C1}).
\section{Single-qubit characterization in a vertical 2\texttimes2 array}
\label{section:benchmarking}

\begin{figure*}[t!]
    \centering
    \includegraphics[width=\textwidth]{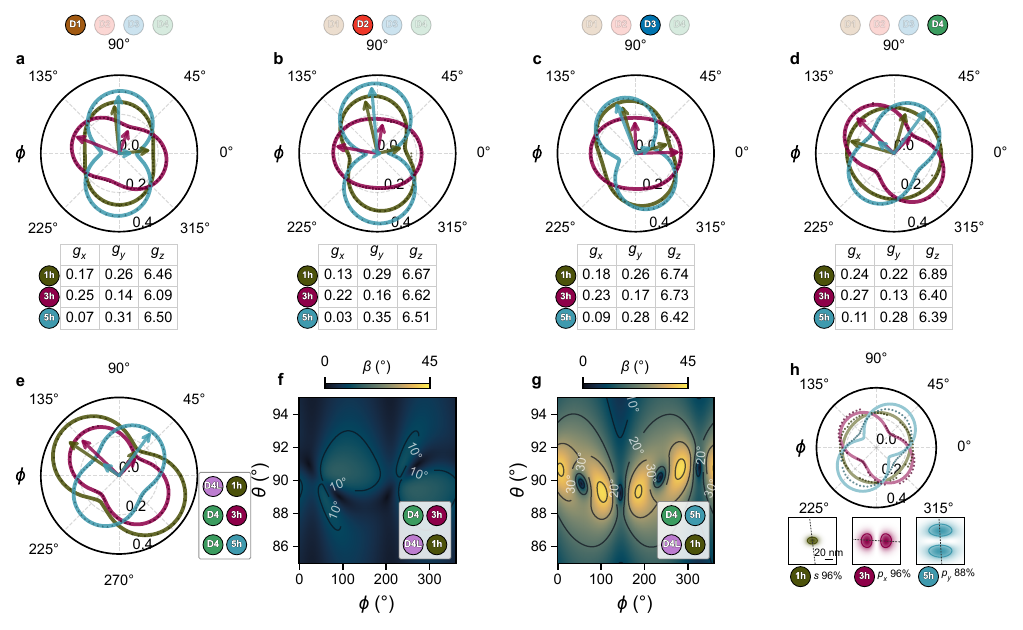}
    \caption{
    \textbf{Impact of the hole occupancy on the $g$-tensor anisotropy.}
    \textbf{a}--\textbf{d} In-plane angular dependence of the $g$-tensor measured for $N = 1$, $3$ and $5$ holes in each upper-layer quantum dot (D1 to D4), with the magnetic field orientation varied by $\phi$
    at $\theta = \SI{90}{\degree}$. Arrows indicate the in-plane principal axes of the $g$-tensor. The table below each panel summarizes the extracted principal components ($g_x$, $g_y$, $g_z$); uncertainties and tilt angles are given in Supplementary Table~\ref{suptab:g_fig4}. \textbf{e} In-plane angular dependence of the $g$-tensor for the vertically stacked D4--D4L pair, comparing D4L at 1-hole occupancy with D4 at 3- and 5-hole occupancies. \textbf{f}, \textbf{g} Misalignment angle $\beta$ between the spin quantization axes of D4L ($1h$) and D4, as a function of the magnetic field orientation ($\theta$, $\phi$), for D4 at 3-hole \textbf{f} and 5-hole \textbf{g} occupancies (Supplementary Section~\ref{supp:beta}). The colour scale encodes $\beta$ and the overlaid contours mark iso-$\beta$ lines; the schematic (D4 above D4L) denotes the compared dot pair. Hole occupancies are indicated by the numbers inside the coloured markers. \textbf{h} Modelled in-plane $g$-factor anisotropy of D4 for each occupancy (light solid lines), compared with the measured data of \textbf{d} (dotted lines). Below, the computed ground-state hole density for each occupancy, labelled with its dominant orbital character.
    }
    \label{fig:figure_4}
\end{figure*}

Qubit properties in germanium quantum dots are governed by a broad range of physical parameters, including heterostructure-dependent contributions such as heavy-hole–light-hole mixing, strain, and interface defects. Gate electrodes introduce additional confinement potential and shear strain effects~\cite{abadillo-urielHoleSpinDrivingStrainInduced2023, bosco2021SqueezedHoleSpin}. 
The hole spin $g$-tensor can probe  the combination of these effects and has been extensively characterized in planar Ge/SiGe devices~\cite{Hendrickx_2024, seidlerSpatialUniformityGtensor2025}. 
Here, we measure the hole spin $g$-tensor across both quantum wells, providing further experimental insight into the role of the quantum well thickness, proximity to the gate electrodes, and strain environment in determining key properties of the qubit.

Leveraging shuttling control in the vertical 2$\times$2 quantum dot array, we measure the spin resonance frequency $f_L$ as a function of magnetic field orientation at each location. 
From this, we extract the effective spin $g$-factor $g^* = hf_L/(\mu_B|\mathbf{B}|)$, where $h$ is the Planck constant, $\mu_B$ the Bohr magneton and $\mathbf{B}$ the applied magnetic field. We reconstruct the $g$-tensor following the formalism of Refs.~\cite{venitucciElectricalManipulationSemiconductor2018, Bassi_2026}, as detailed in Supplementary Section~\ref{supp:gtensor_analysis}. 
The in-plane and out-of-plane $g$-factor anisotropies for each quantum dot are displayed in Fig.~\ref{fig:figure_3}a,b and c,d, respectively, with experimental data shown as dots, and fits to the $g$-tensor model as solid lines. A summary of the extracted principal components and principal-axis orientations for each $g$-tensor is provided in Fig.~\ref{fig:figure_3}e. 

Notably, a similar in-plane $g$-factor anisotropy is observed in both layers, whereas the out-of-plane principal $g$-factor (denoted $g_z$) is markedly larger in the lower-layer dots D3L and D4L. We attribute the larger $g_z$ in the lower layer to the weaker confinement of the lower-layer dots, vertically from the thicker quantum well and laterally from the larger distance to the gate electrodes, and we reproduce the measured $g$-tensors with a microscopic model (Supplementary Section~\ref{supp:theory-microscopic}). 
The \textit{inter}-layer $g_z$ difference significantly exceeds the dot-to-dot variability observed within the same layer, pointing to the quantum-well thickness and the proximity to the gate electrodes as viable tools to engineer the out-of-plane $g$-factor.

We complete the characterization of single-qubit performance at each quantum dot in the vertical 2$\times$2 array by measuring the Ramsey dephasing time $T_2^*$ and the Randomized Benchmarking (RB) average Clifford fidelity $F_\mathrm{C}$. 
All measurements are performed at an in-plane magnetic field of \SI{20}{\milli\tesla}, close to the hyperfine sweet spot~\cite{Hendrickx_2024, poggiali2026CommonDecoherenceSweetspots, Testelin_2009, fischer2008SpinDecoherenceHeavy}; the results are summarized in Fig.~\ref{fig:figure_3}f--i. 
We find the four qubits to exhibit dephasing times from \SIrange{3.6}{10.4}{\us}, native gate fidelities of 99\% and Clifford gate fidelities exceeding 98\%.
Crucially, the single-qubit gate fidelities show no systematic dependence on the layer, with the lower quantum well performing at least as well as the upper (Supplementary Figs.~\ref{fig:figure_S_E1} and \ref{fig:figure_S_E2}, Supplementary Table~\ref{suptab:summary_qb}).

\section{g-tensor engineering through hole occupancy} 
\label{section:multihole-g-tensors}

Hopping gates, in which single-spin rotations are achieved by shuttling a hole between two quantum dots with different quantization axes, represent a promising approach for all-baseband, high-fidelity qubit control~\cite{Wang2024}. 
Their operation relies on site-dependent $g$-tensors with substantial misalignment of their quantization axes, which, in current devices, typically arises from uncontrolled variability in confinement potential, material disorder, and strain. 
Recently, electrostatically tailoring the lateral confinement has been proposed as a disorder-robust strategy for $g$-tensor engineering~\cite{valvo2025ElectricallyTuneableVariability, martinezDisorderindependentHoleSpin, rimbach-russ2025GaplessSingleSpinQubit}, although at the cost of an increased metallic gate overhead per qubit. 
However, this approach is not naturally suited to bilayer architectures, where a similar shape of the lateral confinement in the two layers is expected to reduce the $g$-tensor misalignment between vertically stacked dots, thus hindering efficient vertical hopping operations.

Complementing these approaches, we show that tuning the hole occupancy of individual dots  provides a hardware-efficient and independent means of controlling local $g$-tensor anisotropies. Applicable to both bilayer and planar devices, this method offers a new strategy for engineering site-dependent quantization axes.
This approach exploits the dependence of the in-plane $g$-factor on the orbital character of the confined hole, which can be controlled via charge occupancy~\cite{sommer2026DisentanglingOrbitalConfinement, John_2025}.
To probe this effect, we repeat the angle-dependent Larmor frequency tracking protocol, described in Section~\ref{section:benchmarking}, and measure the in-plane $g$-tensor anisotropy for odd hole occupancies $N = 1$, $3$ and $5$ in each of the four upper-layer dots in our array. Vertical PSB readout remains parity-selective at all these occupancies (Supplementary Fig.~\ref{fig:figure_S_D3}).

In all four dots, the in-plane principal axes of the $g$-tensor at $N = 3$ and $N = 5$ are strongly rotated with respect to each other (Fig.~\ref{fig:figure_4}a--d).
We attribute this rotation to the distinct orbital characters of the two ground states, which are predominantly p$_x$- and p$_y$-type, respectively, and thus pin their in-plane principal axes to orthogonal directions. A theoretical model of D4 with squeezed lateral confinement and a progressively larger dot as the hole number increases reproduces this behaviour: as holes are added, the ground state changes from s- to p$_x$- to p$_y$-type, consistent with the measured rotation of the in-plane principal axes (Fig.~\ref{fig:figure_4}h and Supplementary Section~\ref{supp:theory-multihole-gtensor}).

Importantly, changing the hole occupancy of a given dot leaves the $g$-tensor of both its horizontal and  vertical neighbours unchanged, as shown in Supplementary Section~\ref{supp:gtensor-filling}. This locality ensures that occupancy-based $g$-tensor engineering is site-selective and compatible with hopping operations in bilayer architectures. 
To quantify the practical implication for vertical hopping gates, Fig.~\ref{fig:figure_4}f,g shows the misalignment angle $\beta$ between the Larmor vectors of the D4 and D4L dots as a function of the magnetic field orientation for different hole occupancies. For an in-plane magnetic field, loading D4 from three to five holes increases $\beta$ by up to \SI{30}{\degree}, to values approaching \SI{45}{\degree}, the misalignment at which a vertical hopping gate between D4 and D4L would produce a $\pi/2$ rotation in a single round trip~\cite{Wang2024}.

\section{Conclusion} 
In this work, we have characterized and operated a vertically stacked hole spin qubit array in a bilayer germanium heterostructure. 
We demonstrate independent charge control at each site, spin readout and coherent shuttling within and between layers, and find layer- and occupation-dependent qubit properties.
Combined with comparable qubit performance in both layers of the array, these results establish multilayer quantum well systems as a candidate platform for high-connectivity spin qubit arrays.
To fully realize this vision, a key aspect will be to build architectures that can be operated at fixed tunnel coupling, or to establish methods such as virtual gates that allow for vertical tunnel coupling control. A thinner inter-layer SiGe barrier alone, which can be further engineered in strain and composition, would already allow single-qubit operations by baseband vertical hopping between quantum dots whose quantization axes are set by their charge occupation, and two-qubit gates mediated by vertical exchange, so that each layer only needs to be sparsely occupied. Stacking qubit layers may thereby provide new ways to define and operate qubits and increase the connectivity needed for low-overhead quantum error correction.

\section*{Data availability}
The raw data and analysis supporting the findings of this study are openly available in a Zenodo repository: \url{https://doi.org/10.5281/zenodo.24971196}. The code used for data analysis and figure generation is included in the same Zenodo repository.

\section*{Author contributions}
D.D., P.B., M.B. conducted the experiments. D.D. performed the analysis. D.D. designed the device, S.K. fabricated the device, L.E.A.S. and G.S. supplied the heterostructures. N.E.Y., M.J. and S.B. performed the simulation and theoretical analysis. D.D., P.B., M.B. and N.E.Y. wrote the manuscript with input from all authors. M.V. supervised the project.

\section*{Acknowledgements}
We acknowledge experimental support from M. Chan, software support from S.L. de Snoo and D. Bijl, and fruitful discussions with D. Degli Esposti, S.R. Katiraee-Far, F. Poggiali, E. Valvo and C. Ventura Meinersen, and we thank O. Benningshof, T. Orton and E. van der Wiel for cryogenic support.

\section*{Competing interests}
D.D. and M.V. are inventors on a patent application about operating spin qubits in multilayer heterostructures filed by Delft University of Technology under the application No. 4002079. M.V. and G.S. are founding advisors of Groove Quantum BV and declare equity interests. The remaining authors declare that they have no competing interests.

\section*{Funding}
We acknowledge support by the Netherlands Organization for Scientific Research through an NWO Vici grant (VI.C.242.031) and as part of Quantum Limits (project number SUMMIT.1.1016). This research was sponsored in part by the Army Research Office (ARO) under Award No. W911NF-23-1-0110 and by the Netherlands Ministry of Defence under Awards No. QuBits R23/009. The views, conclusions, and recommendations contained in this document are those of the authors and are not necessarily endorsed nor should they be interpreted as representing the official policies, either expressed or implied, of the Army Research Office (ARO) or the U.S. Government, or The Netherlands Ministry of Defence. The U.S. Government and The Netherlands Ministry of Defence are authorized to reproduce and distribute reprints for Government purposes notwithstanding any copyright notation herein.

\bibliography{references}

\section*{Methods}\makeatletter\renewcommand{\p@subsection}{}\makeatother

\subsection{Materials and device fabrication}
\label{method:device_fab}

The device is fabricated on a strained Ge/SiGe double quantum-well heterostructure, grown by reduced-pressure chemical vapour deposition on a reverse-graded silicon wafer and nominally identical to that of Ref.~\cite{tidjani2025ThreeDimensionalArrayQuantum}.
More precisely, the double quantum well consists, from the bottom up, of a \SI{16}{\nm} thick Ge bottom well, a \SI{10}{\nm} thick SiGe barrier, and a \SI{10}{\nm} thick Ge upper well (see Fig.~\ref{fig:figure_1}a for a schematic). The double well is buried under a \SI{55}{\nm} thick SiGe spacer, capped with a sacrificial Si layer. 
The device is fabricated by successive steps involving electron-beam lithography, metal evaporation, lift-off and deposition of alumina dielectric layers.
To define ohmic contacts, we first remove the Si cap using a buffered oxide etch, then evaporate a \SI{30}{\nm} thick platinum layer and contact the upper quantum well using a \SI{10}{\minute} rapid thermal anneal at \SI{400}{\celsius}, forming platinum germanosilicides. 
The ohmic layer is isolated using a \SI{7}{\nm} thick layer of aluminium oxide, grown by atomic layer deposition. 
The gate stack is then defined by successive depositions of three Ti/Pd bi-layers (with respective thicknesses of 3/17, 3/27, and 3/\SI{37}{nm}), each separated by a \SI{5}{\nm} layer of aluminium oxide. 

\subsection{Measurement setup}
\label{method:meas_setup}

The experiments are performed in a Bluefors LD400 dilution refrigerator with a base temperature of approximately \SI{12}{\milli\kelvin}.
Unless otherwise specified, all measurements are acquired in a \SI{20}{\milli\tesla} magnetic field, generated by a 1-1-\SI{1}{\tesla} superconducting vector magnet, operated in driven mode.

The device is glued with GE varnish to a copper plate in direct thermal contact with the mixing chamber, and wire-bonded to an in-house printed circuit board (PCB).
DC and AC signals are combined on the PCB through bias-tees.
 
DC signals for voltage biases are supplied by a battery-powered home-built voltage source module (IVVI D5a) and are filtered at multiple stages in the dilution refrigerator.
AC signals are generated by nine 4-channel Qblox QCM modules and are attenuated both at room temperature (\SI{6}{\decibel}) and inside the refrigerator (\SIrange{9}{15}{\decibel}).
All pulse sequences are programmed, compiled and generated on the hardware using the \texttt{core\_tools} (\url{https://gitlab.tudelft.nl/qutech-qdlabs/core_tools}), \texttt{pulse\_lib} (\url{https://gitlab.tudelft.nl/qutech-qdlabs/pulse_lib}) and \texttt{qconstruct} Python libraries.

As mentioned in the main text, spin-qubit readout relies on spin-to-charge conversion and charge sensing, the latter performed through RF reflectometry. 
The device is equipped with two single-hole transistors (SHTs), one at each end of the array. Each SHT has one of its ohmic contacts connected to an off-chip NbTi inductor of a few \si{\micro\henry}, forming an LC tank circuit. The two resonance frequencies lie in the range \SIrange{110}{160}{\MHz}. The tank circuits are connected to a common feed line on the PCB, and frequency multiplexing is used for the readout.

The input RF tone used to probe the tank-circuit response is generated by a Qblox QRM module, with a typical amplitude of \SI{50}{\milli\volt} at the output of the QRM.  It is attenuated both at room temperature (\SI{16}{\decibel}) and throughout the dilution refrigerator (\SI{40}{\decibel}). Once reflected, the signals are amplified at the \SI{4}{\kelvin} stage by a cryogenic low-noise amplifier (Cosmic Microwave Technology CITLF3), and at room temperature by a home-built amplifier, before being demodulated and digitized by the QRM of the Qblox cluster.  

\subsection{Virtualization Scheme}
\label{method:virtualization}

\begin{table*}[t]
    \centering
    \begin{tabular*}{\textwidth}{@{\extracolsep{\fill}}l l c c c}
    \toprule
    \toprule
    \multicolumn{1}{l}{Layer} & Description & \multicolumn{1}{c}{Output gates} & \multicolumn{1}{c}{Input gates} & Transformation \\
    \midrule
    1     & Charge sensor virtualization & [\textbf{vS}, \textbf{vP}, \textbf{vPL}, \textbf{vB}] & [\textbf{S}, \textbf{P}, \textbf{PL}, \textbf{B}] & Eq.~\eqref{eq:virtual_layer_1} \\
    2     & Upper plunger gate orthogonalization & \textbf{O} & \textbf{vP} & Eq.~\eqref{eq:virtual_layer_2} \\
    3     & Lower plunger gate orthogonalization & \textbf{OL} & [\textbf{vP}, \textbf{vPL}] & Eq.~\eqref{eq:virtual_layer_3} \\
    4     & Barrier virtualization with respect to upper QDs & \textbf{X} & [\textbf{vB}, \textbf{O}] & Eq.~\eqref{eq:virtual_layer_4}\\
    5     & Barrier virtualization with respect to lower QDs & \textbf{XL} & [\textbf{vB}, \textbf{O}, \textbf{OL}] & Eq.~\eqref{eq:virtual_layer_5} \\
    6     & Total energy and detuning coordinates & [$\bm{\varepsilon}$, \textbf{U}] & [\textbf{O}, \textbf{OL}]   & Eq.~\eqref{eq:virtual_layer_6} \\
    \bottomrule
    \bottomrule
    \end{tabular*}
    \caption{\textbf{Layers of the virtualization scheme.} \textbf{S} denotes sensor plunger gates, \textbf{P} and \textbf{PL} denote upper and lower quantum dot plunger gates respectively, \textbf{B} denotes quantum dot barrier gates.}
  \label{methods_tab:virtual_gates}%
\end{table*}%

In standard planar quantum-dot (QD) devices, individual chemical potentials at each dot and interdot tunnel couplings are primarily controlled by dedicated plunger and barrier gates, respectively. 
In practice, however, capacitive crosstalk between closely spaced metallic gates means that each of them affects a range of these parameters, which complicates tuning a device to a desired operating point.
As a solution to this problem, the community has adopted \emph{virtual gates}, defined as linear combinations of physical gates, in which the information about capacitive crosstalk is encoded into the entries of a \emph{virtual matrix} that transforms from the real to the virtual gate space.
In the case of bilayer QD arrays with metallic gates only at the top of the heterostructure, vertical dot pairs are subject to much larger capacitive crosstalk than dot pairs in standard planar devices. Proper virtualization is therefore even more important for efficient device operation.

In our experiments, we follow the modular virtualization scheme based on a multilayer stack of virtual gates, first proposed in Ref.~\cite{raoModularAutonomousVirtualization2025}, which we extend and adapt to our bilayer QD array.
The full set of virtual-gate layers is summarized in Table~\ref{methods_tab:virtual_gates}.
To simplify the notation, in the following we denote with \textbf{S} the set of charge-sensor plunger gates, with \textbf{P} the set of upper-layer plunger gates, with \textbf{PL} the set of lower-layer plunger gates, and with \textbf{B} the set of barrier gates.

The first layer of virtualization addresses crosstalk between dot gates and the sensors. Specifically, it ensures that adjustments to plunger or barrier gates do not shift the position of a charge sensor’s Coulomb peaks, such that the sensor is always tuned at its most sensitive voltage point while the other voltages are swept. We encode this first layer of virtualization in the matrix $\mathrm{M}_1$, which reads:

\begin{equation} \label{eq:virtual_layer_1}
    \left[ \mathbf{vS}, \mathbf{vP}, \mathbf{vPL}, \mathbf{vB} \right] = \mathrm{M}_1 \cdot \left[ \mathbf{S}, \mathbf{P}, \mathbf{PL}, \mathbf{B} \right] \quad .
\end{equation}

In the second layer of virtualization, we take care of the (upper) plunger gate orthogonalization.
This results in a set of virtual plunger gates \textbf{O}, built such that each of them controls the chemical potential of its designated site alone. In practice, this layer of virtualization is what makes the reservoir lines in the leftmost panel of Fig.~\ref{fig:figure_1}b parallel to the coordinate axes.
Formally, we describe the transformation from the \textbf{vP} gates to the \textbf{O} gates through the matrix $\mathrm{M}_2$, such that:

\begin{equation} \label{eq:virtual_layer_2}
    \mathbf{O} = \mathrm{M}_2 \cdot \mathbf{vP} \quad .
\end{equation}

The third layer of virtualization extends the concept of orthogonal gates to the lower-layer plunger gates.
Since our tuning procedure (as illustrated in Fig.~\ref{fig:figure_1}b) populates the lower dots after the upper ones, it is convenient to orthogonalize the lower plunger gates first with respect to all the upper plunger gates, and then with respect to each other.
The resulting virtual gates are denoted as \textbf{OL} gates and their relationship to the \textbf{vPL} and \textbf{vP} gates is encoded in the matrix $\mathrm{M}_3$, as:

\begin{equation} \label{eq:virtual_layer_3}
    \mathbf{OL} = \mathrm{M}_3 \cdot \left[ \mathbf{vP}, \mathbf{vPL} \right] \quad . 
\end{equation}

In the fourth layer, we virtualize the barrier gates (\textbf{vB}) with respect to the upper dot plungers (\textbf{O}). The goal of this step is to enable independent tuning of the tunnel and exchange couplings between neighbouring sites, without affecting their charge states. We denote the resulting virtualized barrier gates with \textbf{X} (standing for \emph{exchange}), and the corresponding virtual gate matrix with $\mathrm{M}_4$, such that:

\begin{equation} \label{eq:virtual_layer_4}
    \mathbf{X} = \mathrm{M}_4 \cdot \left[ \mathbf{vB}, \mathbf{O} \right] \quad .
\end{equation}

Similarly to the third layer (in the case of plunger gates), the fifth layer extends the barrier virtualization to the lower layer plunger gates (\textbf{OL}).  The transformation is encoded in the virtual matrix $\mathrm{M}_5$, through which we define the set of \textbf{XL} gates as:

\begin{equation} \label{eq:virtual_layer_5}
    \mathbf{XL} = \mathrm{M}_5 \cdot \left[ \mathbf{vB}, \mathbf{O}, \mathbf{OL} \right] \quad .
\end{equation}

Finally, for qubit operation, PSB and shuttling, it is often convenient to work in the total energy (\textbf{U}) and detuning ($\bm{\varepsilon}$) coordinates. For each (vertical or horizontal) double-dot pair, these can be defined from the respective orthogonalized plunger gates \textbf{O} and/or \textbf{OL} through a virtual matrix $\mathrm{M}_6$ such that:

\begin{equation} \label{eq:virtual_layer_6}
    \left[ \bm{\varepsilon}, \mathbf{U} \right] = \mathrm{M}_6 \cdot \left[ \mathbf{O}, \mathbf{OL} \right] \quad . 
\end{equation}

Equation~\eqref{eq:virtual_layer_6} generalizes the well-known relations $\varepsilon_{ij} = (\mathrm{O}_i - \mathrm{O}_j)/2$ and $U_{ij} = (\mathrm{O}_i + \mathrm{O}_j)/2$, expected for a perfectly symmetric double-dot system with (orthogonal) plunger gates O$_i$ and O$_j$. The in-plane pair realizes that symmetric detuning, as given in Supplementary Eq.~\eqref{eq:det_inplane}.
For a vertical dot pair, with orthogonal plunger gates O$_i$ and OL$_i$, the sign convention followed throughout this work is such that the detuning $\varepsilon_{iL}$ increases with $\mathrm{O}_i$ and decreases with $\mathrm{OL}_i$. The two plungers enter with unequal weights; an example of the matrix, and the reason for the weights, are given in Supplementary Eq.~\eqref{eq:det_vertical}.

Examples of the matrices $\mathrm{M}_2$--$\mathrm{M}_6$ are given in Supplementary Section~\ref{supp:virtual-matrices}.

\subsection{Use of artificial intelligence tools}

During the preparation of this manuscript, Claude (Anthropic) was used as an editorial assistant for grammar correction, and as a coding assistant to support the development of plotting scripts. All scientific content, data analysis and conclusions were generated exclusively by the authors, who take full responsibility for the integrity of the work.

\normalem
\end{document}


\title{Supplementary Information: A Vertically Stacked Semiconductor Spin Qubit Array}

\author{Dario Denora}
\affiliation{QuTech and Kavli Institute of Nanoscience, Delft University of Technology, PO Box 5046, 2600 GA Delft, The Netherlands}

\author{Pietro Borghi}
\affiliation{QuTech and Kavli Institute of Nanoscience, Delft University of Technology, PO Box 5046, 2600 GA Delft, The Netherlands}

\author{Marion Bassi}
\affiliation{QuTech and Kavli Institute of Nanoscience, Delft University of Technology, PO Box 5046, 2600 GA Delft, The Netherlands}

\author{Naoual El Yazidi}
\affiliation{QuTech and Kavli Institute of Nanoscience, Delft University of Technology, PO Box 5046, 2600 GA Delft, The Netherlands}

\author{Michèle Jakob}
\affiliation{QuTech and Kavli Institute of Nanoscience, Delft University of Technology, PO Box 5046, 2600 GA Delft, The Netherlands}

\author{Lucas E. A. Stehouwer}
\affiliation{QuTech and Kavli Institute of Nanoscience, Delft University of Technology, PO Box 5046, 2600 GA Delft, The Netherlands}

\author{Setareh Kazemzadeh}
\affiliation{QuTech and Kavli Institute of Nanoscience, Delft University of Technology, PO Box 5046, 2600 GA Delft, The Netherlands}

\author{Giordano Scappucci}
\affiliation{QuTech and Kavli Institute of Nanoscience, Delft University of Technology, PO Box 5046, 2600 GA Delft, The Netherlands}

\author{Stefano Bosco}
\affiliation{QuTech and Kavli Institute of Nanoscience, Delft University of Technology, PO Box 5046, 2600 GA Delft, The Netherlands}

\author{Menno Veldhorst}
\affiliation{QuTech and Kavli Institute of Nanoscience, Delft University of Technology, PO Box 5046, 2600 GA Delft, The Netherlands}

\date{December 9, 2026}
\maketitle

\renewcommand{\citenumfont}[1]{S#1}
\renewcommand{\bibnumfmt}[1]{[S#1]}

\begin{appendices}
\renewcommand{\appendixname}{}
\onecolumngrid

\setcounter{table}{0}
\setcounter{figure}{0}
\setcounter{section}{0}
\counterwithin*{subsection}{section}

\renewcommand{\thesubsection}{\thesection.\arabic{subsection}}\renewcommand{\thesubsubsection}{\thesubsection.\arabic{subsubsection}}\makeatletter\renewcommand{\p@subsection}{}\renewcommand{\p@subsubsection}{}\makeatother
\renewcommand{\thefigure}{S\arabic{figure}}
\renewcommand{\thesection}{\arabic{section}}
\renewcommand{\thetable}{S\arabic{table}}\renewcommand{\theequation}{S\arabic{equation}}
\renewcommand{\figurename}{Supplementary Figure}
\renewcommand{\tablename}{Supplementary Table}
\renewcommand{\appendixname}{Supplementary Section}

\let\SuppSavedContentsline\contentsline
\newcommand{\SuppTocStart}{\let\contentsline\SuppSavedContentsline}
\renewcommand{\contentsline}[4]{}%
\tableofcontents
\SuppTocStart
\addtocontents{toc}{\protect\SuppTocStart}

\newpage
\section{Virtualization and charge control} 
\label{supp:virtual_control}

\subsection{Example of virtual gate matrices} \label{supp:virtual-matrices}
As explained in Methods, Section~\ref{method:virtualization}, several layers of virtualization are required to operate a bilayer device with a limited number of gates. We give here an example of the corresponding matrices. The array was retuned several times over the course of the experiments and the virtual gate matrices were fine-tuned at each retuning, so the entries below are specific to one tuning session, whereas their structure is not.

The complete set comprises fifteen matrices. The first implements the first virtualization layer, Eq.~\eqref{eq:virtual_layer_1}, over all gate RF channels; it compensates the cross-capacitance of the various gates with respect to the sensor plunger. The plunger orthogonalization of Eqs.~\eqref{eq:virtual_layer_2} and~\eqref{eq:virtual_layer_3} is stored as a single $8\times8$ transformation acting on the virtualized plungers of both layers. Two additional matrices virtualize the barrier gates with respect to the orthogonal plungers, one per layer, and three more orthogonalize the screening gates and the auxiliary electrodes surrounding each dot. The remaining eight matrices are $2\times2$ transformations used to define the detuning and total energy as per Eq.~\eqref{eq:virtual_layer_6}, one for each dot pair.

All transformations are stored in the real-to-virtual direction set by Eq.~\eqref{eq:virtual_layer_1}, in which the rows of a matrix are labelled by the virtual gates it produces and its columns by the gates it takes as input. Since the virtual gate voltages are set during the experiment, Tables~\ref{suptab:vgm_plunger} and~\ref{suptab:vgm_barrier} instead display the inverted transformations, which are the ones the control hardware applies. Each column shows the voltages applied to the gates
indicated in the leftmost column, when the virtual gate heading that column is stepped by \SI{1}{\milli\volt}.

\begin{table*}[!ht]
\centerline{
\begin{tabular}{|l|rrrrrrrr|}
\hline
 & $\mathrm{O}_1$ & $\mathrm{O}_2$ & $\mathrm{O}_3$ & $\mathrm{O}_4$ & $\mathrm{OL}_1$ & $\mathrm{OL}_2$ & $\mathrm{OL}_3$ & $\mathrm{OL}_4$ \\
\hline
$\mathrm{vP}_1$ & 1 & -0.188 & 0 & 0 & -0.250 & -0.200 & -0.050 & 0 \\
$\mathrm{vP}_2$ & -0.180 & 1 & -0.139 & 0 & -0.060 & -0.300 & -0.050 & 0 \\
$\mathrm{vP}_3$ & 0 & -0.160 & 1 & -0.310 & 0 & -0.050 & -0.405 & 0.030 \\
$\mathrm{vP}_4$ & 0 & 0 & -0.248 & 1 & 0 & -0.050 & -0.071 & -0.364 \\
$\mathrm{vPL}_1$ & 0 & 0 & 0 & 0 & 1 & 0 & 0 & 0 \\
$\mathrm{vPL}_2$ & 0 & 0 & 0 & 0 & 0 & 1 & 0 & 0 \\
$\mathrm{vPL}_3$ & 0 & 0 & 0 & 0 & 0 & 0 & 1 & 0 \\
$\mathrm{vPL}_4$ & 0 & 0 & 0 & 0 & 0 & 0 & 0 & 1 \\
\hline
\end{tabular}}
\caption{\textbf{Example of the inverted matrix responsible for the plunger orthogonalization.} Each column lists the voltages applied to the virtualized plungers of the upper ($\mathrm{vP}_i$) and lower ($\mathrm{vPL}_i$) layer when the orthogonal plunger heading the column is stepped by \SI{1}{\milli\volt}; entries are expressed in \si{\milli\volt}.}
\label{suptab:vgm_plunger}
\end{table*}

The two virtualization matrices used to control exchange within the upper and within the lower layer are shown together in Table~\ref{suptab:vgm_barrier}. Since the lower layer has no dedicated barrier electrodes, both the upper-layer barriers $\mathrm{X}_{ij}$ and their lower-layer counterparts $\mathrm{XL}_{ij}$ effectively act on the same three physical barrier gates $\mathrm{B}_{12}$, $\mathrm{B}_{23}$ and $\mathrm{B}_{34}$, named after the dot pair they separate (so that $\mathrm{X}_{ij}$ and $\mathrm{XL}_{ij}$ act on $\mathrm{B}_{ji}$), and differ only in the compensation applied to the plungers. A voltage step of $\mathrm{X}_{ij}$ holds the dot potentials of the upper layer, whereas a step of $\mathrm{XL}_{ij}$ compensates the effect on the lower. $\mathrm{X}_{43}$ and $\mathrm{XL}_{43}$ are the virtual barriers used for the exchange measurements of Fig.~\ref{fig:figure_2} and Section~\ref{supp:exchange}.

\begin{table*}[!ht]
\centerline{
\begin{tabular}{|l|rrrrrr|}
\hline
 & $\mathrm{X}_{21}$ & $\mathrm{X}_{32}$ & $\mathrm{X}_{43}$ & $\mathrm{XL}_{21}$ & $\mathrm{XL}_{32}$ & $\mathrm{XL}_{43}$ \\
\hline
$\mathrm{vB}_{12}$ & 1 & 0 & 0 & 1 & 0 & 0 \\
$\mathrm{vB}_{23}$ & 0 & 1 & 0 & 0 & 1 & 0 \\
$\mathrm{vB}_{34}$ & 0 & 0 & 1 & 0 & 0 & 1 \\
$\mathrm{O}_1$ & -0.808 & -0.100 & 0 & -0.808 & -0.100 & 0 \\
$\mathrm{O}_2$ & -0.400 & -0.300 & 0 & -0.400 & -0.300 & 0 \\
$\mathrm{O}_3$ & 0 & -0.600 & -0.680 & 0 & -0.700 & -0.550 \\
$\mathrm{O}_4$ & 0 & -0.200 & -0.900 & 0 & -0.200 & -0.900 \\
$\mathrm{OL}_1$ & 0 & 0 & 0 & 0 & 0 & 0 \\
$\mathrm{OL}_2$ & 0 & 0 & 0 & 0 & 0 & 0 \\
$\mathrm{OL}_3$ & 0 & 0 & 0 & 0 & -0.220 & -0.220 \\
$\mathrm{OL}_4$ & 0 & 0 & 0 & 0 & 0 & -0.650 \\
\hline
\end{tabular}}
\caption{\textbf{Example of the inverted matrices responsible for the barrier virtualization of both layers.} Voltages applied to the virtual barrier gates $\mathrm{vB}_{ij}$ and to the orthogonal plungers, in \si{\milli\volt}, when the virtual barrier heading each column is stepped by \SI{1}{\milli\volt}. The upper-layer barriers $\mathrm{X}_{ij}$ and the lower-layer barriers $\mathrm{XL}_{ij}$ drive the same physical electrodes and differ in the plunger compensation, which for $\mathrm{XL}_{ij}$ extends to the lower layer. }
\label{suptab:vgm_barrier}
\end{table*}

The last layer converts a pair of orthogonal plungers into the detuning ($\varepsilon$) and total energy ($U$) coordinates of the corresponding double dot. For the in-plane pair D3--D4, which defines the axis $\varepsilon_{43}$ of Fig.~\ref{fig:figure_2}, the detuning keeps the symmetric form anticipated in Methods, Section~\ref{method:virtualization},

\begin{equation}
\begin{pmatrix} \varepsilon_{43} \\ U_{43} \end{pmatrix}
= \begin{pmatrix} 0.5 & -0.5 \\ 0.4 & 0.6 \end{pmatrix}
\begin{pmatrix} \mathrm{O}_4 \\ \mathrm{O}_3 \end{pmatrix} ,
\label{eq:det_inplane}
\end{equation}
whereas for the vertical pair D4--D4L, which defines the axis $\varepsilon_{4\mathrm{L}}$ used throughout this work,
\begin{equation}
\begin{pmatrix} \varepsilon_{4\mathrm{L}} \\ U_{4\mathrm{L}} \end{pmatrix}
= \begin{pmatrix} 0.7 & -0.3 \\ 0.8 & 0.2 \end{pmatrix}
\begin{pmatrix} \mathrm{O}_4 \\ \mathrm{OL}_4 \end{pmatrix} .
\label{eq:det_vertical}
\end{equation}
In the latter case, the two plungers enter the vertical detuning of Eq.~\eqref{eq:det_vertical} with unequal weights, which compensate for the different lever arms of the two quantum wells, as the lower well lies further from the gate stack.
In practice, the detuning axis is set perpendicular to the measured vertical interdot transition, rather than at \SI{45}{\degree} in the $(\mathrm{O}_4, \mathrm{OL}_4)$ plane.

To demonstrate the effectiveness of the developed virtualization scheme, we provide animated charge stability diagrams of the vertical 2$\times$2 array in virtual gate coordinates as Supplementary Video 1. Each of its 21 frames is the charge stability diagram of D3--D4 in the virtual gates $\mathrm{O}_4$ and $\mathrm{O}_3$, recorded at one value of the lower-dot virtual gate $\mathrm{OL}_4$ between 0 and \SI{-60}{\milli\volt} (steps of \SI{3}{\milli\volt}); the loading lines of D3 stay in place throughout the transition from D4 to D4L.

\section{Coherent shuttling within the 2\texttimes2 array} 
\label{supp:coherent_shuttling}

This section reports the methods supporting Fig.~\ref{fig:figure_2} of the main text. We first describe the intermediate voltage points, or pre-shuttling points, used to ease specific interdot transitions and follow how the Larmor frequency of each spin evolves along the ramp towards such a point (Section~\ref{supp:shuttling-points}). We next present the Ramsey sequence performed on the spectator spin, which complements Fig.~\ref{fig:figure_2} of the main text (Section~\ref{supp:subsec:fig2}). Finally, we describe the calibration of the ramp times during shuttling, within and across the quantum wells (Section~\ref{supp:shuttling-ramptimes}).

\subsection{Shuttling setpoints and pre-shuttling points}
\label{supp:shuttling-points}
\begin{figure*}
    \centering
    \includegraphics[height=0.8\textheight]{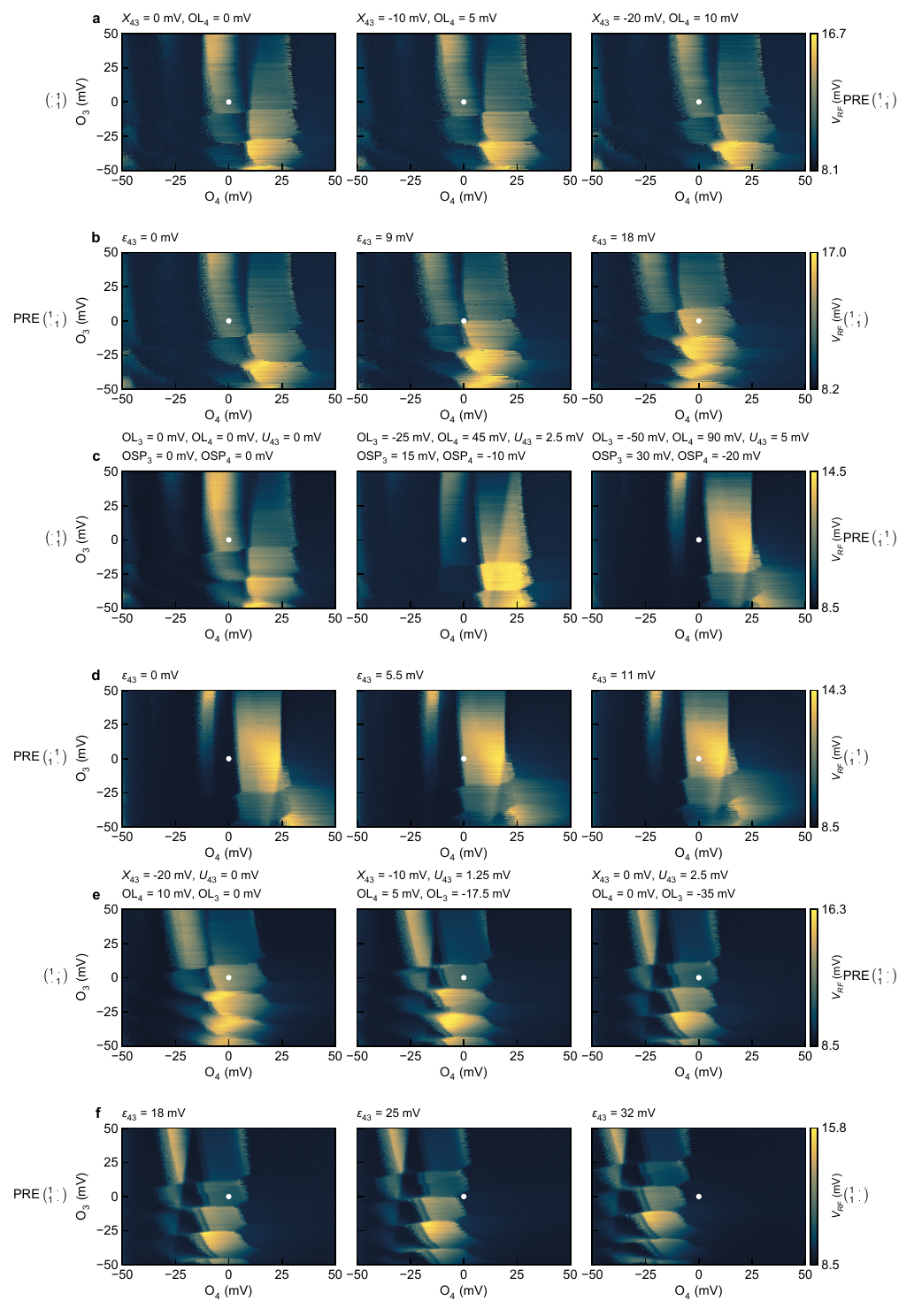}
    \caption{
    \textbf{Charge stability diagrams during the complete shuttling sequence for different shuttling protocols.} Sensor signal $V_\mathrm{RF}$ measured during the shuttling sequence as a function of the virtual plunger gates $\mathrm{O}_4$ and $\mathrm{O}_3$.
    From left to right, the charge stability diagram evolves as the voltages are swept according to the shuttling sequence. The pulse amplitudes applied to the virtual gates, in mV, are written above each diagram. In each row, the charge configuration before the step is given on the left and the configuration after it on the right. The occupancy of each dot is displayed as $\occ{N_{D3}}{N_{D4}}{N_{D3L}}{N_{D4L}}$ and the prefix ``PRE'' marks the pre-shuttling points. The white dots mark the DC voltage settings. \textbf{a}, \textbf{b}, Transfer of the upper spin from D4 to D3, starting from the vertical pair D4--D4L. \textbf{c}, \textbf{d}, Transfer of the lower spin from D4L to D3L, starting from the vertical pair D4--D4L. \textbf{e}, \textbf{f}, Diagonal configuration to left vertical pair (D3--D3L), moving the lower spin from D4L to D3L while the upper spin remains in D3.
    }
    \label{fig:figure_S_A}
\end{figure*}

During the shuttling procedure, intermediate voltage points, referred to as pre-shuttling points (PRE), are used to ease the crossing of specific interdot transitions. The complete shuttling sequence comprises two steps: the gate voltages are swept (i) from the manipulation point to the pre-shuttling point and (ii) from the pre-shuttling point to the targeted final charge state. Charge stability diagrams measured at every shuttling step are shown in Fig.~\ref{fig:figure_S_A}, in which the white dot marks the DC voltage conditions, defined as the centre of each diagram.

\begin{figure*}
    \centering
    \includegraphics[width=\textwidth]{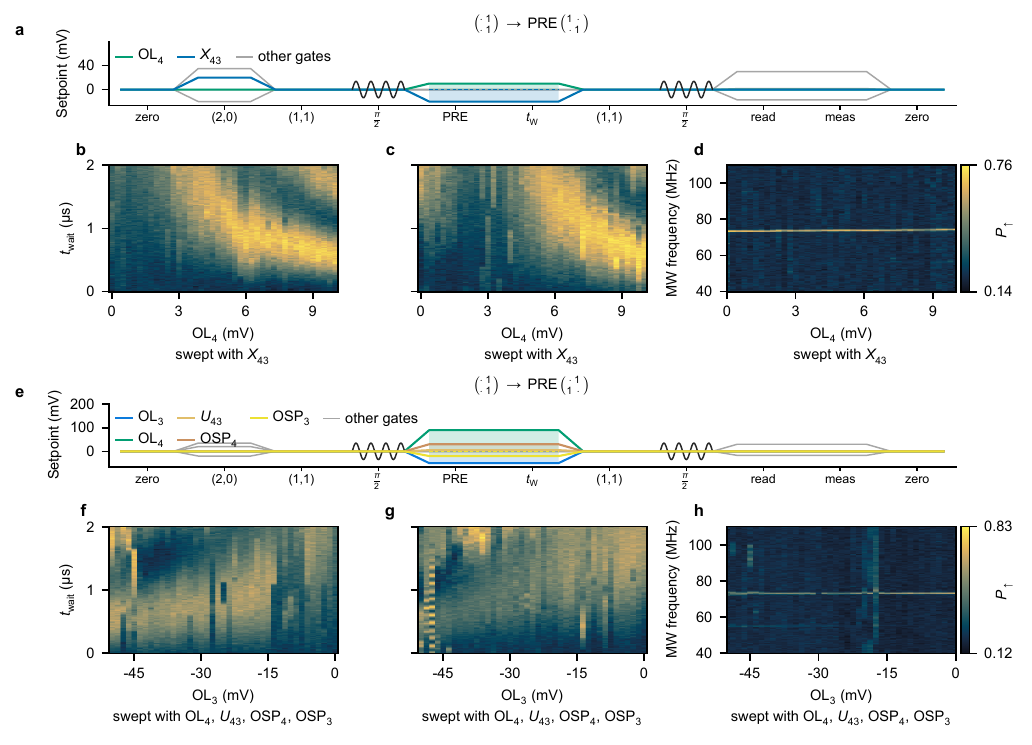}
    \caption{
    \textbf{Phase and Larmor frequency evolution from the manipulation to the pre-shuttling point.} After both spins are initialized in the vertical pair D4--D4L, the gate voltages are ramped from the manipulation point to a pre-shuttling point. The horizontal axis represents the combined gate voltages swept during the first stage of the shuttling sequence. Each row is labelled with the charge configuration it starts from and the pre-shuttling point it moves towards. The voltage set points are the same as in Fig.~\ref{fig:figure_2}. OSP$_3$ and OSP$_4$ are the virtual screening gates of dots D3 and D4 (Section~\ref{supp:virtual-matrices}).
    \textbf{a}, \textbf{e}, Voltage waveforms to perform Ramsey phase evolution from the manipulation point to the pre-shuttling point. The gates ramped towards the pre-shuttling point are coloured and labelled, all remaining gates are grey, and the shaded areas represent the varying wait time.
    \textbf{b}, \textbf{c}, \textbf{f}, \textbf{g}, Spin-up probability $P_\uparrow$ as a function of the wait time and the combined gate voltages, measured on the spin in D4 (\textbf{b}, \textbf{f}) and on the spin in D4L (\textbf{c}, \textbf{g}).
    \textbf{d}, \textbf{h}, EDSR spectroscopy over the same voltage range, with $P_\uparrow$ plotted against the frequency of a \SI{10}{\micro\second} chirped microwave drive.
    All data are taken at $|\mathbf{B}| = \SI{20}{\milli\tesla}$, applied at $\theta \simeq \SI{90.75}{\degree}$ and azimuth $\phi \simeq \SI{-30}{\degree}$ in the lab frame (Section~\ref{supp:gtensor_analysis}). 
    }
    \label{fig:figure_S_B1}
\end{figure*}

The manipulation point (the voltage conditions at which the X$_{\pi/2}$ pulses are applied) and the pre-shuttling point are separated by a few tens of millivolts in the virtual gate space, over which the Larmor frequency of both spins may change owing to the gate dependence of the $g$-tensor. We monitor this change with Ramsey measurements and electric dipole spin resonance (EDSR) spectroscopy. The results are shown in Fig.~\ref{fig:figure_S_B1} for the two pre-shuttling points used in the shuttling sequences of the main text.

\subsection{Ramsey shuttling oscillations of the spectator spin} 
\label{supp:subsec:fig2}

Figure~\ref{fig:figure_2} of the main text shows the Ramsey phase evolution when a spin is transferred from one quantum dot to another. At the same time the spectator spin, used only for initialization and readout, experiences a change of its electrostatic environment caused by the voltage pulses that move the other spin. In order to corroborate the EDSR spectroscopy in Fig.~\ref{fig:figure_2}c,f,i,l with the Ramsey oscillations in Fig.~\ref{fig:figure_2}b,e,h,k, and to confirm that the spectator spin is not unintentionally shuttled, we perform a Ramsey shuttling experiment on the latter.

\begin{figure*}[ht!]
    \centering
    \includegraphics[width=\textwidth]{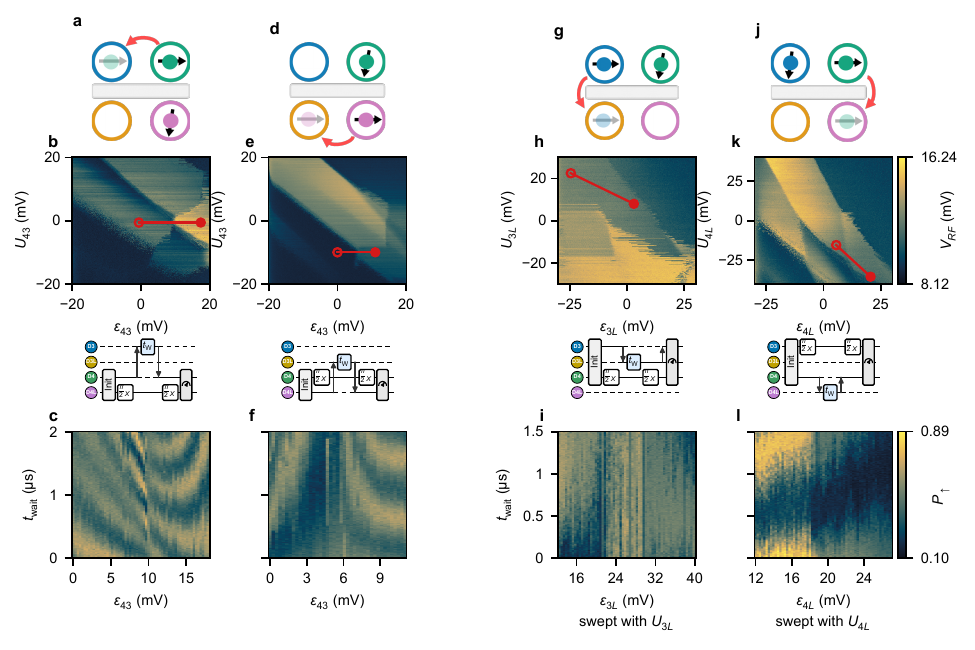}
    \caption{
    \textbf{Ramsey evolution of the spectator spin during shuttling.} Complementary data to Fig.~\ref{fig:figure_2}a--l of the main text: for each of the four shuttling sequences, the oscillations reported here are those of the spin that remains idle, whereas Fig.~\ref{fig:figure_2} shows the phase evolution of the shuttled spin.
    \textbf{a}, \textbf{d}, \textbf{g}, \textbf{j}, Schematics of the vertical 2$\times$2 array. The red arrow marks the transfer performed in that column, respectively D4 $\rightarrow$ D3, D4L $\rightarrow$ D3L, D3 $\rightarrow$ D3L and D4 $\rightarrow$ D4L. 
    \textbf{b}, \textbf{e}, \textbf{h}, \textbf{k}, Charge stability diagrams of the pair involved in each transfer, showing the sensor signal $V_\mathrm{RF}$ as a function of the detuning $\varepsilon$ and the total energy $U$. The red line marks the span of gate voltages in the corresponding Ramsey experiment shown below. The voltages are swept from the pre-shuttling point (open circle) to the targeted charge state (filled circle).
    \textbf{c}, \textbf{f}, \textbf{i}, \textbf{l}, Coherent Ramsey oscillations of the spectator spin, with $P_\uparrow$ plotted as a function of the interdot detuning and the free-evolution time. The corresponding quantum circuit is shown above each panel.
    \textbf{a}--\textbf{f} refer to intra-layer shuttling sequences, and \textbf{g}--\textbf{l} inter-layer ones. The colour bar is shared within each row.
    }
    \label{fig:figure_S_B2}
\end{figure*}

To this aim, the spectator spin is first prepared in a superposition state by an X$_{\pi/2}$ pulse and is then left to precess while the second spin is shuttled. Since the transfer modifies the electrostatic landscape, the phase accumulated by the spectator spin is correspondingly altered. Yet, in contrast to the shuttled spin, the spectator spin remains stationary, and the changes in its accumulated phase are expected to be less pronounced than those observed for the spin that moves. Once the shuttled spin has returned to its initial quantum dot, a second X$_{\pi/2}$ pulse projects the spectator spin for readout. 

Following the convention of Fig.~\ref{fig:figure_2}, panels a, d, g and j of Fig.~\ref{fig:figure_S_B2} show the explored shuttling configurations. The corresponding charge stability diagrams are displayed in panels b, e, h and k, with the open (filled) circle marking the starting (final) gate voltage point. Figure~\ref{fig:figure_S_B2}c,f,i,l finally shows the phase accumulated by the spectator spin with respect to the voltage detuning applied to shuttle the second spin. The phase variations of the spectator spin remain markedly weaker than those of the shuttled spin in Fig.~\ref{fig:figure_2}, which confirms that the spectator spin is not displaced into a different quantum dot upon either inter- or intra-layer shuttling and rather just experiences modifications of its close electrostatic environment. The Larmor frequency evolution is obtained from the Fast Fourier Transform (FFT) of these phase evolution maps~\cite{RiggelenDoelman2024, ademiDistributingEntanglementDistant2026}, and the extracted profile of the spectator spin is added to Fig.~\ref{fig:figure_2} as a dashed line. The colour code follows the main text, in which blue, green, yellow and purple refer to D3, D4, D3L and D4L respectively. Completing the Ramsey shuttling sequences on both spins confirms control over spin shuttling both within and across the two quantum wells.

\subsection{Ramp times during spin shuttling} \label{supp:shuttling-ramptimes}

In systems exhibiting a strong spin-orbit interaction, the duration of the voltage swing used to transfer a spin sets two distinct operating regimes: a diabatic one, in which the transfer triggers a hopping rotation of the spin, and an adiabatic one, in which the spin follows the local quantization axis~\cite{Wang2024}. The choice of the shuttling ramp time is therefore critical. In the sections below we present the protocols used to calibrate it, so that the transfer is adiabatic within (Section~\ref{supsec:ramptime_intra}) and across (Section~\ref{supsec:ramptime_inter}) the quantum wells. The field magnitude is kept at \SI{20}{\milli\tesla} throughout; its orientation is stated for each measurement and lies, in every case, in the plane of the dots.

\subsubsection{Ramp-time calibration for intra-layer shuttling}\label{supsec:ramptime_intra}

\begin{figure*}[!ht]
    \centering
    \includegraphics[width=\textwidth]{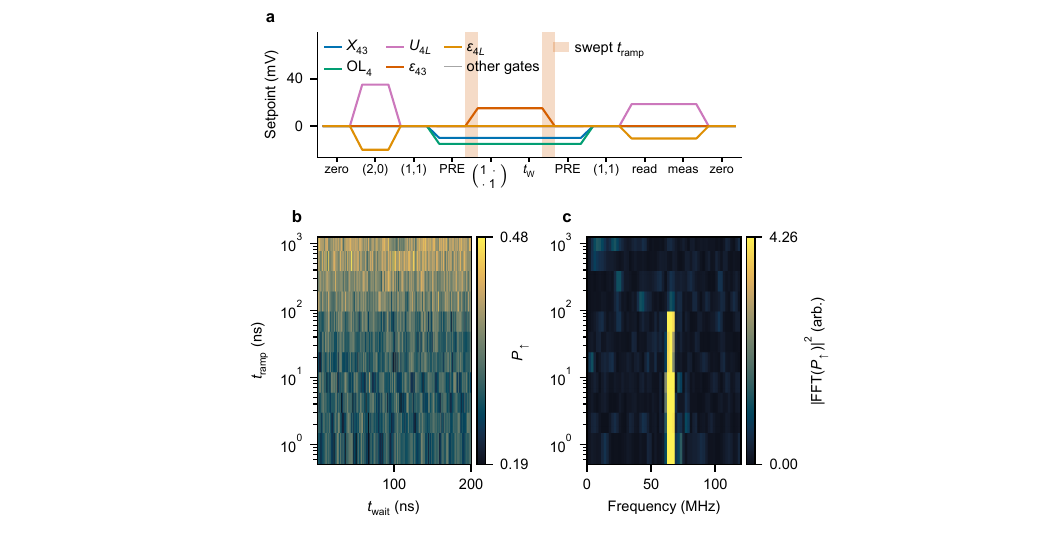}
    \caption{
    \textbf{Ramp time calibration for intra-layer shuttling.} Both spins are initialized in the vertical pair D4--D4L, and the spin in the upper layer is shuttled into D3 and back.
     \textbf{a}, Voltage sequence to perform initialization between D4 and D4L, planar transfer within the upper layer, and readout. A legend explains the colour code used to denote the main gates that are being pulsed on; all remaining gates are grey. The shaded bands mark the ramps whose duration $t_\mathrm{ramp}$ is swept.
     \textbf{b}, Spin-up probability $P_\uparrow$ as a function of the idling time $t_\mathrm{w}$ spent in D3 and the shuttling ramp time $t_\mathrm{ramp}$.
    \textbf{c}, Fast Fourier transform (FFT) of panel \textbf{b} along the idling-time axis, drawn on the same ramp-time axis. The hopping line, at the Larmor frequency of D3, keeps its weight up to $t_\mathrm{ramp} \approx \SI{100}{\nano\second}$ and vanishes beyond it, marking the crossover from diabatic to adiabatic transfer.
     }
    \label{fig:figure_S_B3}
\end{figure*}

Two control knobs are experimentally accessible to modify the degree of adiabaticity during an intra-layer shuttling process: the voltage ramp time and the tunnel coupling between the two dots involved. Both spins are first initialized in the vertical pair D4--D4L. The spin in the upper layer is then shuttled into D3, held there for a time $t_\mathrm{w}$, and returned to its initial position for readout. An example of such a voltage sequence with increasing shuttling ramp time $t_\mathrm{ramp}$ is depicted in Fig.~\ref{fig:figure_S_B3}a. Throughout this experiment, the ramp times into and out of the dot are kept equal. The data presented are taken at $|\mathbf{B}| = \SI{20}{\milli\tesla}$, with the field at $(\theta, \phi) = (\SI{90}{\degree}, \SI{-30}{\degree})$. 

Because the principal axes of D3 and D4 differ (Section~\ref{supp:gtensor_analysis}), a diabatic passage between them drives hopping oscillations of the spin, visible as a function of the idling time $t_\mathrm{w}$ in D3 in Fig.~\ref{fig:figure_S_B3}b. These oscillations occur at the Larmor frequency of the landing dot, $f_\mathrm{L}(\mathrm{D3}) \simeq \SI{65}{\mega\hertz}$. The Fourier transform of panel b, shown in Fig.~\ref{fig:figure_S_B3}c, follows it as the ramp time is increased. When the ramp time is sufficiently long ($t_\mathrm{ramp} > \SI{100}{\nano\second}$), the transfer becomes adiabatic and the hopping oscillations vanish, as expected.

\subsubsection{Ramp-time calibration for inter-layer shuttling}\label{supsec:ramptime_inter} 

In this device, the tunnel coupling between two dots residing in separate layers is primarily set by the SiGe barrier and cannot be appreciably tuned with the gate voltages. As a result, the ramp time is the only control knob acting on the degree of adiabaticity. Whenever the quantization axes of the two dots differ, a shuttled spin can exhibit hopping oscillations if the transfer is not fully adiabatic with respect to the spin degree of freedom. At the same time, in the case of (very) low tunnel coupling, a second condition emerges: the ramp time must remain long enough for the charge to be transferred. Hopping oscillations appear only for ramp times that are long enough to transfer the charge, yet short with respect to the spin degree of freedom. The presence of hopping oscillations is therefore highly dependent on the tunnel coupling across the two quantum wells. Consistent with a low inter-layer tunnel coupling, the residual exchange across the two quantum wells is below our detection resolution (Section~\ref{supp:inter-layer-exchange}).

To separate the two timescales and their consequences for spin shuttling, we probe the spin evolution with respect to the ramp time with both Ramsey measurements and EDSR spectroscopy. In both experiments the two spins initially reside in the upper quantum well, in dots D3 and D4. The data presented are taken at $|\mathbf{B}| = \SI{20}{\milli\tesla}$, with the field at $(\theta, \phi) = (\SI{90}{\degree}, \SI{-45}{\degree})$.

\begin{figure*}[!ht]
    \centering
    \includegraphics[width=\textwidth]{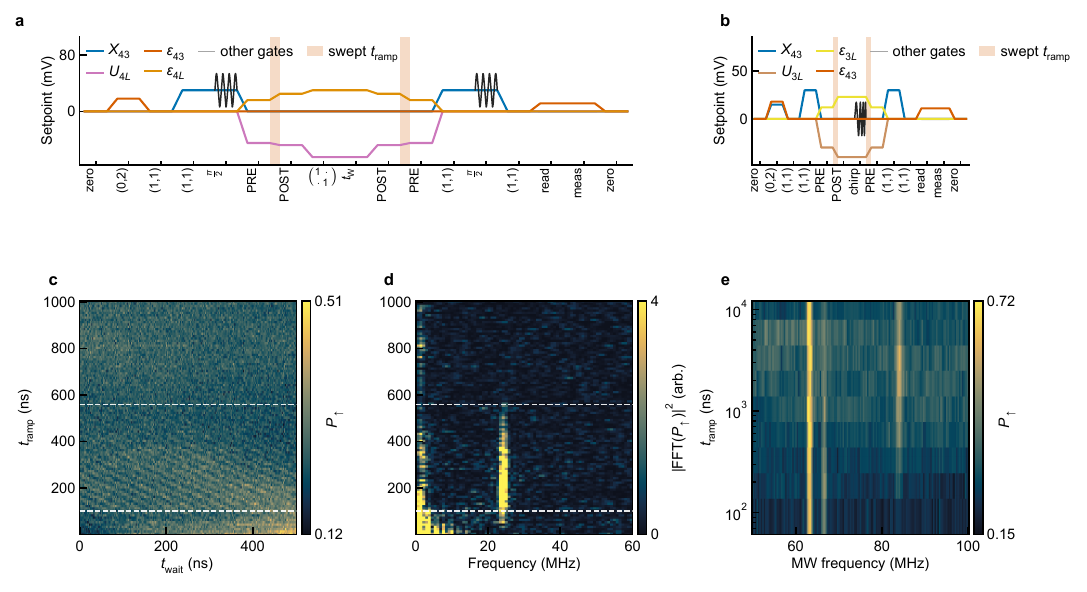}
    \caption{
    \textbf{Ramp time calibration for inter-layer shuttling.} Both spins are initialized in the upper-layer pair D3--D4, and one of them is transferred into the lower layer and back. \textbf{a}, \textbf{c} and \textbf{d} follow the D4 $\rightarrow$ D4L transfer with a Ramsey sequence; \textbf{b} and \textbf{e} follow the D3 $\rightarrow$ D3L transfer by spectroscopy.
    \textbf{a}, Voltage sequence of the Ramsey experiment: the spin in D4 is prepared in a superposition state, shuttled into D4L, held for an idling time $t_\mathrm{w}$ and returned for readout. The shaded area highlights the shuttling ramp time $t_\mathrm{ramp}$, which is varied throughout the experiment.
    \textbf{b}, Voltage sequence of the EDSR spectroscopy, in which the spin in D3 is shuttled as a basis state into D3L and a chirped drive of \SI{10}{\micro\second} is applied.
    \textbf{c}, Spin-up probability $P_\uparrow$ against the idling time $t_\mathrm{w}$ in D4L and the shuttling ramp time $t_\mathrm{ramp}$. The dashed lines separate the three regimes: no transfer, coherent transfer, and loss of coherence.
    \textbf{d}, Fast Fourier Transform of panel \textbf{c} demonstrating the vanishing Ramsey oscillations upon increasing the ramp time. The low-frequency component is attributed to the fraction of shots in which the spin is not transferred into the lower layer, because of the low tunnel coupling.
    \textbf{e}, Spin-up probability $P_\uparrow$ probed by EDSR spectroscopy as a function of the shuttling ramp time. The two resonances present at every ramp time, at \SI{63}{\mega\hertz} and \SI{66.5}{\mega\hertz}, belong to the spins remaining in the upper layer, D4 and D3 respectively; the third, at \SI{84}{\mega\hertz}, appears once the transfer into D3L succeeds.
    Data are taken at $|\mathbf{B}| = \SI{20}{\milli\tesla}$ at $(\theta, \phi) = (\SI{90}{\degree}, \SI{-45}{\degree})$.
    }
    \label{fig:figure_S_B4}
\end{figure*}

The sequence used to initialize both spins in the upper-layer dots D3 and D4 is shown in Fig.~\ref{fig:figure_S_B4}a. The spin in D4 is then prepared in a superposition state by a first X$_{\pi/2}$ pulse and shuttled into the lower-layer dot D4L. After an idling time $t_\mathrm{w}$ it is returned to D4 and projected by a second X$_{\pi/2}$ pulse for readout. Figure~\ref{fig:figure_S_B4}c shows the resulting spin-up probability against the idling time and the ramp time. In such a Ramsey experiment the oscillation frequency follows the frequency detuning between the two dots, $| f_\mathrm{L}(\mathrm{D4}) - f_\mathrm{L}(\mathrm{D4L}) | \sim  \SI{24}{\mega \hertz}$. Together with the corresponding Fast Fourier Transform (FFT) displayed in Fig.~\ref{fig:figure_S_B4}d, these data reveal three distinct shuttling regimes, delimited by the two dashed lines:

\begin{itemize}
    \item For short ramp times ($0 < t_\mathrm{ramp} < \SI{100}{\nano\second}$), no oscillations are observed, as confirmed by the absence of a frequency component around \SI{24}{\mega\hertz} in the FFT. The lack of oscillations suggests that the charge is not transferred, meaning that the ramp is too short with respect to the charge degree of freedom. 
    \item For intermediate ramp times ($\SI{100}{\nano\second} < t_\mathrm{ramp} < \SI{560}{\nano\second}$), faint Ramsey oscillations are observed. The frequency component around \SI{24}{\mega\hertz} in the FFT confirms that the spin reaches the dot in the lower layer. A second frequency component of a few megahertz is also visible and is attributed to the fraction of shots in which the charge is not transferred, which also lowers the visibility of the Ramsey oscillations. 
    \item For ramp times longer than \SI{560}{\nano \second}, the Ramsey oscillations gradually fade out as the shuttled spin loses coherence and evolves into a mixed state. 
\end{itemize}

The same three regimes can be resolved by EDSR spectroscopy, which acts on a basis state and is therefore not limited by coherence. After initialization, the spin in D3 is shuttled as a basis state into the lower-layer dot D3L and is driven for \SI{10}{\micro\second}, before being brought back to its initial position for readout. In practice, the microwave tone can drive both the shuttled and the spectator spin. The corresponding voltage sequence is displayed in Fig.~\ref{fig:figure_S_B4}b. We monitor the spin-up probability as a function of both the drive frequency and the shuttling ramp time, as shown in Fig.~\ref{fig:figure_S_B4}e. Because the state being carried is a basis state, much longer ramp times can be probed before the information is lost.

For short ramp times ($t_\mathrm{ramp} \sim \SI{100}{\nano\second}$), only two resonances are observed, at \SI{63}{\mega\hertz} and \SI{66.5}{\mega\hertz}: the first is the resonance of the spin in dot D4, the second that of the spin in dot D3. As the ramp time increases ($t_\mathrm{ramp} \gtrsim \SI{180}{\nano\second}$), the \SI{66.5}{\mega\hertz} resonance gradually fades, while a third resonance emerges at \SI{84}{\mega\hertz}. This marks the onset of the regime in which the spin, initially in dot D3, is transferred into the lower-layer dot D3L. Ramp times of a few hundred nanoseconds are therefore the shortest that transfer the charge across the SiGe barrier. For ramp times of a few microseconds, the fraction of successfully shuttled spins increases further, making this regime the more favourable one for charge transfer. 

Because the long ramp times that maximize the transfer probability across the layers are incompatible with the decoherence experienced by the spin during shuttling, we perform what we call a ``half-Ramsey'' experiment for the D3 $\rightarrow$ D3L transfer of Fig.~\ref{fig:figure_2}h. In order to shuttle the largest proportion of spins in a superposition state, the first X$_{\pi/2}$ pulse is applied in the initial dot, as before, whereas the second X$_{\pi/2}$ pulse is now applied in the landing dot. The ramp time used to shuttle into the targeted dot can then differ from the one used to shuttle back. Since the spin has already been projected onto a basis state in the lower layer, the return ramp can be considerably longer, up to tens of microseconds, without consuming the coherence time budget. This allows a longer return ramp out of the lower layer, which raises the fraction of successfully transferred coherent states and, in turn, the visibility in $P_\uparrow$ without altering the measurement outcome itself.

\section{Exchange interaction in the vertical 2\texttimes2 array} 
\label{supp:exchange}

In this section, we report on additional data and methods regarding the study of the exchange interaction in our vertical 2$\times$2 quantum dot array.
Specifically, Section~\ref{supp:intra-layer-exchange} contains supplementary data on the \emph{intra-layer exchange} interaction, beyond what is shown in Fig.~\ref{fig:figure_2} of the main text.
Next, in Section~\ref{supp:inter-layer-exchange} we report on the study of the exchange interaction between holes across the two different quantum wells (\emph{inter-layer exchange}).

\subsection{Intra-layer exchange coupling}
\label{supp:intra-layer-exchange}

\begin{figure*}[!ht]
    \centering
    \includegraphics[width=\textwidth]{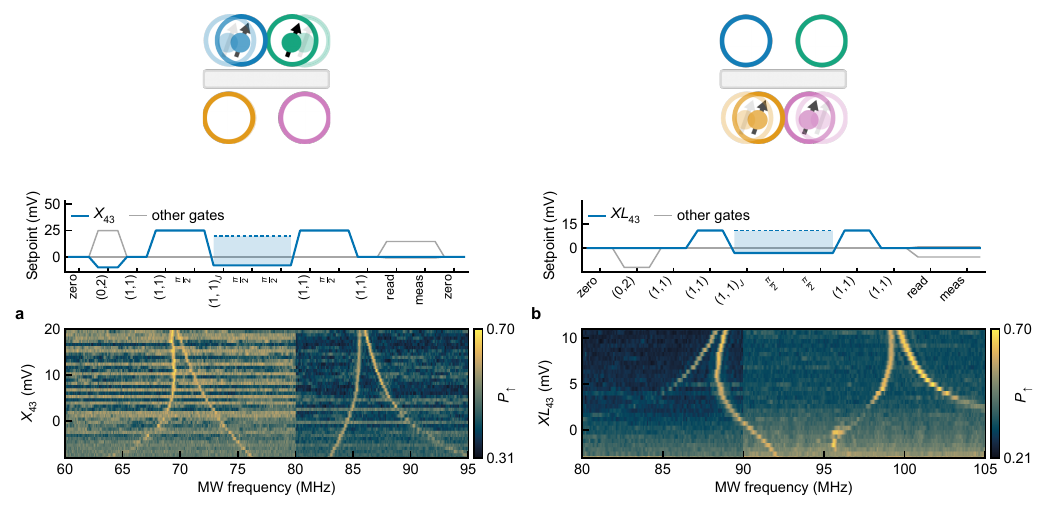}
    \caption{
    \textbf{Intra-layer exchange interaction in both quantum wells.}
    Qubit spectroscopy of the horizontal dot pairs as a function of the virtualized barrier gate, which is pulsed open while the drive is applied. The state-dependent splitting of the Larmor frequency measures the exchange interaction.
    \textbf{a}, Upper layer, pair D3--D4, against X$_{43}$.
    \textbf{b}, Lower layer, pair D3L--D4L, against XL$_{43}$.
    The schematic above each panel marks the pair that is loaded and driven: filled dots for the layer under study, open circles for the other.
    Below it, the pulse sequence that produced the map is drawn with the swept barrier voltage in colour and the remaining gates in grey; the shaded band spans the range over which the barrier is swept, and the tick labels name the successive setpoints of the sequence.
    Each panel is obtained by adding together multiple datasets, one for each combination of target and control qubit and for each basis state the control qubit is prepared in, merged onto one frequency grid.
    }
    \label{fig:figure_S_C1}
\end{figure*}

As a complement to the decoupled controlled-Z data shown in Fig.~\ref{fig:figure_2}m--o, we present here spectroscopy of D3, D4, D3L and D4L as a function of the virtualized barrier gates X$_{43}$ and XL$_{43}$ (defined in Methods, Section~\ref{method:virtualization}).
Similarly to Fig.~\ref{fig:figure_2}, these additional data were acquired by populating the 2$\times$2 array with two spins at a time (within the same layer), and by performing spin initialization and readout with planar operations.

In practice, for each horizontal dot pair (D3--D4, and D3L--D4L), we define a \emph{control} and a \emph{target} qubit. We alternately prepare the control qubit in each of its two possible basis states ($\ket{\downarrow}$ or $\ket{\uparrow}$), and then probe the Larmor frequency of the target qubit in both cases. We repeat this experiment for both the upper and the lower dot pairs, and for each combination of target and control qubit.
The results of this set of experiments are summarized in Fig.~\ref{fig:figure_S_C1}a and b, corresponding to the D3--D4 and D3L--D4L pairs, respectively.
The splitting of the target qubit's resonance frequency, depending on the prepared control-qubit basis state, results in the characteristic exchange spin-fan features clearly visible in Fig.~\ref{fig:figure_S_C1}, and provides a direct measure of the exchange interaction. 

The data shown in Fig.~\ref{fig:figure_S_C1} were not taken at exactly the same voltage and magnetic field settings as the fingerprint plots in Fig.~\ref{fig:figure_2} of the main text. 
Specifically, for these data, unlike in Fig.~\ref{fig:figure_2}, operation at the charge symmetry point is not guaranteed. As such, the two datasets cannot be compared one to one.
Rather, the data presented in this section should be considered only as further evidence of the tunability of the exchange interaction in both layers as a function of the (virtualized) barrier gate.

\subsection{Inter-layer exchange coupling}
\label{supp:inter-layer-exchange}

As highlighted in the main text and in Section~\ref{supsec:ramptime_inter}, in a bilayer quantum dot array the absence of a dedicated barrier gate makes the situation of a vertical dot pair quite different from what happens for planar pairs.
Specifically, the tunnel and exchange couplings in the vertical double dots are mainly determined by the thickness of the SiGe barrier between the two quantum wells, and thus set during the growth of the heterostructure. Nevertheless, some gate tunability for the exchange interaction can still be expected by modulating the vertical alignment of two stacked hole wavefunctions, and/or by modulating the relative detuning ($\varepsilon_{i\mathrm{L}}$) between the chemical potentials in the double dot formed by dot D$i$ and its lower counterpart D$i$L.
This is the object of study in this section, where we take as an example the D4--D4L vertical double dot, which is the closest to one of the two charge sensors and thus provides the largest readout contrast in our device.
We initialize and read out two spin qubits via vertical PSB (see Section~\ref{supp:psb_readout} for further details), and refer to the qubits hosted in D4 and D4L as Q4 and Q4L.

\subsubsection{Inter-layer exchange at the charge symmetry point}
\label{supp:inter-layer-exchange_detuning}

\begin{figure*}[!ht]
    \centering
    \includegraphics[width=\textwidth]{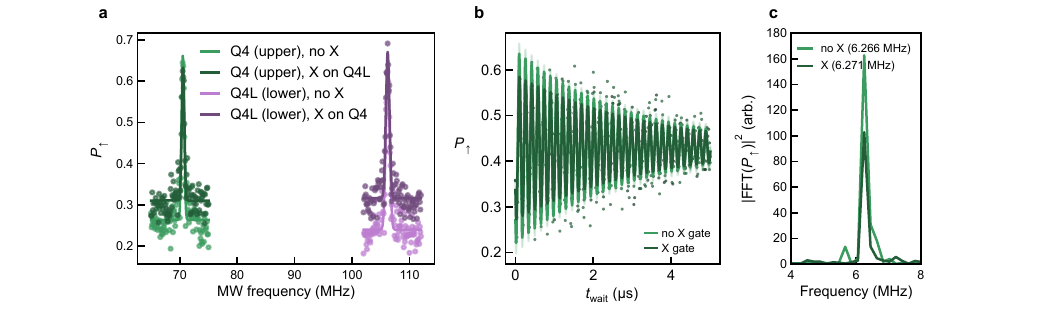}
    \caption{
    \textbf{Vertical exchange interaction at the charge symmetry point.}
    \textbf{a}, EDSR spectroscopy of the upper qubit Q4 (green, resonance at \SI{70.5}{\mega\hertz}) and of the lower qubit Q4L (purple, resonance at \SI{106.2}{\mega\hertz}), each measured without (light) and with (dark) an X gate applied to the other qubit of the pair. The two resonances share one frequency axis. Points are the measured data and solid lines are Gaussian fits, of full width at half maximum \SI{0.55}{\mega\hertz} for Q4 and \SI{0.79}{\mega\hertz} for Q4L.
    \textbf{b}, Time-resolved Ramsey oscillations of Q4, with and without an X gate applied to Q4L. Solid lines are fits to Eq.~\eqref{eq:ramsey} and the shaded band is the 2$\sigma$ confidence interval of the fit.
    \textbf{c}, Fourier transform of the two traces in \textbf{b}. The frequency quoted in the legend is the one returned by the fit in \textbf{b}.
    }
    \label{fig:figure_S_C2}
\end{figure*}

In a first experiment, we probe the residual exchange interaction between two vertically stacked hole spins at the central symmetry point of the (1,1) charge region.
In a similar way to what is described in Section~\ref{supp:intra-layer-exchange} for qubits residing in the same layer, we perform two successive rounds of spectroscopy of a (target) qubit, having prepared the other (control) qubit in each of its two basis states. The resulting qubit spectroscopies for the two possible choices of control and target qubit are shown in Fig.~\ref{fig:figure_S_C2}a.
In both cases they reveal no state-dependent shift of the resonance frequency, up to the resolution limit set by the linewidth of the EDSR resonance (\SI{0.55}{\mega\hertz} for Q4 and \SI{0.79}{\mega\hertz} for Q4L, full width at half maximum).

As a cross-check, we also perform a Ramsey-style variation of the same experiment, taking the spin in D4 (resp. D4L) as the target (resp. control) qubit. The target qubit is prepared in a superposition state by an X$_{\pi/2}$ pulse applied at the upper-layer manipulation point, and then left to evolve freely at the (1,1) charge symmetry point, for each state preparation of the control qubit.
If a sizeable exchange interaction were present between the two spins, a different oscillation frequency, depending on the control qubit state, should be observed when repeating the experiment for different idling times $t_{\text{wait}}$.
Instead, the two time-resolved Ramsey traces, shown in Fig.~\ref{fig:figure_S_C2}b and c (FFT), exhibit no clear difference, in agreement with the EDSR spectroscopy data in Fig.~\ref{fig:figure_S_C2}a. 

Fitting the four resonances of Fig.~\ref{fig:figure_S_C2}a gives state-dependent shifts of the fitted centres of \SI{41(20)}{\kilo\hertz} for Q4 and \SI{-7(23)}{\kilo\hertz} for Q4L, both within about two standard deviations of zero. We therefore conclude that the residual exchange interaction at the charge symmetry point for vertically stacked qubits is below our detection resolution, at the level of tens of \si{\kilo\hertz}.

We also investigated operating the two-spin system at higher hole occupancy in the upper dot, anticipating that the more extended wavefunctions would spread further into the SiGe barrier and thereby enhance the inter-layer exchange interaction. 
However, this approach did not lead to a significant increase in the exchange coupling, which remained of the same order of magnitude as in the (1,1) charge occupancy (data not shown).

As mentioned in the main text, we expect this shortcoming to be solvable by engineering a thinner SiGe spacer between the two quantum wells during growth.

\subsubsection{Inter-layer exchange vs. detuning}

\begin{figure*}[!ht]
    \centering
    \includegraphics[width=\textwidth]{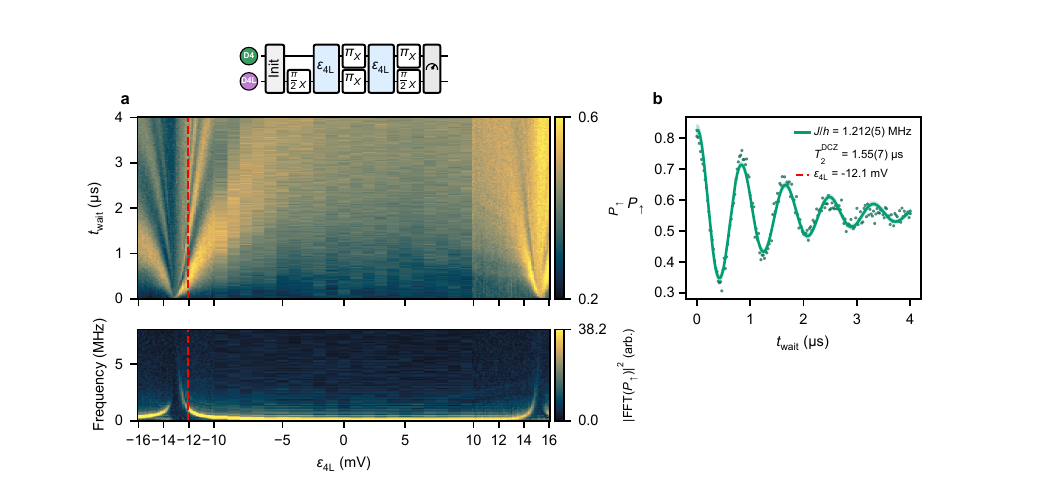}
    \caption{
    \textbf{Vertical exchange interaction as a function of the detuning $\varepsilon_{\mathrm{4L}}$.}
    \textbf{a}, Time-resolved exchange oscillations obtained through a decoupled controlled-Z sequence, as a function of the vertical detuning $\varepsilon_{\mathrm{4L}}$ between the two dots D4 and D4L. Three separately measured detuning segments, spanning \SIrange{-16}{-10}{\milli\volt}, \SIrange{-10}{10}{\milli\volt} and \SIrange{10}{16}{\milli\volt}, are stitched into one continuous axis; the central segment is sampled in \SI{1}{\milli\volt} steps and the two outer ones in \SI{0.12}{\milli\volt} steps. The vertical axis is the duration $t_\mathrm{wait}$ of each of the two exchange windows of the sequence. The strip below shares the detuning axis and is the Fourier transform of the same oscillations along the wait time axis. Across the centre of the (1,1) region the spectral weight stays in the lowest resolvable frequency bins, below the \SI{0.25}{\mega\hertz} resolution of the \SI{4}{\micro\second} record, and no exchange oscillation is observed; the weight moves to higher frequency on approaching either interdot transition. The red dashed line marks the detuning of the time-resolved oscillations shown in \textbf{b}.
    \textbf{b}, Time-resolved exchange oscillations measured at the fixed detuning $\varepsilon_{\mathrm{4L}} = \SI{-12.1}{\milli\volt}$. Points are the measured data, each averaging 1800 single-shot readouts, and the solid line is a fit to Eq.~\eqref{eq:DCZ_fit} giving $J/h = \SI{1.212(5)}{\mega\hertz}$ and $T_2^{\mathrm{DCZ}} = \SI{1.55(7)}{\micro\second}$.
    }
    \label{fig:figure_S_C3}
\end{figure*}

Being unable to tune the vertical exchange interaction to a detectable level at the charge symmetry point, we probe the presence of a vertical exchange coupling as a function of the detuning $\varepsilon_{\mathrm{4L}}$ between the two vertical dots.
As in the case of intra-layer exchange coupling, we perform, to this end, a decoupled controlled-Z sequence as a function of the detuning. For these experiments, we choose the centre of the (1,1) charge region as the manipulation point for the required single-qubit operations, having confirmed the absence of any detectable residual exchange at this point.

The result of the decoupled controlled-Z experiment is shown in Fig.~\ref{fig:figure_S_C3}a, where we plot time-resolved exchange oscillations as a function of the vertical detuning $\varepsilon_{4\mathrm{L}}$. The strip below the map is the Fast Fourier Transform (FFT) of the recorded oscillations along the wait time axis, from which the exchange coupling can be read off directly as a function of detuning.

Over a wide range of detuning, centred around the (1,1) charge symmetry point, we observe no sizeable exchange interaction between vertically stacked spins, in agreement with our observations in Section~\ref{supp:inter-layer-exchange_detuning}.
Nonetheless, exchange oscillations as fast as a few \si{\mega\hertz} start to appear when approaching the (2,0)--(1,1) and (1,1)--(0,2) interdot charge transitions.
An example of such oscillations (taken at $\varepsilon_{\mathrm{4L}} = \SI{-12.1}{\milli\volt}$) is shown in Fig.~\ref{fig:figure_S_C3}b, where each point averages 1800 single-shot readouts. 
We fit these oscillations with:
\begin{equation}
    P_\uparrow = A \cos(2 \pi J \, t_\text{wait}/h + \phi_0) \, \exp(-t_\text{wait}/T_2^{\mathrm{DCZ}}) + A_0 ,
    \label{eq:DCZ_fit}
\end{equation}
where $J$ is the exchange coupling, $t_\text{wait}$ is the duration of each of the two exchange windows, $T_2^{\mathrm{DCZ}}$ is the characteristic decay time of the oscillations, and $A$, $A_0$, and $\phi_0$ are free parameters for the amplitude, offset and initial phase.
The fit gives an oscillation frequency $J/h = \SI{1.212(5)}{\mega\hertz}$ and a decay time $T_2^{\mathrm{DCZ}} = \SI{1.55(7)}{\micro\second}$, corresponding to an exchange quality factor $Q_{\mathrm{DCZ}}= JT_2^{\mathrm{DCZ}}/h$ of $\approx$ 2, likely limited by dephasing at this largely detuned operating point and by the small exchange coupling. 

To our knowledge, this is the first demonstration of exchange control in a vertically stacked double quantum dot.

\section{Characterization of vertical Pauli spin blockade readout}
\label{supp:psb_readout}

In this work, spin qubit readout is achieved through spin-to-charge conversion by Pauli spin blockade (PSB), followed by charge readout using a radio-frequency single-hole transistor (see Methods, Section~\ref{method:meas_setup}).

To fully exploit the connectivity of our vertical bilayer device, we perform PSB initialization and readout between both horizontal and vertical dot pairs. While for horizontal pairs, in both layers, initialization and readout are akin to those of planar germanium spin qubit arrays, the consequences of the limited tunability of the tunnel and exchange couplings for vertical dot pairs remain unexplored. For these pairs, fewer control knobs are available to set the tunnel coupling, and therefore to understand the spin-to-charge conversion mechanisms involved.

We therefore study below to what extent vertical spin-to-charge conversion depends on ramp times and magnetic field orientation, which type of readout is at play, and how robust it is when the upper dot is populated with more than one hole. This section complements the discussion of Fig.~\ref{fig:figure_1}d,e in the main text.

\subsection{Dependence on ramp times and magnetic field orientation}
\label{supp:vert-PSB-ramps}

\begin{figure*}[!ht]
    \centering
    \includegraphics[width=\textwidth]{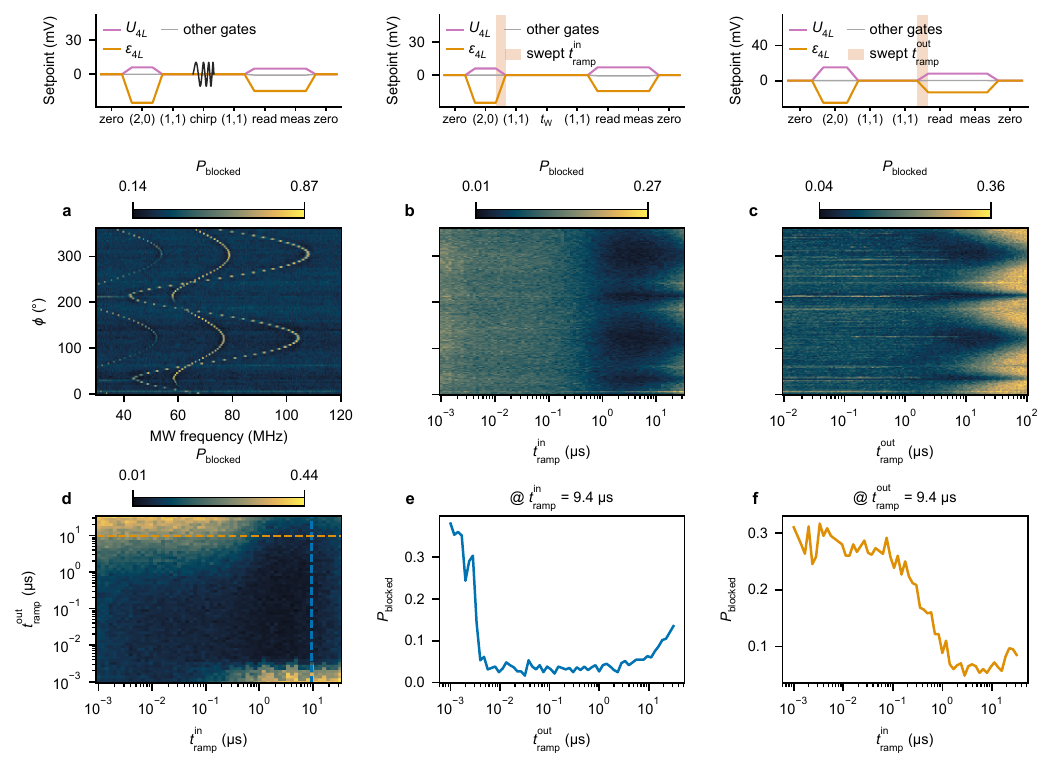}
    \caption{
    \textbf{Vertical Pauli spin blockade as a function of ramp times and magnetic field orientation.} The pulse schematic above each of \textbf{a}--\textbf{c} shows the corresponding gate trajectory, with $\varepsilon_{4L}$ in orange, $U_{4L}$ in purple and all remaining gates in grey; in \textbf{b} and \textbf{c} the shaded band marks the ramp segment that is swept.
    \textbf{a}, Qubit spectroscopy of Q4 and Q4L as a function of the field angle $\phi$ (in-plane). The largest overall Larmor frequency and the larger variability with the field angle belong to the lower qubit Q4L, whose two-photon transition is also visible at half the Larmor frequency.
    \textbf{b}, Blocked-state population $P_\mathrm{blocked}$ as a function of the ramp-in time $t_\mathrm{ramp}^\mathrm{in}$ and the azimuthal angle $\phi$, at fixed ramp-out time $t_\mathrm{ramp}^\mathrm{out} = \SI{1}{\micro\second}$.
    \textbf{c}, Blocked-state population $P_\mathrm{blocked}$ as a function of the ramp-out time $t_\mathrm{ramp}^\mathrm{out}$ and the azimuthal angle $\phi$, at fixed ramp-in time $t_\mathrm{ramp}^\mathrm{in} = \SI{2}{\micro\second}$.
    \textbf{d}, Blocked-state population $P_\mathrm{blocked}$ as a function of both ramp times, at fixed angle $\phi = \SI{0}{\degree}$. Dashed lines mark the positions of the line cuts shown in \textbf{e} and \textbf{f}.
    \textbf{e}, \textbf{f}, Line cuts of panel \textbf{d}, at fixed $t_\mathrm{ramp}^\mathrm{in} = \SI{9.4}{\micro\second}$ and at fixed $t_\mathrm{ramp}^\mathrm{out} = \SI{9.4}{\micro\second}$, respectively.
    }
    \label{fig:figure_S_D2}
\end{figure*}

As highlighted in Ref.~\cite{kelly2026IdentificationMitigationErrors}, the strong spin-orbit interaction and the $g$-tensor anisotropies make spin-to-charge conversion for hole qubits in germanium a generally non-trivial process. Specifically, the degree of adiabaticity when passing through the two singlet-triplet anticrossings (ST$_0$ and ST$_-$) generates a variety of possible schemes through which the computational spin states \{$\ket{\downarrow\downarrow}$, $\ket{\downarrow\uparrow}$, $\ket{\uparrow\downarrow}$, $\ket{\uparrow\uparrow}$\} can be mapped, at the readout point, onto the singlet S(1,1), which tunnels into the unblocked S(2,0) state, or onto the blocked triplet states \{T\textsubscript{--}(1,1), T\textsubscript{0}(1,1), T\textsubscript{+}(1,1)\}. In practice, this mapping depends on (i) the tunnel and exchange couplings in the double dot pair, (ii) the ramp times between the initialization (I), manipulation (M) and PSB readout (R) points, and (iii) the magnetic field orientation.
Together, these factors determine the resulting spin initialization and readout fidelity. Furthermore, fast decay of the blocked state T\textsubscript{0}(1,1) into the unblocked singlet state S(2,0) at the readout point can lead to a \emph{parity-mode} readout, which distinguishes the antiparallel-spin states \{S(1,1), T\textsubscript{0}(1,1)\}, both unblocked, from the parallel-spin states \{T\textsubscript{+}(1,1), T\textsubscript{--}(1,1)\}, both blocked, as opposed to \emph{singlet-triplet-mode} readout, which distinguishes S(1,1) from the three triplet states~\cite{jirovec2022DynamicsHoleSingletTriplet}.

In the following, we probe this mapping across the two layers of our heterostructure for the vertical pair of dots D4--D4L, whose charge occupancy we write as ($N_{D4}$, $N_{D4L}$). 
To this end, we initialize a pair of spins in the double dot by pulsing into the (2,0) charge region, to the initialization point (I) marked in Fig.~\ref{fig:figure_1}d. The system is then ramped into the (1,1) charge state to the manipulation point (M) over a time $t_\mathrm{ramp}^\mathrm{in}$, and held there for a fixed waiting time, $t_{\mathrm{wait}} = \SI{5}{\micro\second}$. Finally, it is pulsed back across the interdot transition to the readout point (R) over a time $t_\mathrm{ramp}^\mathrm{out}$. 
The experiment is repeated for varying ramp-in and ramp-out times ($t_\mathrm{ramp}^\mathrm{in}$ and $t_\mathrm{ramp}^\mathrm{out}$), and in-plane magnetic field orientation (azimuthal angle $\phi$).
The results are summarized in Fig.~\ref{fig:figure_S_D2}b--f, where the measurement sequences of the first two variations are sketched above panels b and c. 

Since we expect the field-orientation dependence to be largely set by the relative alignment of the two hole $g$-tensors involved, we additionally map out the EDSR spectra of Q4 and Q4L as a function of the field angle $\phi$, in the same voltage configuration as the spin-to-charge conversion data, as shown in Fig.~\ref{fig:figure_S_D2}a.
In the studied range, the Larmor frequencies of the two qubits span approximately \SIrange{40}{110}{\MHz} (lower qubit, Q4L) and \SIrange{55}{80}{\MHz} (upper qubit, Q4).
This gives rise to large variations in the frequency splitting between the qubits, which reaches \SI{30}{\MHz} at the maximum of the lower-qubit frequency and vanishes at the four observed crossing points. 

In a first experiment, we vary only the ramp-in duration, $t_\mathrm{ramp}^\mathrm{in}$, while holding the ramp to the readout point fixed to $t_\mathrm{ramp}^\mathrm{out} = \SI{1}{\micro\second}$, and repeat the measurement for different field orientations $\phi$.
Fig.~\ref{fig:figure_S_D2}b shows the measured blocked-state population $P_\mathrm{blocked}$ in these conditions, which we find to exhibit a remarkably low variation over the explored range.
In particular, we see no sign of crossover from diabatic to adiabatic passage through the ST$_0$ or ST$_-$ anticrossings, which longer ramps usually produce in planar readout~\cite{kelly2026IdentificationMitigationErrors,farina2025SiteresolvedMagnonTriplon}.
Specifically, a transition from the diabatic to the adiabatic regime would imply a significant inversion (above 50\%) of the blocked-state population $P_{\mathrm{blocked}}$ measured by the sensor, which we do not observe in our case. 
The residual observed variation in $P_{\mathrm{blocked}}$, between $\approx 0$ and $\approx 0.3$, instead traces regions of higher and lower state preparation and measurement (SPAM) fidelity, with brighter areas (larger $P_{\mathrm{blocked}}$) corresponding to the initialization of a more mixed state (lower fidelity).

We subsequently perform a second variation of the experiment, in which we fix the ramp-in time to $t_\mathrm{ramp}^\mathrm{in} = \SI{2}{\micro\second}$ (within the higher-fidelity region of Fig.~\ref{fig:figure_S_D2}b), and sweep the ramp to the readout point $t_\mathrm{ramp}^\mathrm{out}$, for different field orientations $\phi$.
Also in this case, no crossover between spin diabatic and adiabatic regimes is observed for the studied range, but only a pattern of higher and lower readout fidelity zones, distinguishable as darker and brighter regions, respectively.

We attribute the observed behaviour to the small vertical exchange coupling reported in Section~\ref{supp:exchange}, and conclude that vertical PSB in our device proceeds by initialization and readout that are diabatic with respect to the ST$_-$ anticrossing, mapping the singlet S(2,0) of the coupled system onto the $\ket{\uparrow\downarrow}$ state of the isolated spins, where $\ket{\uparrow\downarrow}$ is the lowest in energy of the two odd-parity states \{$\ket{\downarrow\uparrow}$, $\ket{\uparrow\downarrow}$\}. 
We additionally note that, as highlighted in Section~\ref{supp:shuttling-ramptimes}, due to the low tunnel coupling for vertical dot pairs observed in our device, adiabaticity with respect to charge cannot be taken for granted for very short ramp times.
Diabatic transitions with respect to the charge could explain the loss of readout quality at short ramp times observed in Fig.~\ref{fig:figure_S_D2}e,f.
Finally, regarding the dependence of the spin-to-charge conversion fidelity on field orientation, combining Fig.~\ref{fig:figure_S_D2}b and c, we conclude that the highest fidelities occur at local maxima and minima of the qubits' Larmor frequencies (where the frequency difference between the two qubits is maximal), whereas the lowest occur around the crossing points of the two qubit frequencies.

To conclude the study, we perform a third variation of the same experiment, this time fixing the magnetic field orientation to $\phi = \SI{0}{\degree}$ and sweeping both $t_\mathrm{ramp}^\mathrm{in}$ and $t_\mathrm{ramp}^\mathrm{out}$.
This is shown in Fig.~\ref{fig:figure_S_D2}d--f, where panels e and f are line cuts of panel d, taken at fixed $t_\mathrm{ramp}^\mathrm{in} = \SI{9.4}{\us}$ and $t_\mathrm{ramp}^\mathrm{out} = \SI{9.4}{\us}$, respectively.
Qualitatively, the dependence of the measured blocked-state population on both ramp times follows the same pattern, involving an initial improvement in SPAM fidelity when increasing the ramp time, followed by a plateau, and finally by an inversion of the trend for very long ramp times ($\gtrsim \SI{10}{\us}$). Quantitatively, however, crossovers between the different dependencies occur at different values of $t_\mathrm{ramp}^\mathrm{in}$ and $t_\mathrm{ramp}^\mathrm{out}$.
Empirically, a fast and comparatively high-fidelity readout is obtained for a relatively long ramp-in time, $t_\mathrm{ramp}^\mathrm{in} = \SI{5}{\micro\second}$, and a short ramp-out time, $t_\mathrm{ramp}^\mathrm{out} = \SI{100}{\nano\second}$.
We additionally find this operating point to be robust against changes in field orientation, and we adopt it for all vertical PSB measurements in this work, unless stated otherwise.

\subsection{Single-shot readout}

\begin{figure*}[!ht]
    \centering
    \includegraphics[width=\textwidth]{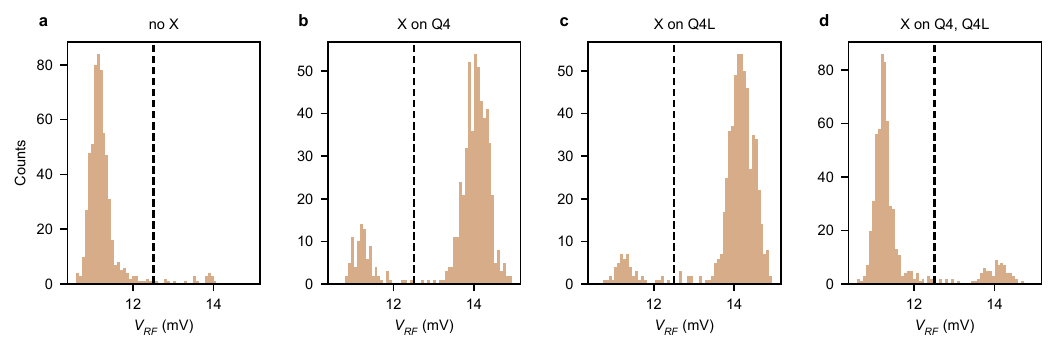}
    \caption{
    \textbf{Single-shot readout histograms for vertical Pauli spin blockade between D4 and D4L.} Charge-sensor signal $V_\mathrm{RF}$ at the readout point, accumulated over single shots, upon initialization of each of the four two-spin basis states. Initialization prepares $\ket{\uparrow\downarrow}$, the first entry denoting the spin in D4 and the second that in D4L; the remaining states are reached with X$_\pi$ pulses.
    \textbf{a}, No pulse, $\ket{\uparrow\downarrow}$.
    \textbf{b}, X$_\pi$ on Q4, $\ket{\downarrow\downarrow}$.
    \textbf{c}, X$_\pi$ on Q4L, $\ket{\uparrow\uparrow}$.
    \textbf{d}, X$_\pi$ on both, $\ket{\downarrow\uparrow}$.
    The dashed line is a single global threshold, obtained from a two-Gaussian fit to the pooled shots of all four datasets. Panels \textbf{a} and \textbf{d} share one signature and \textbf{b} and \textbf{c} the other, which identifies the readout as parity-mode. All data are acquired at \SI{20}{\milli\tesla} along $\phi = \SI{-30}{\degree}$, with $t_\mathrm{ramp}^\mathrm{in} = \SI{5}{\micro\second}$, $t_\mathrm{ramp}^\mathrm{out} = \SI{100}{\nano\second}$ and $t_{\mathrm{int}} = \SI{15}{\micro\second}$.
    }
    \label{fig:figure_S_D1}
\end{figure*}

After initialization of the dots D4 and D4L, the system ends up in a $\ket{\uparrow\downarrow}$ state, in which the first entry denotes the spin in D4 and the second that in D4L. We now characterize which type of readout is performed.

To this end we apply different combinations of X$_\pi$ pulses to the two spins, preparing in turn all four states of the two-spin computational basis \{$\ket{\uparrow\downarrow}$, $\ket{\downarrow\downarrow}$, $\ket{\uparrow\uparrow}$, $\ket{\downarrow\uparrow}$\}, and read out each of them. In this experiment, the ramp times are fixed at $t_\mathrm{ramp}^\mathrm{in} = \SI{5}{\micro\second}$ and $t_\mathrm{ramp}^\mathrm{out} = \SI{100}{\nano\second}$, and the integration time at $t_{\mathrm{int}} = \SI{15}{\micro\second}$; the field is oriented in the plane of the dots, at $\theta = \SI{90}{\degree}$ and $\phi \simeq \SI{-30}{\degree}$.

Fig.~\ref{fig:figure_S_D1} shows the histograms of the measured charge-sensor response $V_{\mathrm{RF}}$ at the readout point, accumulated over a few hundred single shots, for all four prepared states. Each histogram is described by a double Gaussian distribution~\cite{blumoff2022FastHighFidelityState}. We do not extract a SPAM fidelity from these histograms, and use the Rabi oscillation contrast of Fig.~\ref{fig:figure_S_D3} as a proxy instead. The histograms show the same signature for the $\ket{\uparrow\downarrow}$ and $\ket{\downarrow\uparrow}$ states, and the other signature for the $\ket{\uparrow\uparrow}$ and $\ket{\downarrow\downarrow}$ states. We therefore conclude that the vertical readout between dots D4 and D4L distinguishes spin pairs of different parity, but not the two states within each parity. Following the nomenclature defined at the beginning of this section, vertical readout in our device is thus a parity-mode (2 \emph{vs.} 2) readout.

\subsection{Dependence on the hole occupancy} 

\begin{figure*}[!ht]
    \centering
    \includegraphics[width=\textwidth]{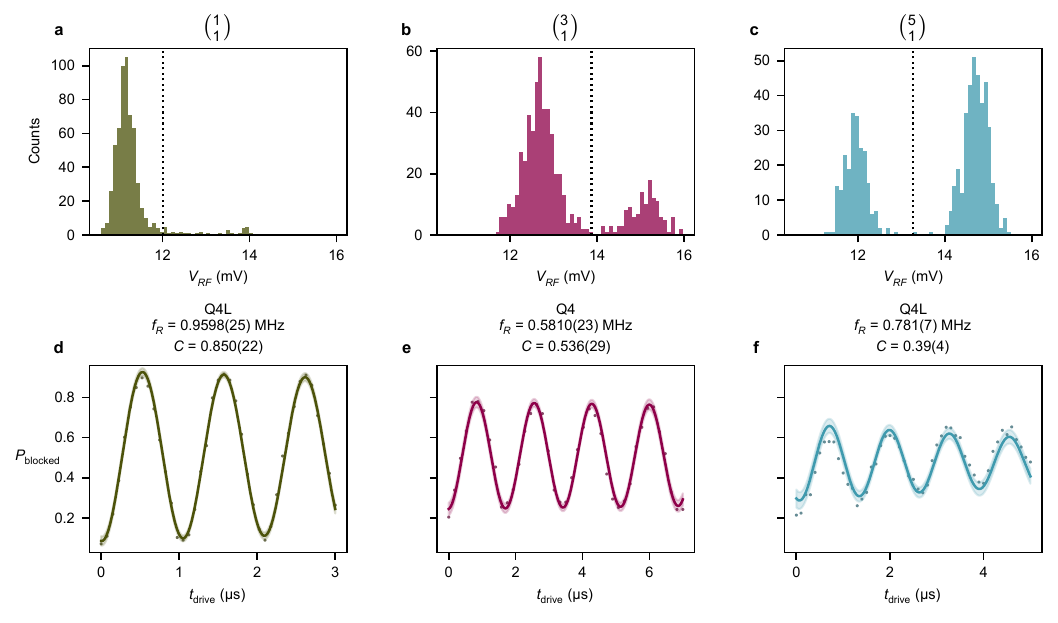}
    \caption{
    \textbf{Vertical Pauli spin blockade for different hole occupancies of the upper dot D4.}
    \textbf{a}--\textbf{c}, Single-shot readout histograms of the charge-sensor signal $V_\mathrm{RF}$ for the vertical pair D4--D4L, with D4 occupied by one (\textbf{a}), three (\textbf{b}), and five (\textbf{c}) holes, and D4L held in the single-hole regime. The occupancy of the pair in each case is indicated above each panel. The dotted line marks the readout threshold obtained from a two-Gaussian fit to the shots for panels \textbf{b} and \textbf{c}; in \textbf{a}, where the distribution is close to single-peaked, it is instead placed by hand at \SI{12}{\mV}.
    \textbf{d}--\textbf{f}, Rabi oscillations recorded at the corresponding occupancy, with the driven qubit indicated above each panel. Solid lines are fits to Eq.~\eqref{eq:rabi_fit} and shaded bands the 2$\sigma$ confidence interval; the fitted Rabi frequency $f_R$ and the oscillation contrast $C$, defined as the peak-to-peak swing of the fitted model, are quoted above each panel.
    }
    \label{fig:figure_S_D3}
\end{figure*}

Finally, as a natural extension of the study of the effect of different occupancies on hole $g$-tensors, which we presented in Section~\ref{section:multihole-g-tensors} of the main text, we investigate the robustness of our vertical PSB readout protocol when adding more holes to the upper layer. In particular, we compare the (1,1) vertical PSB readout described so far with the (3,1) and the (5,1) vertical readouts. For both new occupancies, we carried out the same qualitative analysis of readout fidelity against ramp times and field orientation, as in Section~\ref{supp:vert-PSB-ramps}, and found no qualitative difference from the (1,1) case; these data are not reproduced here.

Fig.~\ref{fig:figure_S_D3} shows instead, for each occupancy, the single-shot histogram obtained when initializing the $\ket{\uparrow\downarrow}$ state (panels a--c), together with a Rabi oscillation recorded under the same conditions (panels d--f). The oscillation contrast $C$, defined as the peak-to-peak swing of the fitted model, serves as a proxy for the combined state-preparation and measurement fidelity. It falls monotonically with the occupancy of the upper dot, from $C = 0.850(22)$ at (1,1) to $0.536(29)$ at (3,1) and $0.39(4)$ at (5,1). 

This degradation is consistent with a growing misalignment between the quantization axes in the two dots as the upper dot is filled, which, in turn, reduces the fraction of the prepared state mapping onto the blocked subspace. A quantitative account would require the multi-hole $g$-tensors of Section~\ref{supp:gtensor_analysis} to be combined with a model of the singlet-triplet anticrossings, which we do not attempt here. Vertical Pauli spin blockade nevertheless continues to resolve spin parity at (3,1) and (5,1), and therefore remains compatible with multi-hole qubit operation.

\section{Single-qubit benchmarking in the 2\texttimes2 array} 
\label{supp:qubit_benchmark}

Here we evaluate the properties of each dot in the vertical 2$\times$2 array, reporting in each case the Rabi frequency (Section~\ref{subsec:rabi}), the Ramsey and Hahn-echo coherence times (Sections~\ref{subsec:ramsey_coherence_time} and \ref{subsec:coherence_time}, respectively), and the single-qubit gate fidelity (Section~\ref{subsec:rb}). The Ramsey and randomized-benchmarking results support Fig.~\ref{fig:figure_3} of the main text. A complete overview of the spin performance in each quantum dot is given in Table~\ref{suptab:summary_qb}.

The voltage and magnetic field conditions remain identical throughout the evaluation of the Rabi frequency, Ramsey and Hahn-echo coherence times and the single-qubit gate fidelity. The magnetic field is set to \SI{20}{\milli\tesla}, at $\theta = \SI{90.75}{\degree}$ and $\phi = \SI{-30}{\degree}$. Initialization and readout are performed within the vertical pair of dots D4--D4L, while D3 and D3L are depleted. D3 and D3L are accessed and characterized through adiabatic intra-layer shuttling from the initialization pair.

As described in Section~\ref{supp:shuttling-points}, the shuttling step comprises two distinct gate voltage ramps: first, a \SI{50}{\ns} ramp to an intermediate pre-shuttling point, and then a \SI{300}{\ns} ramp to the final shuttling point.
In particular, the \SI{300}{\ns} ramp is chosen to be long compared with the \SI{100}{\nano\second} threshold for adiabatic intra-layer transfer, established in Section~\ref{supsec:ramptime_intra}, and ensures adiabatic spin transfer.

\subsection{Rabi frequency}\label{subsec:rabi}

\begin{figure*}[!ht]
    \centering
    \includegraphics[width=\textwidth]{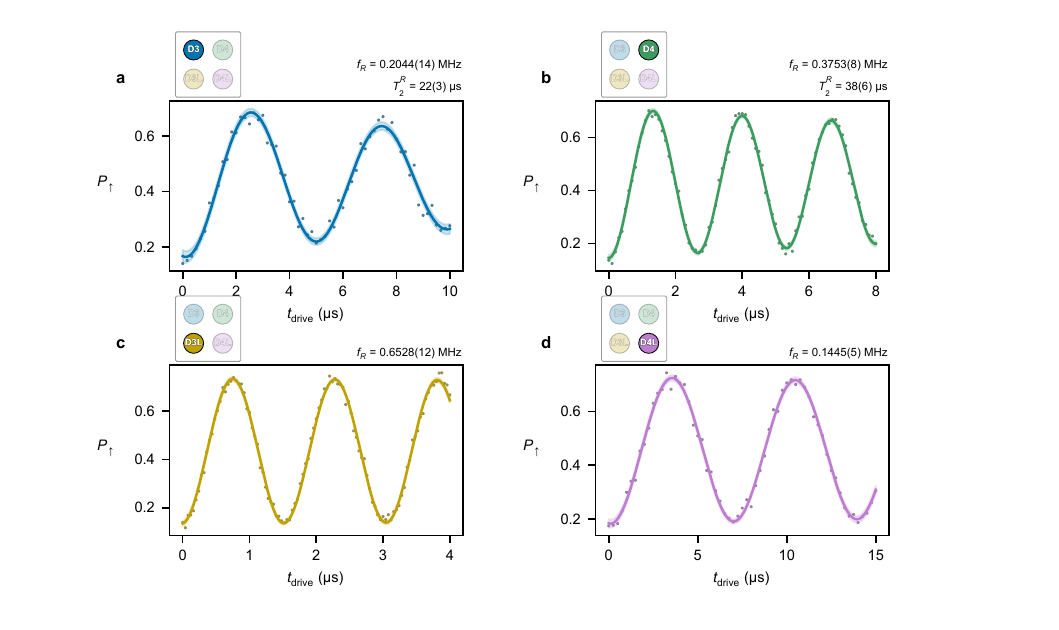}
    \caption{
    \textbf{Rabi oscillations in each quantum dot of the vertical 2$\times$2 array.} Spin-up probability $P_\uparrow$ as a function of the resonant drive duration $t_\text{drive}$, measured in \textbf{a}, D3; \textbf{b}, D4; \textbf{c}, D3L; and \textbf{d}, D4L. Both spins are initialized in the vertical pair D4--D4L; for \textbf{a} and \textbf{c} the spin is first shuttled adiabatically within its own layer before being driven. The badge above each panel marks the dot being driven. Solid lines are fits to Eq.~\eqref{eq:rabi_fit}, with the shaded band the 2$\sigma$ confidence interval propagated from the fit covariance. The Rabi frequency is quoted on every panel; the decay time $T_2^R$ is quoted only in \textbf{a} and \textbf{b}, where the
    envelope decays measurably within the drive window. As these windows are \SI{10}{\micro\second} and \SI{8}{\micro\second} long, respectively, both values extrapolate beyond the measured range. The colour code remains the same as in the main text: blue, green, yellow and purple denote the dots D3, D4, D3L and D4L, respectively.
    }
    \label{fig:figure_S_E1}
\end{figure*}

After initializing two spins in the $2 \times 2$ array, and optionally shuttling one (when probing dots D3 and D3L), we apply a resonant microwave drive for a duration $t_\text{drive}$. The resulting oscillations of the spin-up probability $P_\uparrow$ as a function of the drive duration are displayed for every dot in Fig.~\ref{fig:figure_S_E1}. The amplitude of the drive applied at the device ranges from \SIrange{5}{15}{\milli\volt}. The solid lines are fits to
\begin{equation}
    P_\uparrow = A \cos(2 \pi f_R \, t_\text{drive} + \phi_0) \, \exp(-t_\text{drive}/T_2^R) + A_0 ,
    \label{eq:rabi_fit}
\end{equation}
where $f_R$ is the Rabi frequency, $T_2^R$ the Rabi decay time, and $A$, $A_0$ and $\phi_0$ are free parameters for the amplitude, offset and initial phase. 

The Rabi frequencies span more than a factor of four across the array, from \SI{0.1445(5)}{\mega\hertz} in D4L to \SI{0.6528(12)}{\mega\hertz} in D3L, at drive amplitudes between \SI{5}{\milli\volt} and \SI{15}{\milli\volt} applied at the device. D3L is the fastest qubit at the smallest amplitude, and D4L the slowest at three times that amplitude, so the driving efficiency differs by more than an order of magnitude between dots. This is expected for hole spins, where electric-dipole driving is mediated by the spin-orbit interaction and therefore depends on the local $g$-tensor and its gate dependence rather than on the drive amplitude alone; differences in the gate lever arms between dots contribute to the same spread.

\subsection{Ramsey coherence times} \label{subsec:ramsey_coherence_time}
In Fig.~\ref{fig:figure_3}f--i of the main text, we present the Ramsey coherence times in each quantum dot of the vertical 2$\times$2 array. In this section, we provide supplementary information on how such data were obtained and subsequently analyzed.

After initialization and optional shuttling from the D4--D4L vertical pair, the studied spin is prepared in a superposition state with an X$_{\pi /2}$ pulse and then idles for a time $t_\text{wait}$. A second X$_{\pi /2}$ pulse, preceded by a virtual phase advance of $2\pi \delta f\, t_\text{wait}$, projects the spin before readout. The artificial detuning is set to $\delta f = \SI{0.4}{\mega\hertz}$ for D3, D4 and D4L and \SI{0.8}{\mega\hertz} for D3L, chosen so that several oscillation periods fall inside each dot's coherence time. Each point is averaged over 600 single shots and the whole sequence is repeated 8 times.
The Ramsey oscillations in the spin-up probability are fitted (solid lines) with:
\begin{equation}
    P_\uparrow = A \cos(2\pi f\, t_\text{wait} + \phi_0) \, \exp\!\left[-(t_\text{wait}/T_2^*)^{a_*}\right] + A_0 ,
    \label{eq:ramsey}
\end{equation}
with $f$ the oscillation frequency, $T_2^*$ the free-induction dephasing time, $a_*$ the decay exponent, and $A$, $A_0$, $\phi_0$ free parameters for amplitude, offset and initial phase. 

\subsection{Hahn-echo coherence times} 
\label{subsec:coherence_time}

\begin{figure*}[!ht]
    \centering
    \includegraphics[width=\textwidth]{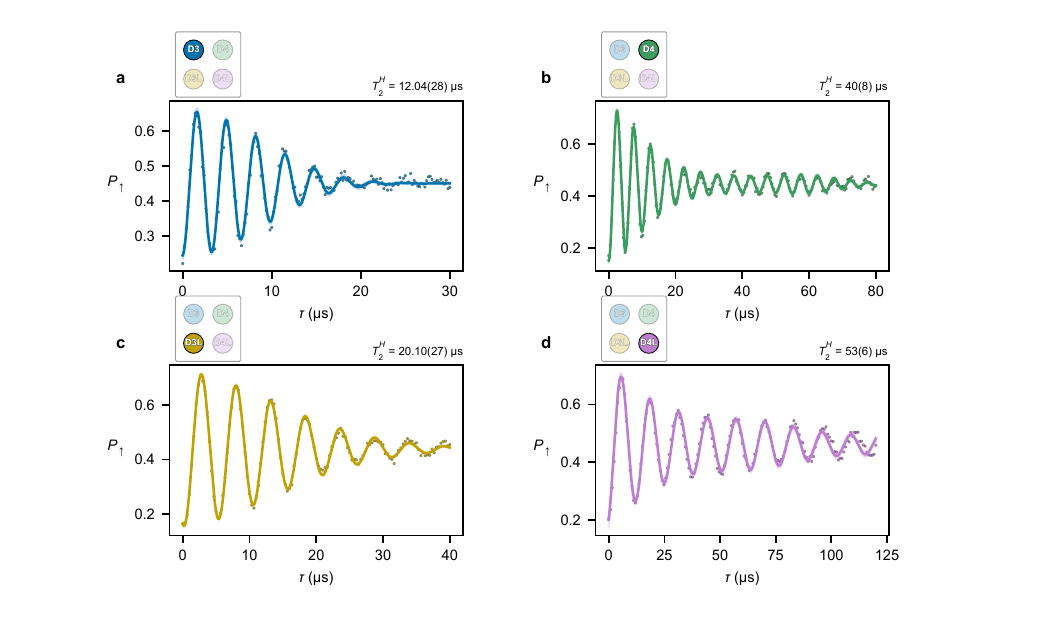}
    \caption{
    \textbf{Hahn-echo coherence measured in each dot of the vertical 2$\times$2 array.}
    Spin-up probability $P_\uparrow$ after a Hahn-echo sequence as a function of the total free-precession time $\tau$, in \textbf{a}, D3; \textbf{b}, D4; \textbf{c}, D3L; and \textbf{d}, D4L. Solid lines are fits to Eq.~\eqref{eq:hahn}; in \textbf{b} and \textbf{d} a nuclear modulation of the envelope is resolved and $a_0$ and $f_\mathrm{n}$ are fitted. Shaded bands are the 2$\sigma$ confidence interval propagated from the fit covariance. The fitted coherence times are quoted on top of each panel.
    }
    \label{fig:figure_S_E2}
\end{figure*}

As for the Rabi and Ramsey measurements, a Hahn-echo experiment in the vertical $2\times2$ array starts with the initialization of two spins in the D4--D4L vertical pair, followed by an optional adiabatic shuttling step to reach D3 or D3L.
From here, after a first X$_{\pi /2}$ pulse, we let the spin of interest precess freely for a duration $\tau/2$. We subsequently apply a refocusing X$_\pi$ pulse, and wait for an additional free-precession time of duration $\tau/2$.
Finally, after a virtual phase advance $2\pi\delta f \tau$, with artificial detuning $\delta f = 0.3$, $0.2$, $0.2$ and \SI{0.08}{\mega\hertz} for D3, D4, D3L and D4L, respectively, the spin is projected by a second X$_{\pi /2}$ pulse, and read out. 

The oscillation of the spin-up probability $P_\uparrow$ as a function of the total precession time $\tau$, for each quantum dot in the array, is shown in Fig.~\ref{fig:figure_S_E2}. Averaging follows the Ramsey sequence: 600 single-shot readouts per point,
with the whole sequence repeated 8 times. Following Ref.~\cite{Hendrickx_2024}, we fit the echo envelope with:
\begin{equation}
    P_\uparrow = A \, \frac{\exp\!\left[-(\tau/T_2^H)^{a_H}\right]}{\left|1 - a_0 \cos(2\pi f_\mathrm{n} \tau)\right|^{2}} \, \cos(2\pi f \tau + \phi_0) + A_0 ,
    \label{eq:hahn}
\end{equation}
with $T_2^H$ being the Hahn-echo coherence time, $a_H$ the decay exponent, $a_0$ the depth of a nuclear-induced modulation of the envelope, $f_\mathrm{n}$ its frequency, and $A$, $A_0$, $\phi_0$ free parameters for amplitude, offset and initial phase, respectively.

In the case of dots D3 and D3L no modulation of the oscillation envelopes is resolved. 
Accordingly, for these two dots, we set $a_0 = 0$, thereby reducing Eq.~\eqref{eq:hahn} to an exponentially decaying cosine wave, with decay exponent $a_H$. The fitted $T_2^H$ and $a_H$ of all four dots are listed in Table~\ref{suptab:summary_qb}. 
In the case of dot D4 (Fig.~\ref{fig:figure_S_E2}b) the envelope shows a clear collapse-and-revival, with fitted modulation depth $a_0 = 0.33(8)$ and frequency $f_\mathrm{n} = \SI{15.5(6)}{\kilo\hertz}$.
Finally, in the case of dot D4L (Fig.~\ref{fig:figure_S_E2}d), a weaker modulation is resolved, with fitted $a_0 = 0.069(20)$ and $f_\mathrm{n} = \SI{13.9(9)}{\kilo\hertz}$. By including this modulation in the fit, the extracted Hahn-echo coherence time $T_2^H$ is increased from \SI{38(4)}{\micro\second} to \SI{53(6)}{\micro\second}, which is the value we report. 

We compare the fitted modulation frequency $f_\mathrm{n}$ with the expected precession frequency of a $^{73}\mathrm{Ge}$ nuclear spin bath, given by $\gamma_{^{73}\mathrm{Ge}}B/2$, where $\gamma_{^{73}\mathrm{Ge}} = \SI{1.48}{\mega\hertz\per\tesla}$ is the nuclear gyromagnetic ratio of $^{73}\mathrm{Ge}$, and the factor of two follows from $\tau$ being the total precession time. 
From the fitted values of $f_\mathrm{n}$, we extract equivalent magnetic field amplitudes $B$ of \SI{21.0(8)}{\milli\tesla} and \SI{18.9(12)}{\milli\tesla} for D4 and D4L, respectively. 
Since both values are consistent with the applied \SI{20.00}{\milli\tesla} field amplitude, we attribute the envelope modulation to the hyperfine interaction with the residual \textsuperscript{73}Ge nuclei~\cite{Hendrickx_2024, stehouwer2025ExploitingStrainedEpitaxial}.

\subsection{Randomized benchmarking}\label{subsec:rb}

In Fig.~\ref{fig:figure_3} of the main text, we estimate the single-qubit gate fidelity using randomized benchmarking. Once initialized and optionally shuttled, one spin is subjected to a set of $N_\text{Cliff}$ randomly chosen Clifford gates and a recovery gate, calculated such that, overall, the spin ideally experiences an identity operation before being read out. The Clifford gates are generated with a set of $\left\{\mathrm{I}, \mathrm{X}_{\pi/2}, \mathrm{Z}_{\pi/2}\right\}$ primitives, giving on average $N_\text{gate} = 1.875$ primitives per operation. For each sequence length the probability of recovering a spin state $P$ is averaged over $N = 10$ independent random Clifford sequences, each read out with 400 single shots, for lengths $N_\text{Cliff}$ between 1 and 1024. It decays with the sequence length as $P = A p^{N_\text{Cliff}} + B$, with $p$ the depolarization parameter and $A$, $B$ accounting for initialization and readout errors. From the fitted depolarization parameter, the Clifford gate fidelity is calculated as $F_\mathrm{C} = (1 + p)/2$ and the average native-gate fidelity as $F_\mathrm{g} = 1 - (1 - F_\mathrm{C})/N_\text{gate}$.
 
\begin{table*}[!ht]
\centerline{
\begin{tabular}{|c|c|c|c|c|c|c|c|c|c|c|}

 \hline

 Quantum & Larmor  & Rabi & Rabi & Drive & Drive  & Free-induction &  Decay & Hahn-echo & Decay &  Gate\\

 Dot & frequency & frequency & decay time & amplitude  & gate & dephasing time &  exponent & coherence time & exponent & fidelity\\

 & $f_{\rm L}$ (MHz) & $f_{\rm R}$ (MHz) &  $T_2^\text{R}$ ($\mu$s) & $A_\mathrm{D}$ (mV) & &  $T_2^{\ast}$ ($\mu$s) &  $a_{\ast}$ &  $T_2^{\rm H}$ ($\mu$s) & $a_{\rm H}$  & $F_\mathrm{g}$ (\%)\\
 \hline\hline
\textcolor{MidnightBlue}{\textbf{D3}}  & 63.32 & 0.2044(14) & 22(3) & 12 & P$_3$ & 7.6(5) & 1.06(9) & 12.04(28)  & 2.23(16)  & 99.47(8)\\
\hline
\textcolor{ForestGreen}{\textbf{D4}} & 54.49 & 0.3753(8) & 38(6) & 12 &  P$_4$ &10.42(24) & 1.87(11) &40(8)  & 1.7(7)  & 98.99(3) \\
\hline
\textcolor{Dandelion}{\textbf{D3L}}& 84.35 & 0.6528(12) & \textsuperscript{\ddag}& 5 &  B$_{23}$ & 3.64(14) & 1.23(7) & 20.10(27)  & 1.8(1)  & 99.72(2) \\
\hline
\textcolor{Thistle}{\textbf{D4L}} & 72.58 & 0.1445(5) & \textsuperscript{\ddag}& 15 & B$_{23}$ & 9.78(27) & 1.84(13) & 53(6)  & 0.83(11)  & 99.03(6) \\
\hline
\end{tabular}}
\caption{\textbf{Summary of the qubit properties in the vertical 2$\times$2 array.} Larmor frequency $f_\mathrm{L}$, Rabi frequency $f_\mathrm{R}$ and decay time $T_2^\mathrm{R}$, drive amplitude $A_\mathrm{D}$ applied at the device, driving gate used for EDSR, free-induction dephasing time $T_2^{*}$, Hahn-echo coherence time $T_2^\mathrm{H}$, their decay exponents $a_{*}$ and $a_\mathrm{H}$, and the average native-gate fidelity $F_\mathrm{g}$ from randomized benchmarking. Unless noted, all values are measured with \SI{20}{\milli\tesla} applied at $\theta = \SI{90.75}{\degree}$ and azimuth $\phi = \SI{-30}{\degree}$. Uncertainties are one standard deviation propagated from the fit covariance. \textsuperscript{\ddag}No envelope decay is resolved within the drive window, which spans \SI{4}{\micro\second} for D3L and \SI{15}{\micro\second} for D4L. The fitted decay rate is consistent with zero in both dots, so $T_2^\mathrm{R}$ can only be bounded below by the window length.
}
\label{suptab:summary_qb}
\end{table*}

\section{\texorpdfstring{$g$}{g}-tensor reconstruction} \label{supp:gtensor_analysis}
\subsection{Fitting from EDSR spectroscopy} 

\begin{figure*}[!ht]
    \centering
    \includegraphics[width=\textwidth]{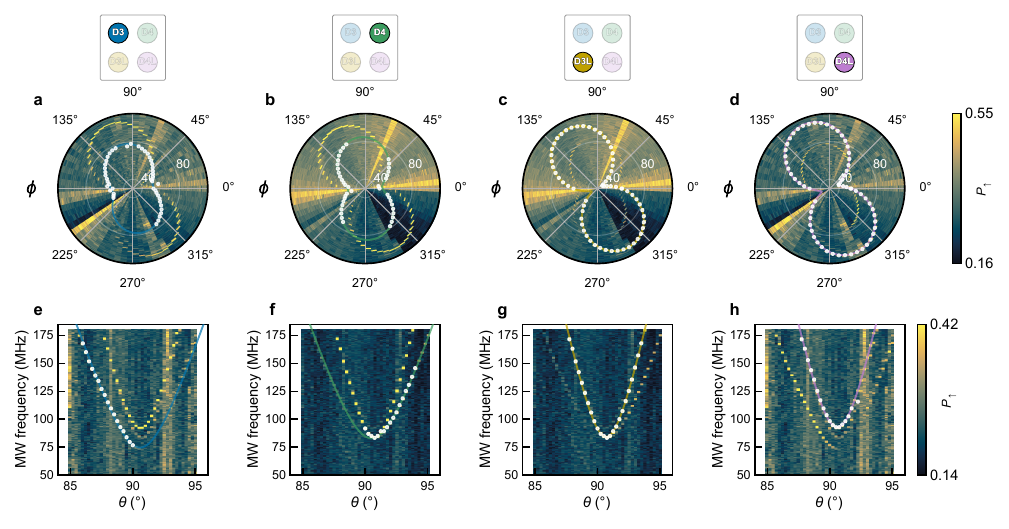}
    \caption{
    \textbf{EDSR spectroscopy used to reconstruct the $g$-tensors.} Spin-up probability $P_\uparrow$ as a function of drive frequency and magnetic field orientation measured in each dot of the vertical 2$\times$2 array at $|\mathbf{B}| = \SI{20}{\milli\tesla}$. Columns correspond to D3, D4, D3L and D4L, marked by the highlighted badge above each column. Angles are given in the lab frame, as in Fig.~\ref{fig:figure_3}: $\theta$ is measured from the out-of-plane axis, so $\theta = \SI{90}{\degree}$ lies in the plane of the dots, and $\phi$ is the in-plane azimuth. \textbf{a}--\textbf{d}, In-plane sweep: the field is rotated through \SI{360}{\degree} of azimuth $\phi$ at fixed $\theta = \SI{90}{\degree}$, with the radius giving the drive frequency in \si{\mega\hertz}. \textbf{e}--\textbf{h}, Out-of-plane sweep: the field is tipped through the plane of the dots at $\phi = \SI{-90}{\degree}$, with $\theta$ swept from \SI{85}{\degree} to \SI{95}{\degree}. White circles mark the Larmor frequencies selected for the fit; the solid line is the resulting $G$-matrix model evaluated along the same trajectory, coloured by dot. The in-plane and out-of-plane sweeps of each column are fitted together, one fit per dot. Colour bars are shared per row.
    }
    \label{fig:figure_S_F}
\end{figure*}

The effective Hamiltonian governing the spin dynamics in an external magnetic field $\mathbf{B}$ when considering the two lowest energy states $\left\{ |\downarrow\rangle, |\uparrow\rangle \right\}$  can be approximated (upon assuming a linear response in magnetic and electric field) as~\cite{venitucciElectricalManipulationSemiconductor2018}
\begin{equation}
  \label{eq:zeeman_spin}
  H = \tfrac{1}{2}\,\mu_B\,\boldsymbol{\sigma} \cdot g\, \mathbf{B},
\end{equation}
with $\boldsymbol{\sigma} = (\sigma_x, \, \sigma_y, \sigma_z)$ the vector of Pauli matrices, $g$ the $3\times3$ $g$-tensor and $\mu_B$ the Bohr magneton. As in the main text, the Larmor frequency follows $hf_L = \mu_B g^*|\mathbf{B}|$, so that in frequency units $\mu_B/h = \SI{13.99}{\giga\hertz\per\tesla}$. 

The hole spin $g$-tensor captures the spin response with respect to the magnetic field orientation and depends primarily on the strain profile in the heterostructure, the confinement potentials and the heavy hole and light hole (HH-LH) mixing~\cite{venitucciElectricalManipulationSemiconductor2018, abadillo-urielHoleSpinDrivingStrainInduced2023, martinezDisorderindependentHoleSpin, martinez2022VariabilityElectronHole}. 

In order to describe the spin response to the magnetic field orientation, we recast Eq.~\eqref{eq:zeeman_spin} in terms of the Zeeman $G$-matrix, a symmetric positive-definite matrix fulfilling
\begin{equation}
  (E_\mathrm{Z})^2 = \mu_B^2 \, \mathbf{B}^T \cdot G \cdot \mathbf{B}, \; \text{so that} \; G = g^{\mathsf{T}}g,
\end{equation}
where $E_\mathrm{Z} = hf_L$ is the Zeeman energy splitting. As a result, the $G$-matrix captures the $g$-tensor variations while, unlike $g$, being independent of the choice of the spin basis $\left\{ |\downarrow\rangle, |\uparrow\rangle \right\}$. What $G$ does not retain is the orthogonal part of $g$, a rotation of the Larmor vector $g\mathbf{B}$ that leaves its length, and hence the Larmor frequency, unchanged. This part is set by the spin-orbit interaction and cannot be measured by spectroscopy of a single dot; when the quantization axes of D4 and D4L are compared in Section~\ref{supp:beta}, it is assumed to be the same for both dots. It is possible to experimentally reconstruct the $G$-matrix, and later retrieve the principal $g$-factors by measuring the Larmor frequency in different magnetic field orientations~\cite{venitucciElectricalManipulationSemiconductor2018, mauro2025HoleSpinQubits, crippa2018ElectricalSpinDriving} using
\begin{equation}
  \label{eq:larmor}
  f_L = \frac{\mu_B}{h}\,\sqrt{\mathbf{B}^{\top} G\, \mathbf{B}}.
\end{equation}
The Zeeman $G$-matrix eigenvalues are thus the squares of the principal $g$-factors, and its eigenvectors are the principal axes in the lab frame. We label each principal $g$-factor $g_x$, $g_y$ or $g_z$ after the lab axis its principal axis lies closest to.  
\begin{equation}
    \text{eigvals}(G) = \text{eigvals}(g^2) 
\end{equation}

We experimentally probe the Larmor frequency evolution as a function of the magnetic field orientation when varied in-plane and out-of-plane. The angles are given in the lab frame, whose axes are fixed to the device as drawn in Fig.~\ref{fig:figure_1}a, with $z$ along the growth direction; we write the field direction in this frame as $(\theta, \phi)$. For each dot, four sweeps are acquired: one in-plane sweep, with $\phi$ rotated through a full turn at $\theta = \SI{90}{\degree}$, and three sweeps tipping the field out of the plane of the dots, entering it at $\phi = \SI{-30}{\degree}$, $\SI{-60}{\degree}$ and $\SI{-90}{\degree}$. Representative datasets for the four dots are shown in Fig.~\ref{fig:figure_S_F}, expressed in the lab frame throughout: in-plane in panels a--d and out-of-plane in panels e--h. 

The six components of the Zeeman $G$-matrix are extracted by minimizing the sum of squared residuals between Eq.~\eqref{eq:larmor} and the Larmor frequencies measured at all field orientations, as
\begin{equation}
  \label{eq:lsq}
  \min_{G_{xx}, G_{yy}, G_{zz}, G_{xy}, G_{xz}, G_{yz}}
  \sum_{j=1}^{N}
  \Bigl(
    \frac{\mu_B}{h} \sqrt{\mathbf{B}_j^{\top} G\, \mathbf{B}_j} - f_j
  \Bigr)^2.
\end{equation}

As described in Section~\ref{supp:qubit_benchmark}, we acquire the data shown in Fig.~\ref{fig:figure_S_F} by populating the $2\times2$ dot array with two spins, which we initialize in the D4--D4L dot pair. Depending on the dot being probed by EDSR spectroscopy, a spin is shuttled as a basis state into either dot D3 or D3L. 
Once allocated into the QDs of interest, the two spins are subjected to a \SI{20}{\micro\second}-long chirped tone of varying centre frequency, and subsequently read out in the D4--D4L pair.
The chirped tone is either applied on the plunger gate P$_3$ or P$_4$, and has an amplitude of \SIrange{3}{5}{\milli\volt}.
Because either plunger gate can drive both qubits at the same time, each EDSR spectrum contains the Larmor frequencies of two spins. 
The data in Fig.~\ref{fig:figure_S_F} were acquired by populating the $2\times2$ array in a staggered way, such that the Larmor frequencies of spins in dots D3 and D4L (Fig.~\ref{fig:figure_S_F}a,e and d,h, respectively), and in dots D4 and D3L (Fig.~\ref{fig:figure_S_F}b,f and c,g, respectively), were probed at the same time. 

Table~\ref{suptab:g_tensors} lists the $G$-matrices obtained by solving Eq.~\eqref{eq:lsq} for these datasets.

\begin{table*}[!ht]
\centerline{
\begin{tabular}{|c|c|c|c|c|}
\hline
  & \textcolor{MidnightBlue}{\textbf{D3}} & \textcolor{ForestGreen}{\textbf{D4}} & \textcolor{Dandelion}{\textbf{D3L}} & \textcolor{Thistle}{\textbf{D4L}} \\
\hline
$G$ &
$\begin{bmatrix} 0.036 & -0.009 & 0.124 \\ -0.009 & 0.076 & -0.464 \\ 0.124 & -0.464 & 46.520 \end{bmatrix}$ &
$\begin{bmatrix} 0.030 & -0.006 & 0.577 \\ -0.006 & 0.092 & -0.414 \\ 0.577 & -0.414 & 47.279 \end{bmatrix}$ &
$\begin{bmatrix} 0.040 & -0.045 & 0.182 \\ -0.045 & 0.107 & -1.344 \\ 0.182 & -1.344 & 111.181 \end{bmatrix}$ &
$\begin{bmatrix} 0.035 & -0.040 & 1.201 \\ -0.040 & 0.122 & -1.172 \\ 1.201 & -1.172 & 112.076 \end{bmatrix}$ \\
\hline
\end{tabular}}
\caption{\textbf{Zeeman $G$-matrices of the vertical 2$\times$2 array.} $G = g^{\mathsf{T}}g$ for each dot, expressed in the shared lab frame with $z$ out-of-plane, obtained from the fits of Fig.~\ref{fig:figure_S_F}. The tensors are dimensionless. The dominant $G_{zz}$ component reflects the strong out-of-plane anisotropy of heavy-hole states, and is more than twice as large in the lower layer as in the upper one. Principal $g$-factors and the corresponding
principal-axis orientations are given in Fig.~\ref{fig:figure_3}e. All datasets
were acquired at the same gate voltages and at
$|\mathbf{B}| = \SI{20}{\milli\tesla}$.}
\label{suptab:g_tensors}
\end{table*}

\subsection{Effect of different hole occupancies on neighbouring dots}
\label{supp:gtensor-filling}

\begin{figure*}[!ht]
    \centering
    \includegraphics[width=\textwidth]{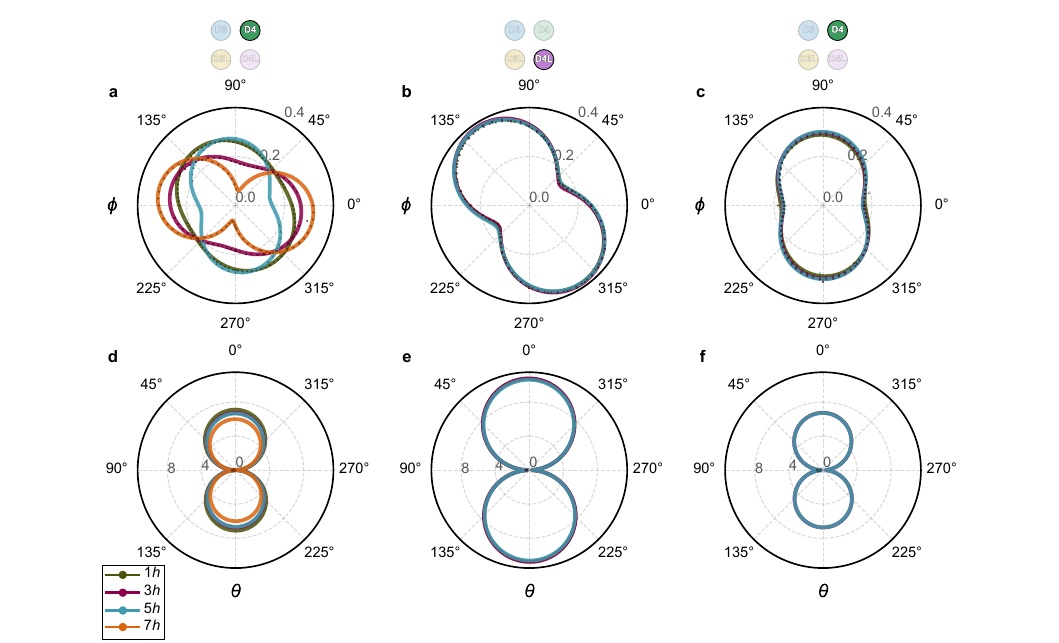}
    \caption{
    \textbf{Dot-selective $g$-tensor modulation upon hole loading.} Each column is one $g$-tensor seen in two orthogonal planes: in-plane in the top row, as a function of the azimuth $\phi$ at $\theta = \SI{90}{\degree}$, and out-of-plane in the bottom row, as a function of the polar angle $\theta$. Colour encodes the hole occupancy of the dot being charged, and the badge above each column marks which dot of the array is plotted. \textbf{a}, \textbf{d}, D4, successively loaded with one, three, five and seven holes while D4L is adjusted to remain in the single-hole regime. \textbf{b}, \textbf{e}, D4L, its vertical neighbour. \textbf{c}, \textbf{f}, D4 again, now itself held at one hole while its in-plane neighbour D3 is loaded with one, three and five holes. Within each pair the two $g$-tensors are reconstructed from the same spectra, which contain both resonances, and are therefore obtained simultaneously and at identical gate voltages. D4L is not resolvable in the seven-hole spectra, where only the D4 resonance remains visible, and is therefore absent from \textbf{b} and \textbf{e}. In the main text only the odd occupancies $N = 1$, 3 and 5 are considered; the seven-hole configuration is reported here since it shows the strongest in-plane anisotropy and reproduces the three-hole axis orientation.
    }
    \label{fig:figure_S_G}
\end{figure*}

The $g$-tensor anisotropy of a hole spin is primarily determined by the confinement and the strain it experiences. Varying the hole occupancy within the dot modifies the confinement potential and the symmetry of the wavefunction in the heterostructure, and is therefore expected to influence the anisotropy of the $g$-tensor. However, changing the hole occupancy as a way to tune the dot $g$-tensor anisotropy is only relevant if its effect remains local and weakly affects the surrounding dots. We therefore investigate the impact of increasing the hole occupancy in dot D4 on its lower neighbour D4L, kept in the single-hole regime. Following initialization, the two dots are driven by a microwave tone, applied to gate $\mathrm{B}_{34}$. As previously, the driving gate can dress both qubits and the resulting EDSR spectrum exhibits both resonance frequencies, thus enabling the reconstruction of both $g$-tensors at the same voltage configuration. In Fig.~\ref{fig:figure_S_G}, we present both $g$-tensor anisotropies measured while sweeping the magnetic field in plane (panels a and b) and out of plane (panels d and e) when D4 is increasingly loaded with 1, 3, 5 and 7 holes.

We observe a clear dependence of the $g$-tensor of the charged dot on the hole occupancy. The azimuth of the in-plane principal axis carrying the larger $g$-factor is measured at \SI{114.0(5)}{\degree}, \SI{171.9(4)}{\degree}, \SI{96.3(5)}{\degree} and \SI{172.0(1)}{\degree} for one, three, five and seven holes, respectively. The axes of the $N = 3$ and $N = 5$ configurations are therefore separated by \SI{75.6}{\degree}, in agreement with the strong rotation reported in the main text and attributed there to the p$_x$- and p$_y$-type orbital character of the two ground states. In the seven-hole regime, the axis returns to the three-hole orientation within the fit uncertainty, as expected if the same alternation continues in the next shell (d$_x^2$-orbitals). The in-plane anisotropy also increases along the series, with the ratio of the two in-plane principal $g$-factors growing from $1.23$ to $9.28$, while the out-of-plane $g$-factor decreases monotonically from $7.112(21)$ to $5.996(15)$, corresponding to a reduction of \SI{16}{\percent}. The reconstructed $G$-matrices of dot D4 are reported in Table~\ref{suptab:g_filling_matrices}, and the corresponding principal values and axis orientations in Table~\ref{suptab:g_filling}. These D4 data were acquired at a different DC point from the series shown in Fig.~\ref{fig:figure_4}d,e of the main text, whose principal values and axis orientations are listed with those of D1--D3 in Table~\ref{suptab:g_fig4}. 

\begin{table*}[!ht]
\centerline{
\begin{tabular}{|c|c|c|c|c|}
\hline
 & \textbf{1 hole} & \textbf{3 holes} & \textbf{5 holes} & \textbf{7 holes} \\
\hline
$G$ &
$\begin{bmatrix} 0.053 & -0.016 & 0.610 \\ -0.016 & 0.068 & -0.638 \\ 0.610 & -0.638 & 50.570 \end{bmatrix}$ &
$\begin{bmatrix} 0.071 & -0.011 & 0.538 \\ -0.011 & 0.033 & -0.501 \\ 0.538 & -0.501 & 45.252 \end{bmatrix}$ &
$\begin{bmatrix} 0.023 & -0.011 & 0.544 \\ -0.011 & 0.074 & -0.388 \\ 0.544 & -0.388 & 44.193 \end{bmatrix}$ &
$\begin{bmatrix} 0.099 & -0.018 & 0.434 \\ -0.018 & 0.007 & -0.386 \\ 0.434 & -0.386 & 35.940 \end{bmatrix}$ \\
\hline
\end{tabular}}
\caption{\textbf{$G$-matrices of dot D4 with respect to the hole occupancy.} Fitted $G = g^{\mathsf{T}}g$ for dot D4 when loaded with one, three, five and seven holes, expressed in the same lab frame as Table~\ref{suptab:g_tensors} and obtained from the fits of Fig.~\ref{fig:figure_S_G}.  $G_{zz}$ decreases monotonically with occupancy, while the in-plane block becomes increasingly anisotropic and rotates between successive fillings.}
\label{suptab:g_filling_matrices}
\end{table*}

\begin{table*}[!ht]
\centerline{
\begin{tabular}{|l|c|c|c|c|c|}
\hline
D4 occupancy & $g_x$ & $g_y$ & $g_z$ & $\Delta\theta$ & $\Delta\phi$ \\
\hline
1 hole  & 0.2054(6)  & 0.2527(5)  & 7.112(21) & 1.001(5)$^\circ$  & 114.0(5)$^\circ$ \\
3 holes & 0.2560(7)  & 0.1634(8)  & 6.728(18) & 0.932(7)$^\circ$  & 171.9(4)$^\circ$ \\
5 holes & 0.123(7)   & 0.2668(11) & 6.649(31) & 0.866(19)$^\circ$ & 96.3(5)$^\circ$ \\
7 holes & 0.3099(6)  & 0.033(2)   & 5.996(15) & 0.928(9)$^\circ$  & 172.0(1)$^\circ$ \\
\hline
\end{tabular}}
\caption{\textbf{Principal $g$-factors and $g$-tensor orientation of dot D4 as a function of its hole occupancy.} Values are obtained from the fits shown in Fig.~\ref{fig:figure_S_G}a,d, with D4 loaded with one, three, five and seven holes while D4L is held at one hole, at $|\mathbf{B}| = \SI{20}{\milli\tesla}$. $g_x$, $g_y$ and $g_z$ are the principal $g$-factors, each assigned to the lab frame axis its principal axis lies closest to. $\Delta\theta$ is the polar angle of the out-of-plane principal axis, measured from the lab $z$ axis, and $\Delta\phi$ the azimuth of the in-plane principal axis carrying the larger $g$-factor, measured from the lab $x$ axis. Because the in-plane axes rotate past \SI{45}{\degree} between fillings, the $g_x$ and $g_y$ labels exchange from row to row, whereas $\Delta\phi$ is unaffected and can be compared directly down the column. Uncertainties are one standard deviation propagated from the covariance of the least-squares fit.}
\label{suptab:g_filling}
\end{table*}

The $g$-tensors of the neighbouring dots, both below and beside the charged dot, are in contrast unaffected. For the vertical neighbour D4L, the out-of-plane $g$-factor varies by \SI{1.4}{\percent} upon increasing the hole occupancy in D4, and the azimuth of its in-plane principal axis by \SI{0.6}{\degree}, from \SI{119.5(4)}{\degree} to \SI{120.1(6)}{\degree} (Table~\ref{suptab:g_neighbour}). For the in-plane neighbour the roles are exchanged: D4 is held at one hole while D3 is loaded with one, three and five holes, and its out-of-plane $g$-factor then varies by \SI{1.0}{\percent} and the azimuth of its in-plane principal axis by \SI{2.0}{\degree}, from \SI{89.5(3)}{\degree} to \SI{87.5(3)}{\degree} (Table~\ref{suptab:g_neighbour_planar}). In both pairs every principal value agrees with its one-hole reference to within \SI{5}{\percent}, and the angular traces in Fig.~\ref{fig:figure_S_G}b,e and c,f overlap.
Since the two dots of a pair are measured simultaneously, the comparison is free of drift or retuning of the device between configurations. We therefore find that loading four additional holes in the dot directly above, or in the dot beside, leaves the neighbour's $g$-tensor unchanged. The hole occupancy can thus be used as a site-selective handle to engineer the site-dependent quantization axes required for hopping gate operation.

\begin{table*}[!ht]
\centerline{
\begin{tabular}{|l|c|c|c|c|c|}
\hline
D4 occupancy & $g_x$ & $g_y$ & $g_z$ & $\Delta\theta$ & $\Delta\phi$ \\
\hline
1 hole  & 0.149(2) & 0.332(1) & 10.74(14) & 1.022(10)$^\circ$ & 119.5(4)$^\circ$ \\
3 holes & 0.143(2) & 0.338(1) & 10.78(10) & 1.007(7)$^\circ$  & 119.47(28)$^\circ$ \\
5 holes & 0.152(5) & 0.337(2) & 10.62(16) & 1.003(11)$^\circ$ & 120.1(6)$^\circ$ \\
\hline
\end{tabular}}
\caption{\textbf{Principal $g$-factors and $g$-tensor orientation of the lower dot D4L as a function of the hole occupancy of D4.} Values are obtained from the fits shown in Fig.~\ref{fig:figure_S_G}b,e, with D4L held at one hole while D4 is loaded with one, three and five holes, at $|\mathbf{B}| = \SI{20}{\milli\tesla}$; at each filling the two $g$-tensors are reconstructed from the same spectra. D4L could not be resolved in the seven-hole spectra, where only the D4 resonance remains visible, so no entry is given at that filling. As in Table~\ref{suptab:g_filling}, $g_x$, $g_y$ and $g_z$ are the principal $g$-factors, each assigned to the lab frame axis its principal axis lies closest to, $\Delta\theta$ is the polar angle of the out-of-plane principal axis, measured from the lab $z$ axis, and $\Delta\phi$ the azimuth of the in-plane principal axis carrying the larger $g$-factor, measured from the lab $x$ axis. The in-plane axes of D4L rotate by \SI{0.6}{\degree} across the series, so no exchange of the $g_x$ and $g_y$ labels occurs. Uncertainties are one standard deviation propagated from the covariance of the least-squares fit. 
\label{suptab:g_neighbour}}
\end{table*}

\begin{table*}[!ht]
\centerline{
\begin{tabular}{|l|c|c|c|c|c|}
\hline
D3 occupancy & $g_x$ & $g_y$ & $g_z$ & $\Delta\theta$ & $\Delta\phi$ \\
\hline
1 hole  & 0.1408(17) & 0.2847(8) & 6.672(21) & 0.941(11)$^\circ$ & 89.5(3)$^\circ$ \\
3 holes & 0.1356(14) & 0.2936(7) & 6.738(14) & 0.902(9)$^\circ$  & 88.5(2)$^\circ$ \\
5 holes & 0.1343(15) & 0.2967(7) & 6.721(16) & 0.897(10)$^\circ$ & 87.5(3)$^\circ$ \\
\hline
\end{tabular}}
\caption{\textbf{Principal $g$-factors and $g$-tensor orientation of dot D4 as a function of the hole occupancy of its in-plane neighbour D3.} Values are obtained from the fits shown in Fig.~\ref{fig:figure_S_G}c,f, with D4 held at one hole while D3 is loaded with one, three and five holes, at $|\mathbf{B}| = \SI{20}{\milli\tesla}$; at each filling the two $g$-tensors are reconstructed from the same spectra. Conventions are those of Table~\ref{suptab:g_neighbour}: $g_x$, $g_y$ and $g_z$ are the principal $g$-factors, each assigned to the lab frame axis its principal axis lies closest to, $\Delta\theta$ is the polar angle of the out-of-plane principal axis measured from the lab $z$ axis, and $\Delta\phi$ the azimuth of the in-plane principal axis carrying the larger $g$-factor, measured from the lab $x$ axis. The in-plane axes rotate by \SI{2.0}{\degree} across the series, so no exchange of the $g_x$ and $g_y$ labels occurs. Uncertainties are one standard deviation propagated from the covariance of the least-squares fit. The same three measurements give D3's own occupancy series, shown in Fig.~\ref{fig:figure_4}c of the main text.}
\label{suptab:g_neighbour_planar}
\end{table*}

\begin{table*}[!ht]
\centerline{
\begin{tabular}{|l|l|c|c|c|c|c|}
\hline
Dot & Occupancy & $g_x$ & $g_y$ & $g_z$ & $\Delta\theta$ & $\Delta\phi$ \\
\hline
\textbf{D1} & 1 hole  & 0.1653(10) & 0.2571(6)  & 6.459(12) & 0.707(11)$^\circ$ & 95.8(4)$^\circ$ \\
            & 3 holes & 0.2459(7)  & 0.1371(17) & 6.089(25) & 0.55(3)$^\circ$   & 158.7(5)$^\circ$ \\
            & 5 holes & 0.074(12)  & 0.3076(9)  & 6.50(6)   & 0.896(17)$^\circ$ & 90.73(27)$^\circ$ \\
\hline
\textbf{D2} & 1 hole  & 0.1335(14) & 0.2864(7)  & 6.671(16) & 0.772(12)$^\circ$ & 102.92(26)$^\circ$ \\
            & 3 holes & 0.2233(14) & 0.1626(18) & 6.625(24) & 0.659(21)$^\circ$ & 170.2(13)$^\circ$ \\
            & 5 holes & 0.030(4)   & 0.3506(10) & 6.51(4)   & 0.774(29)$^\circ$ & 95.06(19)$^\circ$ \\
\hline
\textbf{D3} & 1 hole  & 0.1772(17) & 0.2582(14) & 6.74(3)   & 0.765(17)$^\circ$ & 106.1(8)$^\circ$ \\
            & 3 holes & 0.2301(8)  & 0.1717(10) & 6.728(27) & 0.536(12)$^\circ$ & 1.6(6)$^\circ$ \\
            & 5 holes & 0.0910(23) & 0.2827(6)  & 6.417(14) & 0.742(7)$^\circ$  & 111.36(20)$^\circ$ \\
\hline
\textbf{D4} & 1 hole  & 0.2423(20) & 0.2234(23) & 6.89(4)   & 0.565(21)$^\circ$ & 164(6)$^\circ$ \\
            & 3 holes & 0.2736(10) & 0.1321(16) & 6.396(24) & 0.807(16)$^\circ$ & 136.3(5)$^\circ$ \\
            & 5 holes & 0.1115(10) & 0.2799(8)  & 6.393(15) & 0.919(8)$^\circ$  & 53.69(25)$^\circ$ \\
\hline
\textbf{D4L} & 1 hole & 0.3199(14) & 0.1622(27) & 10.46(3)  & 1.036(10)$^\circ$ & 146.0(6)$^\circ$ \\
\hline
\end{tabular}}
\caption{\textbf{Principal $g$-factors and $g$-tensor orientation of the upper-layer dots as a function of their hole occupancy.} Values are obtained from the fits shown in Fig.~\ref{fig:figure_4}a--e, with each upper-layer dot loaded with one, three and five holes and D4L at one hole, at $|\mathbf{B}| = \SI{20}{\milli\tesla}$. Conventions are those of Table~\ref{suptab:g_filling}: $g_x$, $g_y$ and $g_z$ are the principal $g$-factors, each assigned to the lab frame axis its principal axis lies closest to, $\Delta\theta$ is the polar angle of the out-of-plane principal axis measured from the lab $z$ axis, and $\Delta\phi$ the azimuth of the in-plane principal axis carrying the larger $g$-factor, measured from the lab $x$ axis. The $g_x$ and $g_y$ labels therefore exchange between fillings, whereas $\Delta\phi$ can be compared directly between the rows of each dot. Uncertainties are one standard deviation propagated from the covariance of the least-squares fit.}
\label{suptab:g_fig4}
\end{table*}
\subsection{Misalignment angle between vertically stacked dots}
\label{supp:beta}

The misalignment angle $\beta$ shown in Fig.~\ref{fig:figure_4}f,g quantifies how differently the spins in D4 and D4L are quantized for a given magnetic field orientation. Following Eq.~\eqref{eq:zeeman_spin}, a spin in dot $i$ precesses about its Larmor vector $g_i\mathbf{B}$, whose direction sets the spin quantization axis. Since the experiment determines only $G_i = g_i^{\mathsf{T}}g_i$, the $g$-tensor of each dot is known up to a rotation of its spin basis. We therefore describe both dots by the symmetric square root $\tilde{g}_i = G_i^{1/2}$, which amounts to assuming that the spin bases of D4 and D4L are not rotated with respect to each other, and define
\begin{equation}
  \cos\beta = \frac{\bigl|(\tilde{g}_{\mathrm{D4}}\hat{\mathbf{B}})\cdot(\tilde{g}_{\mathrm{D4L}}\hat{\mathbf{B}})\bigr|}{\bigl|\tilde{g}_{\mathrm{D4}}\hat{\mathbf{B}}\bigr|\,\bigl|\tilde{g}_{\mathrm{D4L}}\hat{\mathbf{B}}\bigr|},
  \label{eq:beta}
\end{equation}
with $\hat{\mathbf{B}} = (\sin\theta\cos\phi, \sin\theta\sin\phi, \cos\theta)$ the field direction in the lab frame. The absolute value takes $\beta$ as the angle between the two Larmor vectors, between \SI{0}{\degree} and \SI{90}{\degree}. Since the Zeeman interaction is linear in $\mathbf{B}$, $\beta$ does not depend on the field magnitude.

For Fig.~\ref{fig:figure_4}f,g we evaluate Eq.~\eqref{eq:beta} with the best-fit $G$-matrices of D4 at three and five holes, from the fits of Fig.~\ref{fig:figure_4}d, and with the single-hole $G$-matrix of D4L shown in Fig.~\ref{fig:figure_4}e. The D4L $G$-matrix is reconstructed from the same spectra as the three-hole D4 one, which contain both resonances, and is used for both maps. This relies on the locality shown in Section~\ref{supp:gtensor-filling}, where loading D4 with up to five holes changes the out-of-plane $g$-factor of D4L by \SI{1.4}{\percent} and the azimuth of its in-plane principal axis by \SI{0.6}{\degree} (Table~\ref{suptab:g_neighbour}).

The maps span the full in-plane azimuth $\phi$ and polar angles from \SIrange{85}{95}{\degree}, i.e.\ within \SI{5}{\degree} of the plane of the dots. For an in-plane field, $\beta$ ranges from \SIrange{6.8}{13.5}{\degree} with D4 at three holes and from \SIrange{6.8}{39.5}{\degree} at five holes. Loading D4 from three to five holes therefore changes $\beta$ by up to \SI{30}{\degree}, the largest change occurring at $\phi \simeq \SI{15}{\degree}$. Over the full plotted range, $\beta$ reaches at most \SI{15.0}{\degree} at three holes and \SI{42.4}{\degree} at five holes.

Two contributions set these values. The first is the relative orientation of the in-plane principal axes of D4 and D4L, which is what the hole occupancy of D4 changes. The second is the small tilt of the out-of-plane principal axes from the growth direction, between \SI{0.8}{\degree} and \SI{1.0}{\degree} for the three $G$-matrices used here. Since $g_z$ exceeds the in-plane $g$-factors by more than an order of magnitude, even a sub-degree tilt gives the Larmor vector of an in-plane field an out-of-plane component comparable to its in-plane one. Setting these tilts to zero, $\beta$ for an in-plane field would vanish at some azimuths, with maxima of \SI{8.6}{\degree} at three holes and \SI{38.0}{\degree} at five holes. 

Tilting the field out of the plane rapidly suppresses $\beta$, because the large $g_z$ then dominates both Larmor vectors and aligns them with the growth direction. At $\theta = \SI{85}{\degree}$ the largest $\beta$ drops to \SI{7.8}{\degree} at three holes and \SI{16.8}{\degree} at five holes, and at $\theta = \SI{80}{\degree}$ to \SI{4.5}{\degree} and \SI{9.0}{\degree}. The occupancy-induced misalignment is therefore largest for magnetic fields close to the plane of the dots.

\newpage
\section{Microscopic modelling of single-hole \texorpdfstring{$g$}{g}-tensors}
\label{supp:theory-microscopic}
We first introduce the modelling framework, specifying the single-particle Hamiltonian from which the hole $g$-tensors are extracted. We then describe the device-specific modelling choices and numerical implementation, including the representation of the bilayer and lateral dot confinement, the parametrization of strain and electric field, and the choice of numerical basis, together with convergence checks.

\subsection{Device Hamiltonian and \texorpdfstring{$g$}{g}-tensor extraction}
\label{subsec:hamiltonian}

We describe confined holes in a Ge/SiGe heterostructure using an effective single-particle Hamiltonian:
\begin{equation}
H =
H_{\mathrm{LK}}
+ V_{\mathrm{conf}}(x,y,z)
+ H_E
+ H_{\mathrm{strain}}
+ H_B .
\label{eq:effective_hamiltonian}
\end{equation}
Here, $H_{\mathrm{LK}}$ denotes the four-band Luttinger--Kohn Hamiltonian for the $J=3/2$ valence-band states near the $\Gamma$ point. The remaining terms describe confinement, the vertical electric field, local strain, and magnetic coupling. The bilayer geometry enters through the confinement potential defined below.

The Luttinger--Kohn contribution is 
\begin{equation}
H_{\mathrm{LK}}
=
\frac{\hbar^2}{2m_0}
\sum_i k_i^2
\left[
\left(\gamma_1+\frac{5}{2}\gamma_2\right)I
-2\gamma_2 J_i^2
\right]
-
\frac{\hbar^2}{m_0}\gamma_3
\sum_{i<j} k_i k_j \{J_i,J_j\},
\label{eq:lk_hamiltonian}
\end{equation}
where $m_0$ is the free-electron mass, $I$ is the identity in the four-band basis, $k_i$ are momentum operators, and $J_i$ are spin-$3/2$ matrices, with $i,j\in\{x,y,z\}$. The coordinate system is chosen such that $x$, $y$, and $z$ are aligned with the crystallographic axes $[100]$, $[010]$, and $[001]$, respectively, with $z$ along the growth direction. For germanium, the Luttinger parameters are  $\gamma_1=13.35$, $\gamma_2=4.25$, and $\gamma_3=5.69$~\cite{lawaetz1971ValenceBandParametersCubic}.

The confinement potential is separated into vertical and lateral contributions,
\begin{equation}
V_{\mathrm{conf}}(x,y,z)=V_z(z)+V_{\mathrm{dot}}(x,y,z).
\label{eq:confinement}
\end{equation}
Here, $V_z$ is a double-well potential along the growth direction, and $V_{\mathrm{dot}}$ describes the lateral dot confinement. Their device-specific forms are specified in Sec.~\ref{subsec:device_model}.
The vertical electric field $F$ produces the additional potential 
\begin{equation}
H_E = -eFz .
\label{eq:electric_field}
\end{equation}

Strain is included through the Bir--Pikus Hamiltonian,
\begin{equation}
H_{\mathrm{BP}}
=
-\left(a+\frac{5b}{4}\right)\mathrm{Tr}(\epsilon)
+
b\sum_i \epsilon_{ii}J_i^2
+
\frac{2d}{\sqrt{3}}
\sum_{i<j}\epsilon_{ij}\{J_i,J_j\},
\label{eq:bir_pikus}
\end{equation}
where $\epsilon$ is the strain tensor and $a=\SI{2.0}{\electronvolt}$, $b=\SI{-2.16}{\electronvolt}$, and $d=\SI{-6.06}{\electronvolt}$ are the deformation potentials of germanium. We define
\begin{equation}
\epsilon_A=\epsilon_{xx}+\epsilon_{yy}+\epsilon_{zz},\qquad
\epsilon_D=\epsilon_{xx}+\epsilon_{yy}-2\epsilon_{zz},\qquad
\epsilon_p=\epsilon_{xx}-\epsilon_{yy}.
\end{equation}
With these definitions, the Bir--Pikus Hamiltonian separates into a hydrostatic term $\propto \epsilon_A$, a diagonal heavy-hole--light-hole splitting term $\propto \epsilon_D$, and off-diagonal mixing terms $\propto \epsilon_p, \epsilon_{ij\neq i}$. The hydrostatic term is a constant times the identity in spin space and is omitted in the rest of this work. The retained strain contribution is 
\begin{equation}
H_{\mathrm{strain}}
=
H_{\epsilon_D}
+
H_{\epsilon_p}
+
H_{\epsilon_{xy}}
+
H_{\epsilon_{xz}}
+
H_{\epsilon_{yz}} .
\label{eq:strain_model}
\end{equation}
Specifically, $H_{\epsilon_D}$ carries the diagonal heavy-hole--light-hole splitting, while $H_{\epsilon_p}$, $H_{\epsilon_{xy}}$, $H_{\epsilon_{xz}}$, and $H_{\epsilon_{yz}}$ carry the local heavy-hole--light-hole mixing terms.

The magnetic term contains spin-Zeeman and orbital contributions,
\begin{equation}
H_B=H_Z+H_{\mathrm{orb}} .
\label{eq:magnetic_term}
\end{equation}
The spin-Zeeman contribution is
\begin{equation}
H_Z =
2\mu_B
\left[
\kappa \mathbf{B}\cdot\mathbf{J}
+
q\sum_i B_iJ_i^3
\right],
\label{eq:zeeman}
\end{equation}
where $\mu_B$ is the Bohr magneton. For germanium, the Zeeman parameters are  $\kappa=3.41$ and $q=0.07$. The orbital contribution $H_{\mathrm{orb}}$ is obtained by including the magnetic vector potential $\textbf{A}$ in $H_{\mathrm{LK}}$ through the Peierls substitution $\textbf{k}\to \textbf{k}+e\textbf{A}/\hbar$ and retaining terms linear in $\mathbf{B}$.

The single-hole $g$-tensor is extracted from the linear magnetic response of a Kramers pair. For eigenstates $|\psi_1\rangle$ and $|\psi_2\rangle$, collected in $V=(|\psi_1\rangle,|\psi_2\rangle)$, we project the magnetic derivatives as
\begin{equation}
M_i =
V^\dagger
\left.
\frac{\partial H}{\partial B_i}
\right|_{\mathbf{B}=0}
V
-
\frac{1}{2}
\mathrm{Tr}
\left[
V^\dagger
\left.
\frac{\partial H}{\partial B_i}
\right|_{\mathbf{B}=0}
V
\right]I .
\label{eq:projected_magnetic_response}
\end{equation}
The trace term removes a common energy shift within the Kramers subspace. We then write
\begin{equation}
M_i =
\frac{\mu_B}{2}
\sum_{\alpha=x,y,z}
g_{\alpha i}\sigma_\alpha ,
\label{eq:g_tensor_projection}
\end{equation}
where $\sigma_\alpha$ are Pauli matrices acting in the Kramers-pair subspace. The principal values and axes are obtained by diagonalizing
\begin{equation}
G=g^Tg .
\label{eq:g_metric}
\end{equation}

The principal $g$ values are the square roots of the eigenvalues of $G$, and the corresponding eigenvectors define the principal axes. Since the Zeeman splitting depends on $g$ only through $G$, the sign of $\det g$ is not determined and all quoted $g$ values are positive magnitudes.

We report the three principal $g$ values, labelling the axis closest to the growth direction as $g_z$ and the two transverse axes as $g_x$ and $g_y$ with $g_x\le g_y$. From the corresponding eigenvectors, we also compute the tilt of the $g_z$ axis relative to the growth direction and the in-plane orientation of the transverse axes.

\subsection{Numerical model}
\label{subsec:device_model}

\subsubsection{Lateral and vertical confinement potentials}
The vertical confinement of the bilayer is modelled as a smooth double-well potential along the growth direction. The upper and lower wells have widths $L_{\mathrm{up}}$ and $L_{\mathrm{low}}$, are separated by a central barrier of half-width $d_0$, and have a depth $V_0$. We introduce the smooth step function $s(u)=[1+\exp(-u)]^{-1}$, such that the wells are described by 
\begin{equation}
V_z(z)
=
V_0\left[
\chi_{\mathrm{up}}(z)+\chi_{\mathrm{low}}(z)
\right],
\qquad
\chi_{\ell}(z)
=
s\!\left(\frac{z-z_\ell^-}{w}\right)
-
s\!\left(\frac{z-z_\ell^+}{w}\right).
\label{eq:vertical_potential}
\end{equation}
Here $z_\ell^-$ and $z_\ell^+$ denote the nominal lower and upper edges of well $\ell$. The upper well spans $d_0<z<d_0+L_{\mathrm{up}}$, while the lower well spans $-(d_0+L_{\mathrm{low}})<z<-d_0$. We use $L_{\mathrm{up}}=\SI{10}{\nm}$, $L_{\mathrm{low}}=\SI{16}{\nm}$, $d_0=\SI{5}{\nm}$, and $V_0=\SI{150}{\milli\electronvolt}$~\cite{schaffler1997HighmobilitySiGe,valle2026DirectObservationStrain}.
The interface smoothing length is $w=\SI{0.22}{\nm}$, corresponding to a 10--\SI{90}{\percent} transition width of approximately \SI{1}{\nm}.

The lateral confinement is modelled as a harmonic potential in the plane, allowing for different confinement strengths along two axes. Explicitly, the confinement potential is 
\begin{equation}
V_{\mathrm{dot}}(x,y,z)
=
\frac{\hbar^2(\gamma_1+\gamma_2)}{2m_0}
\left[
\frac{x^2}{L_{\mathrm{s}}(z)^4}
+
\frac{y^2}{L_{\mathrm{t}}(z)^4}
\right].
\label{eq:lateral_potential}
\end{equation}
Here, $L_{\mathrm{s}}(z)$ and $L_{\mathrm{t}}(z)$ are the local harmonic confinement lengths along the soft ($x$) and tight ($y$) axes, with $L_{\mathrm{s}}(z)\ge L_{\mathrm{t}}(z)$. We take the principal axes of the lateral confinement to follow the device geometry and we align  $x$ and $y$ with the crystal directions $[100]$ and $[010]$, respectively. The prefactor corresponds to the bulk in-plane heavy-hole mass $m_0/(\gamma_1+\gamma_2)$. The $z$ dependence allows the lateral confinement to differ between the two wells and is specified below together with the other layer-dependent quantities.

\subsubsection{Model parametrization and layer dependence}
\label{subsec:layer_dependence}
The strain, lateral confinement, and vertical electric field are adjustable parameters in the model used to fit the experimental $g$-tensors. With the confinement orientation fixed above, we vary the confinement lengths $L_{\mathrm{s}}$ and $L_{\mathrm{t}}$. Diagonal in-plane strain anisotropy and orbital momentum anisotropy couple to the same spin operator in the Bir--Pikus and Luttinger--Kohn Hamiltonians, Eqs.~\eqref{eq:bir_pikus} and \eqref{eq:lk_hamiltonian}. The ellipticity of the quantum dot modifies the $g$-tensor in a manner analogous to the effect of $\epsilon_p$. For this reason, we adopt a reduced parametrization and set $\epsilon_p=0$. Therefore, the fitted dot ellipticity can be interpreted as an effective confinement anisotropy that partly absorbs the contribution of $\epsilon_p$. Similarly, the effect of a small in-plane rotation of the confinement could  be partly absorbed into the fitted value of $\epsilon_{xy}$. 

The adjustable strain parameters are then the diagonal strain $\epsilon_D$, defining the bulk HH--LH splitting energy  $\Delta_{\rm HH\text{-}LH}=b\epsilon_D$ (expressed in \si{\milli\electronvolt}), and the shear-strain components $\epsilon_{xy}$, $\epsilon_{xz}$, and $\epsilon_{yz}$. We note that the dot HH--LH splitting is further modified by confinement.

In general, we have  four strain parameters and two confinement lengths. 
We simplify the fitting procedure by considering a uniform strain over the lateral extent of the dot. This approximation is valid if the strain varies sufficiently smoothly over the dot size. More generally, since the $g$-tensor depends on the strain field averaged over the wavefunction, we expect that fitting constant values of $\epsilon_{ij}$ can effectively capture the influence of an inhomogeneous strain profile.
However, we allow these parameters to take independent values in the upper and lower layers, so their spatial dependence is restricted to $z$.  Each parameter is specified at the two well centres and interpolated linearly between them. Beyond the well centres, towards the outer boundaries of the heterostructure, it remains constant at the value of the corresponding layer. The layer dependence of the various parameters will be analysed in Sec.~\ref{sec: fitting}.
The upper- and lower-dot $g$-tensors are calculated separately using one independently adjustable vertical electric field for each dot to account for the different electrostatic conditions required experimentally to localize the hole in the respective layer when measuring its $g$-tensor. Together with the six strain and confinement parameters at each well centre, this gives a maximum of fourteen adjustable parameters per fit.

\subsubsection{Basis composition}
\label{subsubsec:basis}
We define the basis of our Hamiltonian as $x \otimes y \otimes z \otimes \text{spin 3/2}$, where the coordinates $\mathbf{r}$ are determined through $V_{\rm conf}(x,y,z)$. We consider $n=10$ harmonic orbital states for the in-plane potential in our simulations as increasing $n$ changes the $g$-tensor by less than \SI{0.003}{\percent}. In the out-of-plane direction, $V_z(z)$ is discretized on a finite-difference grid with $N_z$ points. At fixed model parameters, increasing $N_z$ from 80 to 160 changes the principal $g$-factors and principal-axis orientations of the two dots by \SI{1.0}{\percent} on average (root-mean-square), and a further increase to 320 by \SI{0.3}{\percent}. Unless stated otherwise, we use $N_z=160$.

\section{Fitting and interpretation of the \texorpdfstring{$g$}{g}-tensors}
\label{sec: fitting}
We aim to infer which combinations of strain, confinement, and vertical electric field can account for the measured single-hole $g$-tensors of the experimental dot pair D3/D3L. To this end, we fit upper and lower dots simultaneously using the device model described in Sec.~\ref{supp:theory-microscopic}. For each candidate parameter set, we calculate the principal $g$-factors and axes using the Hamiltonian and magnetic-response procedure described in Sec.~\ref{subsec:hamiltonian}. The fit targets nine measured quantities: the three principal $g$-factors and the tilt angle $\theta$ of the $g_z$ principal axis relative to the growth direction for each dot, together with the relative in-plane angle $\Delta\varphi_{ul}$ between their transverse principal axes. We do not include the absolute in-plane orientations in the fit. This choice is motivated by the approximate axial symmetry of the Ge valence-band Hamiltonian, $(\gamma_3-\gamma_2)/(\gamma_3+\gamma_2)\approx0.14\ll 1$. After fitting, a common rotation of both tensors about the growth direction can align their overall in-plane orientation with experiment while preserving all nine fitted quantities.
With fourteen adjustable parameters and nine measured quantities, the fitting problem is underdetermined: the measured $g$-tensors therefore do not, in general, uniquely determine the underlying microscopic parameters. We constrain the possible combinations of strain, confinement, and electric field in the device and  identify regions of parameter space consistent with the measured $g$-tensors. We then focus on those compatible with our device design.

\subsection{Numerical fitting procedure}
\subsubsection{Cost function, least-squares optimization and convergence}
We quantify the overall mismatch between the theoretical model and experiment using a cost defined as the root-mean-square (RMS) of the residuals across the nine measured quantities. For each $g$-factor and tilt angle, the residual is the difference between the calculated and measured values, divided by the measured value. For $\Delta\varphi_{ul}$, we instead use the signed angular difference folded onto $(\SI{-90}{\degree},\SI{90}{\degree})$, since principal-axis orientations are equivalent modulo \SI{180}{\degree}. 

Minimizing this RMS cost is equivalent to minimizing the sum of squared residuals, and thus we use SciPy’s trust-region-reflective algorithm (TRF)~\cite{virtanen2020SciPy10Fundamental}. The solver exploits the locally smooth dependence of the residuals on the parameters to predict their responses linearly, then squares and sums these predictions to construct a local quadratic model that guides parameter updates. We estimate the required residual Jacobian using forward finite differences, with perturbation sizes chosen so that the resulting changes in the calculated quantities lie well above the numerical noise floor. Since model evaluations dominate the runtime, using these same evaluations to obtain both slopes and approximate curvature avoids the additional cost of estimating second derivatives. The curvature approximation becomes particularly appropriate near an exact fit, because the neglected curvature terms vanish as the residuals approach zero. Since, as discussed above, our fit is underdetermined, using the Jacobian is particularly useful: it explicitly represents parameter combinations that leave the residuals unchanged to first order. The solver can therefore account for the expected flat directions when choosing its steps, without having to infer this structure from scalar cost samples. Parameter updates remain within the imposed bounds, which we list in the next section, while the trust-region size is adjusted according to the agreement between the predicted and actual improvement.

We run each fit until the relative change in the cost, the scaled parameter step or the gradient norm falls below $10^{-5}$, $10^{-5}$ or $10^{-6}$, respectively. We classify a fit as exact once its RMS cost falls below \SI{0.05}{\percent} for the discretization used. Because the calculated $g$-tensors vary slightly with the discretization (Sec.~\ref{subsubsec:basis}), recovering an exact fit at a different discretization in general requires readjusting the parameters, mainly the upper-layer electric field. In the analysis below, we are concerned with the regions of parameter space around such fits rather than the precise parameter values of an individual fit.

\subsubsection{Parameters, bounds and constraints}
The fourteen parameters varied in the fit are listed in Table~\ref{tab:fit_parameters}, together with their bounds. These define broad search intervals intended to include physically reasonable values, while allowing exploration beyond the ranges anticipated for the device. The TRF solver enforces these bounds natively during the search: they do not enter the cost function as penalty terms. Superscripts $u$ and $l$ denote the upper and lower layers, respectively. 

\begin{table*}[!ht]
\centerline{
\begin{tabular}{|l|c|c|c|}
\hline
Quantity & Upper & Lower & Bounds \\
\hline
HH--LH splitting        & $\Delta_{\rm HH\text{-}LH}^{u}$ & $\Delta_{\rm HH\text{-}LH}^{l}$      & $(5,\ 60)$~\si{\milli\electronvolt} \\
Dot radius              & $R^{u}$                          & $R^{l}$                               & $(8,\ 30)$~\si{\nm} \\
Dot ellipticity         & $\eta^{u}$                       & $\eta^{l}$                            & $(0,\ 0.5)$ \\
In-plane shear          & $\epsilon_{xy}^{u}$              & $\epsilon_{xy}^{l}-\epsilon_{xy}^{u}$ & $(-1,\ 1)\times10^{-4}$ \\
Out-of-plane shear ($x$)& $\epsilon_{xz}^{u}$              & $\epsilon_{xz}^{l}$                   & $(-1,\ 1)\times10^{-4}$ \\
Out-of-plane shear ($y$)& $\epsilon_{yz}^{u}$              & $\epsilon_{yz}^{l}$                   & $(-1,\ 1)\times10^{-4}$ \\
Vertical field          & $|F^{u}|$                          & $|F^{l}|$                               & $(0.6,\ 4.0)$~\si{\milli\electronvolt\per\nm} \\
\hline
\end{tabular}}
\caption{Parameters and search bounds for the simultaneous fit of D3/D3L.}
\label{tab:fit_parameters}
\end{table*}

We use the effective radius $R$ and ellipticity  $\eta$ as fitting parameters to separate the changes in overall dot size from changes in confinement anisotropy. The confinement lengths introduced in Sec.~\ref{subsec:device_model} are then recovered as
\[
L_{\mathrm s}=R\sqrt{\frac{1+\eta}{1-\eta}},
\qquad
L_{\mathrm t}=R\sqrt{\frac{1-\eta}{1+\eta}}.
\]
These lengths define the confinement potential in Eq.~\eqref{eq:lateral_potential} and are also used to evaluate the size-related constraints between the two layers.

In addition to the parameter bounds, we require the confinement lengths $L_{\mathrm{s}}$ and $L_{\mathrm{t}}$ of the lower dot D3L to be at least as large as the corresponding lengths of the upper dot, consistent with the intended device geometry. In each layer, we also constrain the energy scale associated with the shear strain components to be at most \SI{10}{\percent} of the strain-induced HH--LH splitting, in agreement with measurements in similar device structures~\cite{corley-wiciak2023NanoscaleMapping3D}.
These rules couple multiple parameters rather than bounding any one of them. For this reason, we let them enter as one-sided penalty residuals appended to the nine measurement residuals, with corresponding rows in the Jacobian. Each penalty residual is zero when its constraint is satisfied and grows linearly with the violation. Since its contribution to the objective has zero gradient throughout the allowed region, including the boundary, it neither penalizes boundary solutions nor rewards, for example, making the lower dot larger once the size requirement is met. Unlike the parameter bounds in Table~\ref{tab:fit_parameters}, these constraints can be violated at a finite cost.

\subsubsection{Sensitivity control through rescaling and weighting}
The fourteen parameters have different units and span several orders of magnitude. Rescaling is thus necessary to prevent these numerical disparities from producing excessively large updates in some directions and insufficient progress in others, which can slow down convergence and even stall the search. We express each parameter in units of the width of its allowed interval and use the same scale to set its finite-difference perturbation. 

Global rescaling puts parameter changes on a common relative scale, but the angular residual requires additional normalization and weighting. When the transverse principal $g$-factors of either dot become  equal, their principal-axis orientation is ill-defined. Small parameter changes can then produce large rotations of these axes, causing the $\Delta\varphi_{ul}$ residual to vary sharply as the search passes through these circular $g$-tensor regions. We therefore reduce the weight of this residual by a factor that compares the calculated in-plane $g$-tensor anisotropy of both dots with its measured value. This weight is largest when the $g$-tensors of both dots are as anisotropic as measured and vanishes as either becomes circular, removing the angular contribution where orientation is undefined.

\subsubsection{Localization and basis adaptation}
For every candidate parameter set, we use the lowest-energy Kramers pair to calculate the single-hole $g$-tensor. We calculate the probability of occupying the target layer for each normalized state and require the average of these two probabilities to be more than \SI{50}{\percent}. Candidates for which only a higher-energy pair satisfies this condition are rejected and not used in the search. In practice, this threshold only acts as a filter during the search: for all fitted parameter sets reported below, the lowest-energy Kramers pair is localized in the target layer with a probability above \SI{99}{\percent}.

To fit either the upper- or lower-layer $g$-tensor, the vertical electric field $F$ is used to favour localization in the target layer. With the origin at the centre of the interlayer barrier, the upper and lower layers lie at positive and negative $z$, respectively. The field term, Eq.~\eqref{eq:electric_field}, therefore lowers the target layer when we apply $+F^{u}$ for the upper-layer calculation and $-F^{l}$ for the lower-layer calculation. Both $F^{u}$ and $F^{l}$ are fitted as positive magnitudes, as listed in Table~\ref{tab:fit_parameters}.

To represent the changing lateral confinement efficiently, we rebuild the harmonic-oscillator basis at each step of the search by redefining the harmonic confinement lengths. Specifically, the number of basis functions remains fixed at $n_x=n_y=10$, while the basis lengths $(\ell_x,\ell_y)$ are set by the geometric means of the corresponding confinement lengths across the two layers.

\subsection{Constraining the strain-induced HH--LH splitting from \texorpdfstring{$g_z$}{g\_z}}
We begin by searching for initial exact fits from a spread of starting configurations. We sampled 256 points from the fourteen-dimensional parameter box using a Sobol sequence to reduce clustering across the allowed ranges. After screening these points against the coupled constraints, sixteen remained and were used to initialize separate local optimizations. Depending on the parameter, these starting points spanned between \SI{58}{\percent} and \SI{93}{\percent} of its allowed interval.  The resulting exact fits had upper- and lower-layer HH--LH splittings in the ranges \SIrange{5.85}{13.36}{\milli\electronvolt} and \SIrange{15.03}{29.87}{\milli\electronvolt}, respectively.

We first examine which combinations of the upper- and lower-layer strain-induced HH--LH splittings remain compatible with the measured $g$-tensors. Starting from the exact fit  among those found above with the smallest difference between the two splittings, we scan this plane on a grid with a spacing of \SI{0.48}{\milli\electronvolt} along each axis. At each grid point, the two splittings are held fixed while the confinement, shear strain, and electric-field parameters are reoptimized. Since this scan requires a separate optimization at each of its 1830 grid points and a model evaluation at $N_z=160$ takes about 10 times longer than at $N_z=80$, we first perform an initial search at $N_z=80$. Evaluating the solutions of the map at $N_z=160$ without reoptimization shifts their RMS cost by at most \SI{1.5}{\percent}, so the map keeps its overall structure. Reoptimizing selected exact fits at $N_z=160$ indicates that the region of exact fits is displaced by about \SI{1}{\milli\electronvolt} in $\Delta_{\rm HH\text{-}LH}^{u}$ and \SI{0.4}{\milli\electronvolt} in $\Delta_{\rm HH\text{-}LH}^{l}$, that is, by two and one grid points. This is small on the scale of the splittings themselves, which is the level at which we interpret the map. 

Each grid-point optimization is warm-started from a neighbouring solution, with the TRF solver using local residual sensitivities to readjust the remaining parameters. Starting from an exact fit provides a reference for tracing how these adjustments compensate for successive changes in the two splittings. When agreement is lost, we can examine which measured quantities begin to deviate and whether this coincides with bounds or coupled constraints restricting the compensating adjustments. This sequence allows us to investigate more systematically which parameters limit the compensation, which cannot be inferred from the residual composition of an isolated failed fit alone. 

\begin{figure*}[!ht]
    \centering
    \includegraphics[width=\textwidth]{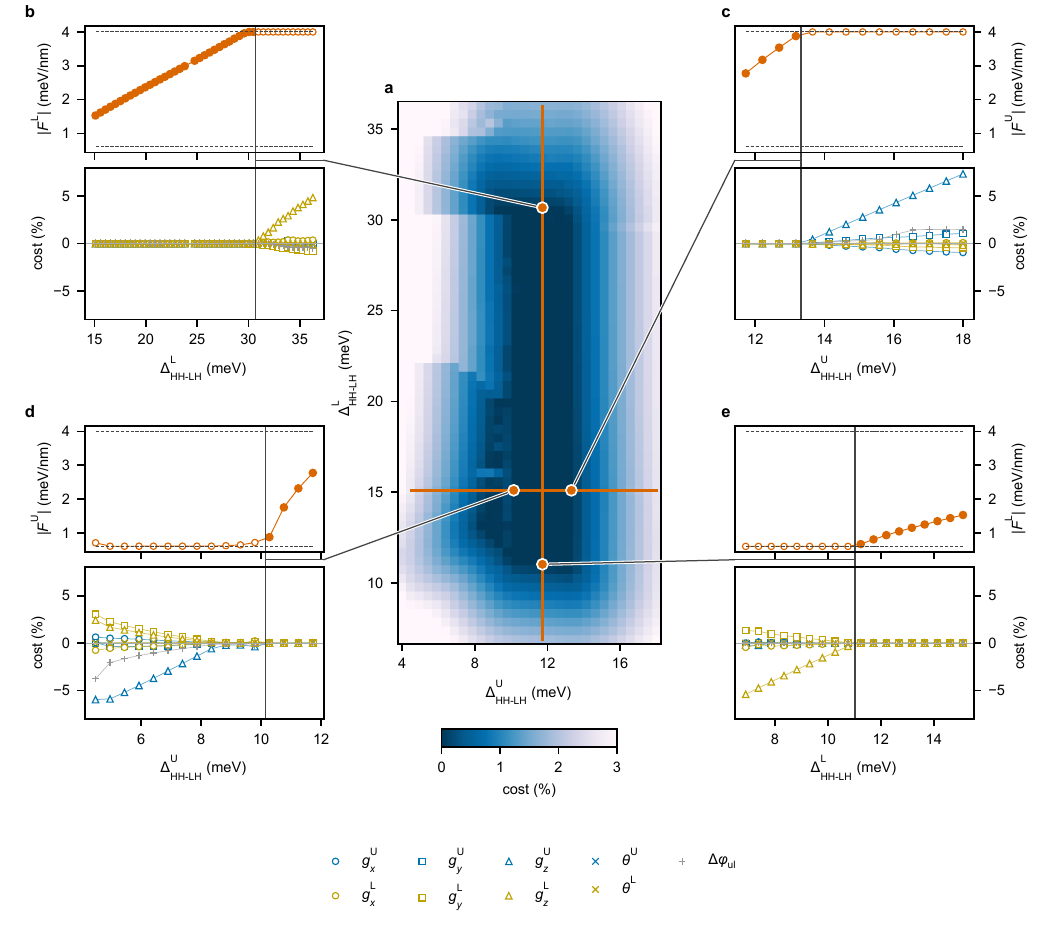}
    \caption{\textbf{Impact of HH--LH splitting on the $g$-tensor fit.} Here, we trace the loss of exact fits in the
    $(\Delta_{\rm HH\text{-}LH}^{u}, \Delta_{\rm HH\text{-}LH}^{l})$ plane.
    \textbf{a} The cost as a function of the upper- and lower-layer strain-induced HH--LH splittings. At each grid point, both splittings are fixed while the remaining twelve parameters are reoptimized using warm-started TRF continuation. Orange lines mark the paths along which one splitting is varied while the other is held fixed, with the corresponding parameter evolution and residuals shown in \textbf{b--e}.
    \textbf{b--e} Evolution of the relevant vertical electric field (upper plots) and the signed residuals of the nine measured quantities (lower plots). At the examined boundaries, an electric field reaches one of its imposed bounds while the strain and confinement parameters remain away from their bounds. Close to these boundaries, the fitting error is dominated by a deviation in $g_z$.
    }
    \label{fig:figure_S_T1}
\end{figure*}

From the resulting exact solutions, we select the fit at $(\Delta_{\rm HH\text{-}LH}^{u},\Delta_{\rm HH\text{-}LH}^{l})=(11.7,15.1)~\si{\milli\electronvolt}$ as the reference fit. For the following sections, we reoptimize this fit at $N_z=160$ with both splittings held fixed; it remains exact, with the upper-layer field decreasing from \SIrange{2.77}{1.80}{\milli\electronvolt\per\nm}. The two orthogonal paths marked in orange in Fig.~\ref{fig:figure_S_T1}a pass through this point. Along each path, one HH--LH splitting is varied while the other splitting is held fixed. Panels~b--e show the relevant vertical electric field and the individual residuals as the remaining parameters are reoptimized. Although several parameters adjust to compensate for changes in the splitting, the electric field exhausts its available range first: at each boundary of the exact-fit region, it reaches a bound while all other parameters remain well within their allowed ranges. Beyond these boundaries, the growing mismatch is dominated by the $g_z$ factor of the dot whose splitting is varied. The residual Jacobian nevertheless retains full row rank at the examined boundaries, so the unconstrained local model still permits corrections to all nine residuals. This supports interpreting the loss of agreement as a restriction imposed by the field bounds on the available compensating adjustments.

The ground-state wavefunction remains more than \SI{98}{\percent} localized in the target layer even where the fit deteriorates, but the electric field still affects the spin response to the magnetic field. Both the electric field and the strain-induced HH--LH splitting affect $g_z$ through HH--LH mixing: the splitting changes the energy separation between HH and LH states, while the electric field also reshapes their wavefunctions and modifies their coupling. Our local sensitivity check shows that increasing the splitting raises $g_z$, whereas increasing the field lowers it, allowing the two effects to compensate. This trend agrees with the literature~\cite{wang2024ModelingPlanarGermanium}. 

\subsection{Local sensitivities and parameter trade-offs}
The warm-started search in the previous section adjusts the parameters to maintain an exact fit, while parameter combinations that have little effect on the residuals may remain close to their starting values. The resulting set of exact solutions therefore retains features of the initial fit and the path followed. Their statistics do not describe the full range of parameters compatible with the measurements. 

\begin{figure*}[!ht]
    \centering
    \includegraphics[width=\textwidth]{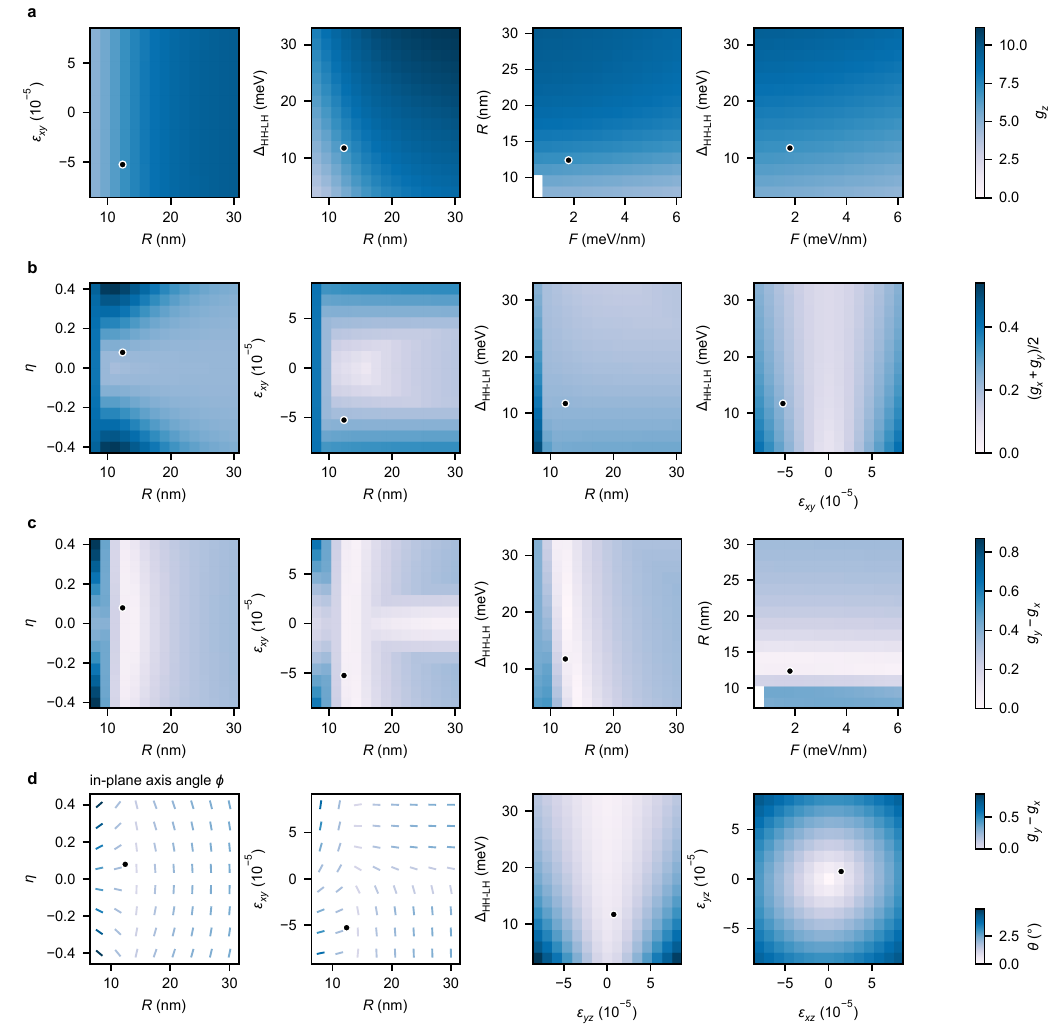}
    \caption{\textbf{Upper-layer $g$-tensor response to strain, confinement, and electric field.} Each panel shows a sweep of the two indicated parameters, with all remaining parameters held at their reference-fit values and no reoptimization. Black markers indicate the reference-fit values.
    \textbf{a} Largest principal $g$-factor, $g_z$.
    \textbf{b} Mean in-plane $g$-factor, $(g_x+g_y)/2$.
    \textbf{c} In-plane anisotropy, $g_y-g_x$.
    \textbf{d} Principal-axis orientations: the first two panels show the relative in-plane angle $\Delta\varphi_{ul}$ between the two layers through the orientation of the line segments, coloured by $g_y-g_x$; the last two show the tilt angle $\theta$ of the $g_z$ axis relative to the growth direction, i.e., [001].}
    \label{fig:figure_S_T2_U}
\end{figure*}

\begin{figure*}[!ht]
    \centering
    \includegraphics[width=\textwidth]{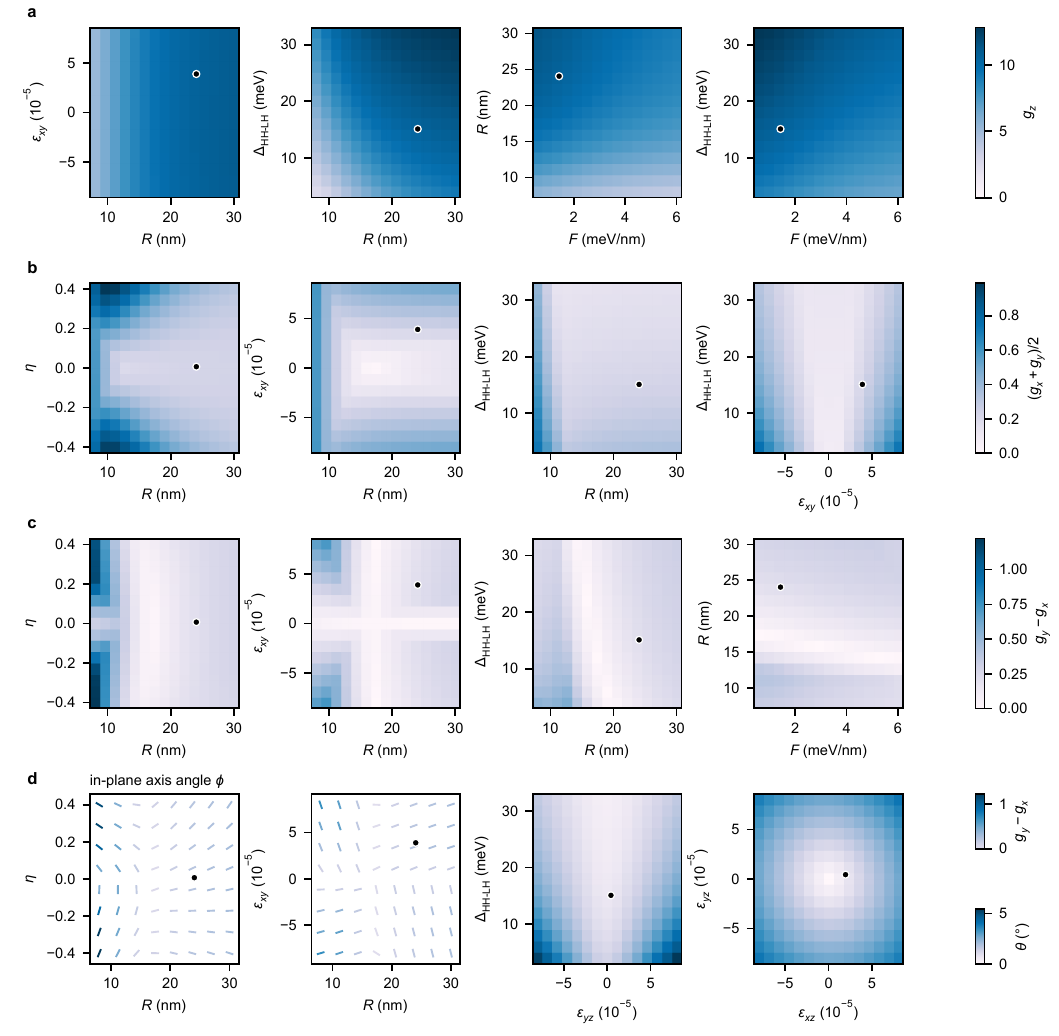}
    \caption{\textbf{Lower-layer $g$-tensor response to strain, confinement, and electric field.} In analogy to Fig.~\ref{fig:figure_S_T2_U}, each panel shows a sweep of the two indicated parameters, with all remaining parameters held at their reference-fit values and no reoptimization. Black markers indicate the reference-fit values.
    \textbf{a} Largest principal $g$-factor, $g_z$.
    \textbf{b} Mean in-plane $g$-factor, $(g_x+g_y)/2$.
    \textbf{c} In-plane anisotropy, $g_y-g_x$.
    \textbf{d} Principal-axis orientations: the first two panels show the relative in-plane angle $\varphi_{ul}$ between the two layers through the orientation of the line segments, coloured by $g_y-g_x$; the last two show the tilt angle $\theta$ of the $g_z$ axis relative to the growth direction.}
    \label{fig:figure_S_T2_L}
\end{figure*}

We present the remaining parameter values of the reference fit through two-dimensional sweeps of selected parameter pairs, showing directly how their effects on a given $g$-tensor property reinforce or compensate each other around the fitted values. The upper- and lower-layer sweeps are shown in Figs.~\ref{fig:figure_S_T2_U} and~\ref{fig:figure_S_T2_L}, respectively, with black dots marking the reference-fit values. All other parameters are held fixed without reoptimization.

To select the parameter pairs, we first swept each parameter over its full range while holding the others fixed. We recorded how strongly each $g$-tensor property responded and averaged these responses over eight exact solutions. The four pairs shown involve the parameters that produced the strongest responses.

\subsection{Constraining layer asymmetries}
So far, we have allowed the model parameters to take  different values in each layer. We now constrain selected parameters to be shared between the layers and investigate whether we can still obtain exact fits. We do not impose this constraint on the electric field $F$ or the dot radius $R$, because the electric field is adjusted between the two measurements, and the device design without a back-gate results in a larger dot in the lower layer.

We first constrain one parameter at a time and then two parameters simultaneously, while allowing all remaining parameters to differ between the layers. In both cases, we derive the starting points for the constrained fits from an exact solution in Fig.~\ref{fig:figure_S_T1}, selected such that the parameters under consideration have the smallest differences between their fitted upper- and lower-layer values.

For each individual or paired constraint, we perform two fits, one initialized with the upper-layer values of the selected parameters and the other with their lower-layer values. In both runs, we optimize the shared parameter values together with all remaining layer-specific parameters. Recovering an exact fit demonstrates that the measurements can be reproduced without requiring the selected parameters to differ between the layers. If neither run recovers an exact fit, the optimization has not found a parameter combination that fully compensates for the imposed constraint. We then examine the residual mismatch to identify which features of the measurements the constrained model fails to reproduce.
 
\begin{figure*}[!ht]
    \centering
    \includegraphics[width=\textwidth]{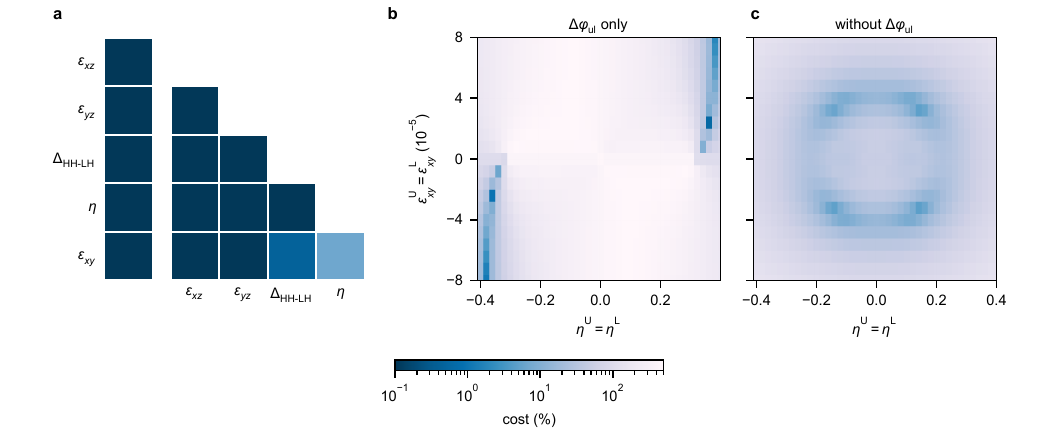}
        \caption{\textbf{Constraining parameters to share values in both layers.}
        \textbf{a} Minimum cost found, defined as the RMS relative deviation from the nine measured $g$-tensor quantities, obtained by optimizing the fit with one parameter (left column) or a pair of parameters (triangle) constrained to have equal values in both dots.
        \textbf{b, c} Two cost measures as a function of the shared parameters $\eta$ and $\epsilon_{xy}$, with all other parameters fixed at their values from the reference fit in Fig.~\ref{fig:figure_S_T1} without reoptimization.
        \textbf{b} Relative deviation of the interdot in-plane angle $\Delta\varphi_{ul}$ from its measured value.
        \textbf{c} Root-mean-square relative deviation of the eight measured quantities excluding $\Delta\varphi_{ul}$. All panels share a logarithmic colour scale, with values below \SI{0.1}{\percent} clipped to \SI{0.1}{\percent}.}
    \label{fig:figure_S_T4}
\end{figure*}

We recover exact fits from both initializations when individually constraining the five parameters shown in Fig.~\ref{fig:figure_S_T4}a to be shared between the layers. Within the model, the $g$-tensor measurements therefore do not require any of these five parameters individually to differ between the layers. When constraining two parameters simultaneously, we recover exact fits for eight of the ten parameter pairs within the original parameter bounds. We examine below the two pairs for which no exact fit was recovered.

For the pair $\Delta_{\rm HH\text{-}LH}$ and $\epsilon_{xy}$, both initializations leave a cost of \SI{0.44}{\percent}, with the upper- and lower-layer electric fields reaching the upper and lower bounds of their allowed range, respectively. Extending this range to 0.05--\SI{6.0}{\milli\electronvolt\per\nm} then recovered an exact fit at fields of \SI{5.1}{\milli\electronvolt\per\nm} and \SI{0.06}{\milli\electronvolt\per\nm}, while both holes remained \SI{99.8}{\percent} localized in their target layers. This parameter pair can therefore also be shared, although the exact fit found requires fields outside the original imposed bounds.

For the other pair, $\eta$ and $\epsilon_{xy}$, both initializations yield a cost of \SI{6.5}{\percent}. To examine what limits agreement, we sweep their shared values around the reference fit from Fig.~\ref{fig:figure_S_T1}, holding all remaining parameters fixed without reoptimization. Panels b and c of Fig.~\ref{fig:figure_S_T4} show the cost contributions from the relative in-plane angle $\Delta\varphi_{ul}$ and the other eight measured $g$-tensor quantities, respectively. The regions that best reproduce these two contributions do not overlap in this slice. The maps thus illustrate the difficulty of matching the relative angle and the principal values simultaneously around this reference solution, consistent with the absence of exact fits in the constrained searches performed here.

\section{Effective description of \texorpdfstring{$g$}{g}-tensor evolution with hole occupancy}
\label{supp:theory-multihole-gtensor}

\begin{figure*}[!ht]
    \centering
    \includegraphics[width=\textwidth]{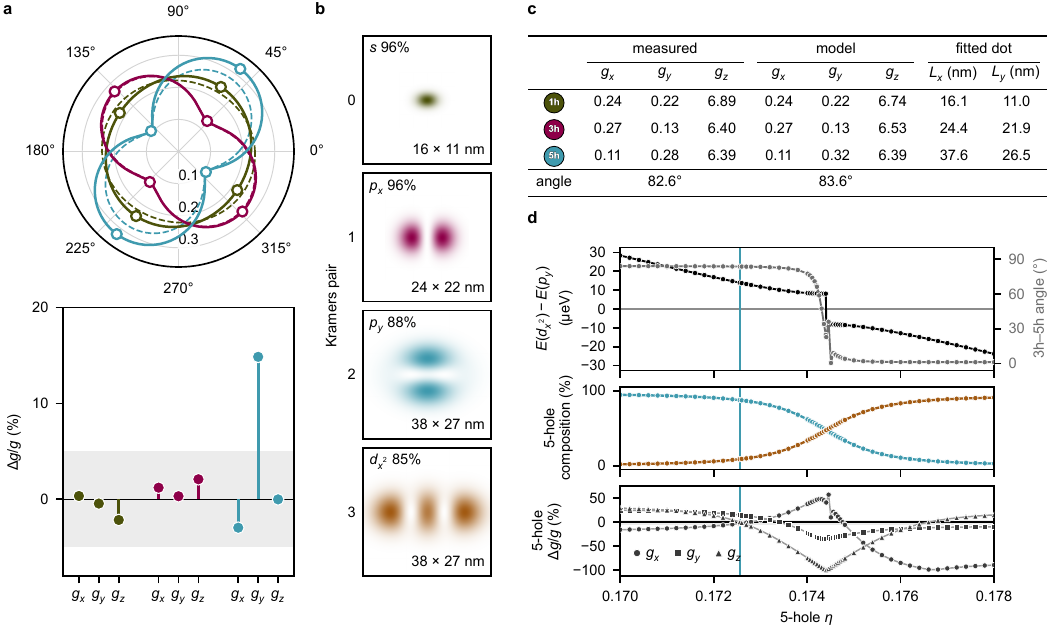}
    \caption{\textbf{Effective single-particle description of the one-, three- and
    five-hole $g$-tensors of D4.}
    \textbf{a} Top: in-plane $g$-factor as a function of the in-plane field
    direction. Dashed lines show the measured tensors at their measured
    orientation, solid lines the model, and circles the principal values of the
    model. Colours denote the occupancy as in \textbf{c}. Bottom: relative
    deviation of the model from the measurement for the nine principal
    $g$-factors. The grey band marks $\pm\SI{5}{\percent}$.
    \textbf{b} In-plane probability density of the fitted states, summed over
    $z$, the four bands and the two states of the Kramers pair. From top to
    bottom: the Kramers pair occupied by the unpaired hole for one, three and
    five holes, each in its own fitted potential, and the next pair in the
    five-hole potential. Labels give the weight of the dominant
    harmonic-oscillator orbital and the confinement lengths $L_x\times L_y$. All
    frames are \SI{180}{\nm} wide with $x$ horizontal, and each is normalized to its
    maximum.
    \textbf{c} Measured and calculated principal $g$-factors, fitted confinement
    lengths, and the angle between the large-$g$ in-plane axes of the three- and
    five-hole tensors. Each calculated in-plane value is listed under the
    measured value it corresponds to.
    \textbf{d} Kramers pairs 2 and 3 as a function of the five-hole ellipticity
    $\eta$  with $R$ held at its fitted value, across the crossing of the $p_y$- and
    $d_{x^2}$-like levels. Top: energy of the $d_{x^2}$-like level relative to
    the $p_y$-like level (black, left axis); the two stay at least \SI{8}{\micro\electronvolt}
    apart. Grey, right axis: angle between the large-$g$ in-plane axes of pair 2
    and of the fitted three-hole state. Middle: $p_y$ (blue) and $d_{x^2}$
    (brown) weight of pair 2. Bottom: relative deviation of the $g$-factors of
    pair 2 from the measured five-hole values. The vertical line marks the
    fitted five-hole dot.}
    \label{fig:figure_S_MH}
\end{figure*}
We aim to capture the evolution of the 1-, 3-, and 5-hole $g$-tensors of dot D4 shown in Fig.~\ref{fig:figure_4}d. D4 lies beneath a different local gate environment from D3/D3L, so its shear strain may differ. We nevertheless expect a comparable strain-induced HH--LH splitting in these neighbouring dots and use the D3 value from the reference fit in Fig.~\ref{fig:figure_S_T1} as the starting scale.

The observed $g$-tensor trend motivates a comparison with a simple shell-filling picture, in which the unpaired hole successively occupies an $s$-like orbital and two $p$-like orbitals oriented along orthogonal directions. Coulomb interactions can modify this picture quantitatively as the dot is loaded, but preserve the qualitative trend~\cite{secchi2026HolespinQubitsGermanium}. We therefore study how far the measured evolution can be captured by representing their effect through a change in the lateral potential felt by the unpaired hole, without performing a full configuration-interaction (FCI) calculation.

For occupancies of one, three, and five holes, we calculate the upper-dot $g$-tensor associated with the lowest, first excited, and second excited single-hole states, respectively. We refit the in-plane shear strain and vertical electric field $F$ for D4. The field is adjusted to keep more than \SI{99}{\percent} of each state's probability weight in the upper layer. Both parameters are shared across all three occupancies; only the lateral confinement parameters $L_x$ and $L_y$ vary with hole number. The lower-layer parameters are held fixed because their influence on the upper-dot states is negligible in this regime.

We keep the ellipticity $\eta $ of the quantum dot positive at all occupancies, fixing the soft confinement axis along the same crystallographic direction such that the fit cannot fictitiously generate the observed rotation simply by exchanging the soft and tight axes~\cite{valvo2025ElectricallyTuneableVariability}.
We also keep the five-hole ellipticity below the $p_y$--$d_{x^2}$ crossing of the model, at $\eta \approx 0.174$ (Fig.~\ref{fig:figure_S_MH}d), to preserve the intended $p_y$-like orbital assignment; for a simple harmonic oscillator this crossing occurs when the ratio of the soft- and tight-axis confinement lengths reaches $\sqrt{2}$, at $\eta \approx 0.172$.

For each occupancy, the harmonic-oscillator basis is adapted to its fitted upper-dot confinement lengths. Using the same optimizer described in Sec.~\ref{sec: fitting}, we first minimize the sum of squared residuals for the nine principal $g$-factors: $g_x$, $g_y$, and $g_z$ for each occupancy. The relative in-plane angle is not included in this cost; it follows from the fitted states and can then be compared with the observed near-\SI{90}{\degree} rotation. We also perform a fit including the measured angle to examine the adjustment needed to reproduce its precise value.

For the single-hole fits, we calculate the $g$-tensor from the zero-field magnetic response, projected onto the relevant Kramers pair as described in Sec.~\ref{subsec:hamiltonian}. This gives the linear change in the pair's energy splitting with magnetic field. For higher occupancies, the orbital gap separating the relevant excited states from nearby states becomes smaller. As a result, mixing with higher-lying states can lead to a non-linear dependence of the $g$-tensor on the magnetic field over the experimental field range. This renormalization is particularly relevant for the out-of-plane $g$-factor, which has the largest magnitude.

Experimentally, the $g$-factors are extracted from the Larmor frequency at a fixed field of \SI{20}{\milli\tesla}, using $g=hf_{\mathrm L}/(\mu_B B)$. We therefore check the zero-field calculation by diagonalizing the Hamiltonian at this field, including terms linear and quadratic in the field (arising from the orbital effects), and evaluating $g$ from the splitting between the two states evolving from the occupied Kramers pair.

When evaluated at the parameters obtained from the zero-field fit, the two calculations agree to within \SI{0.1}{\percent} for the one- and three-hole states and for the five-hole in-plane $g$-factors. The five-hole out-of-plane $g_z$ is the exception, so the final fit uses the finite-field definition for this value. At the resulting confinement, the finite-field value is $g_z=6.39$, compared with a zero-field slope of $7.18$.

The results for all $g$-tensor components are shown in Fig.~\ref{fig:figure_S_MH}. Panel a compares the model with the measured in-plane $g$-tensors of the three occupancies at their measured orientations and gives the relative deviation of the nine principal $g$-factors; panel c lists the measured and calculated values. Eight of the nine principal values are reproduced within \SI{5}{\percent} (grey band). The exception is the larger five-hole in-plane $g$-factor, for which the model gives 0.32 against 0.28.

The fitted states retain the orbital character expected from shell filling (Fig.~\ref{fig:figure_S_MH}b): they are \SI{96}{\percent} $s$-like, \SI{96}{\percent} $p_x$-like and about \SI{88}{\percent} $p_y$-like for one, three and five holes, respectively. Reproducing the measured $g$-factors within this description requires a wider effective confinement potential at higher occupancy, with fitted dot lengths increasing from $16\times\SI{11}{\nm}$ to $24\times\SI{22}{\nm}$ and $38\times\SI{27}{\nm}$. At fixed confinement, the excited orbitals have larger in-plane momenta and stronger HH--LH mixing, reducing $g_z$. For example, the $p_x$-like state in the fitted one-hole potential has $g_z=2.9$, well below the measured three-hole value of $6.4$. Broadening the confinement counteracts this reduction, allowing $g_z$ to remain close to the single-hole value, as observed experimentally. This trend of larger dots at larger occupancy is also consistent with repulsion from the additional holes, which broadens the quantum dot and is represented here through the effective potential felt by the unpaired hole. The fitted lengths model this effective potential rather than directly measuring the dot’s physical dimensions.

The large-$g$ in-plane axes of the three- and five-hole tensors are measured \SI{82.6(6)}{\degree} apart. The model reproduces this near-\SI{90}{\degree} rotation through the change from a $p_x$-like to a $p_y$-like orbital. For these states, the larger in-plane $g$-factor lies perpendicular to the orbital lobes: along $y$ for the three-hole state and along $x$ for the five-hole state. Fitting only the nine principal $g$-factors gives vanishing in-plane shear strain and a rotation of \SI{90}{\degree}, although the angle is not included in the cost function. A finite shared $\epsilon_{xy}$ turns the axes towards each other, reducing their separation by about \SI{1.2}{\degree} per $10^{-6}$ near this solution. When we also include the measured angle in the fit, we obtain $\epsilon_{xy}=-5\times10^{-6}$ and a separation of \SI{83.6}{\degree} (Fig.~\ref{fig:figure_S_MH}a,c). The one- and three-hole principal $g$-factors change by at most \SI{0.2}{\percent}. The angle does not determine the sign of $\epsilon_{xy}$, since opposite signs give mirror-related orientations. The fitted strain is about ten times smaller than in D3, where $\epsilon_{xy}=-5.3\times10^{-5}$; using that value here would reduce the angle to approximately \SI{35}{\degree}.

An alternative contribution to the relative orientation could arise from the spatial variation of strain sampled by the different charge configurations~\cite{abadillo-urielHoleSpinDrivingStrainInduced2023}. Since different occupancies can probe different regions of the device, they need not experience the same effective strain, and averaging over regions with opposite shear-strain signs may also produce substantial rotations of the principal axes. Here, we show that a near-\SI{90}{\degree} rotation can already arise from the change between states with strongly orthogonal orbital character, without requiring such a mechanism.

While the predominantly $p_y$-like character accounts for the five-hole in-plane orientation, reproducing $g_z$ requires mixing with another orbital. At $\eta=0.170$, the model gives $g_z=8.3$, compared with the measured $6.39$ (Fig.~\ref{fig:figure_S_MH}d). Adjusting $\eta$ brings this state close to the nearby $d_{x^2}$-like level, allowing their mixing to reduce $g_z$. The spin-orbit interaction connects components of opposite spin character in the two orbitals, reducing the magnetic response of the occupied pair along $z$. The small avoided-crossing gap of \SI{8}{\micro\electronvolt} indicates weak coupling between the orbitals, so substantial mixing occurs only over a narrow range where the levels are nearly degenerate.

When the relative angle between the three- and five-hole axes is included in the fit, the neighbouring level lies \SI{14}{\micro\electronvolt} above the occupied pair, whose $d_{x^2}$ contribution is about \SI{9}{\percent}. This admixture lowers the zero-field $g_z$ to $7.18$. At \SI{20}{\milli\tesla} along $z$, the coupled states move closer and mix more strongly, giving a finite-field value of $6.39$. We note that hole–hole interactions, which we do not explicitly calculate here, could underlie the reduced level separation represented through our effective confinement, enhancing their mixing~\cite{depalma2024StrongHolephotonCoupling}.

The in-plane orientation changes much less: even with a $d_{x^2}$ contribution of up to \SI{20}{\percent}, the angle relative to the three-hole axis changes by only about \SI{1}{\degree}. The model therefore brings $g_z$ closer to the measured value while retaining the near-orthogonal axes. The fitted $g_z$, however, is sensitive to the confinement: changing $\eta$ by $10^{-4}$ changes $g_z$ by about \SI{3}{\percent} near the fitted point.

We used this effective single-particle description rather than an FCI treatment to examine the orbital mechanisms underlying the measured $g$-tensors, without the substantial computational cost of explicitly treating the many-body wavefunctions. An FCI treatment would become essential if interactions qualitatively changed the spatial structure of the hole states, for example, if sufficiently wide confinement potentials allowed the charge distribution to fragment into multiple spatially separated regions as additional holes were loaded. In this Wigner-molecule regime~\cite{abadillo-uriel2021TwobodyWignerMolecularization}, correlations and configuration mixing could no longer be captured reliably by a single-particle description. As we do not consider such a regime here,  our approach is intended to capture the dominant orbital and spin-orbit mechanisms rather than provide a quantitatively complete description of many-body correlations.

\end{appendices}

\section*{Supplementary References}\renewcommand{\addcontentsline}[3]{}
\bibliography{references}